\pdfoutput=1
\documentclass{article}
\usepackage{graphicx} %
\usepackage[affil-it]{authblk}

\usepackage[utf8]{inputenc}
\usepackage[english]{babel}
\usepackage{titlesec}
\usepackage[textwidth=120mm,textheight=195mm]{geometry}
\usepackage{mathtools}
\usepackage{enumerate}
\usepackage{enumitem}
\usepackage{adjustbox}
\usepackage{multirow}
\usepackage{chngcntr}
\usepackage{mathrsfs}
\usepackage{lscape}
\usepackage{cite}

\usepackage{stmaryrd}
\usepackage{subcaption}
\usepackage{tikz}
\usepackage{xcolor,colortbl}
\usepackage{color,soul}
\usepackage{blkarray}
\usepackage{amssymb}
\usepackage{tikz-cd}
\usetikzlibrary{calc}

\usepackage[hyphens]{url}
\usepackage{hyperref}
\hypersetup{colorlinks=true, linkcolor=blue!50!black, citecolor=blue!50!black, urlcolor=blue!50!black}
\usepackage{orcidlink}
\usepackage{float}
\usepackage[section]{placeins}
\usepackage[dvipsnames]{xcolor}
\usepackage{amsmath}
\usepackage[labelfont=bf,font=small]{caption}
\usepackage{bm}
\usepackage[title]{appendix}
\usepackage{tabularx}
\usepackage{amsthm}
\usepackage{oubraces}
\numberwithin{equation}{section}
\usepackage{parskip}
\usepackage{accents}

\usetikzlibrary{arrows,calc,decorations.pathreplacing,angles,arrows.meta,positioning,shapes}

\usepackage[version=4]{mhchem}

\usepackage{arydshln}

\newcommand{\beq}{\begin{equation}\begin{aligned}} %
\newcommand{\eeq}{\end{aligned}\end{equation}} %

\makeatletter

\newcommand*\bigcdot{\mathpalette\bigcdot@{.5}}
\newcommand*\bigcdot@[2]{\mathbin{\vcenter{\hbox{\scalebox{#2}{$\m@th#1\bullet$}}}}}
\makeatother

\usepackage{scalerel}

\usepackage{fp}

\tikzset{
  greennode/.style={draw, ellipse, minimum width=2.5cm, minimum height=1cm, fill=dgn!60, font=\LARGE},
  purplenode/.style={draw, ellipse, minimum width=2.5cm, minimum height=1cm, fill=magenta!40, font=\LARGE},
  orangenode/.style={draw, ellipse, minimum width=2.5cm, minimum height=1cm, fill=orange!60, font=\LARGE},
  bluenode/.style={draw, ellipse, minimum width=2.5cm, minimum height=1cm, fill=blue!30, font=\LARGE},
  graynode/.style={draw, ellipse, minimum width=2.5cm, minimum height=1cm, fill=gray!40, font=\LARGE},
  rednode/.style={draw, ellipse, minimum width=2.5cm, minimum height=1cm, fill=red!60, font=\LARGE},
  whitenode/.style={draw, ellipse, minimum width=2.5cm, minimum height=1cm, fill=white!50, font=\LARGE}
}

\tikzset{whitenode/.style={draw,ellipse,scale=1.8pt,fill=white!50}}

\tikzset{greennodes/.style={draw,rectangle,minimum width=2.5cm, minimum height=1cm,fill=dgn!60}, font=\LARGE}
\tikzset{purplenodes/.style={draw,rectangle,minimum width=2.5cm, minimum height=1cm,fill=magenta!90}, font=\LARGE}
\tikzset{cyannodes/.style={draw,rectangle,minimum width=2.5cm, minimum height=1cm,fill=cyan!60}, font=\LARGE}
\tikzset{orangenodes/.style={draw,rectangle,minimum width=2.5cm, minimum height=1cm,fill=orange!60}, font=\LARGE}
\tikzset{bluenodes/.style={draw,rectangle,minimum width=2.5cm, minimum height=1cm,fill=blue!40}, font=\LARGE}
\tikzset{graynodes/.style={draw,rectangle,minimum width=2.5cm, minimum height=1cm,fill=gray!40}, font=\LARGE}
\tikzset{rednodes/.style={draw,rectangle,minimum width=2.5cm, minimum height=1cm,fill=red!60}, font=\LARGE}

\tikzset{greennodec/.style={draw,circle,scale=1.8,fill=dgn!40}}
\tikzset{orangenodec/.style={draw,circle,scale=1.8pt,fill=orange!40}}
\tikzset{bluenodec/.style={draw,circle,scale=1.8pt,fill=blue!30}}
\tikzset{graynodec/.style={draw,circle,scale=1.8pt,fill=gray!40}}
\tikzset{rednodec/.style={draw,circle,scale=1.8pt,fill=red!40}}
\tikzset{dgnnodec/.style={draw,circle,scale=1.8pt,fill=dgn!40}}
\tikzset{yellownodes/.style={draw,rectangle,scale=1.8pt,fill=yellow!60}}

\usetikzlibrary{backgrounds,fit,decorations.pathreplacing}
\definecolor{splitA}{RGB}{0,90,190}    %
\definecolor{splitB}{RGB}{184,134,11}  %
\colorlet{figshade}{splitA!9!white}       %
\colorlet{figshadeline}{splitA!30!white}
\tikzset{
  smstate/.style={circle, draw=black!80, thick, fill=black!4, minimum size=8.5mm, inner sep=1pt, font=\small},
  smedge/.style={-{Stealth[length=2.4mm,width=1.8mm]}, thick, black!80},
  smlabel/.style={font=\footnotesize, inner sep=1.5pt, fill=white, fill opacity=.85, text opacity=1},
  smA/.style={smedge, splitA},
  smB/.style={smedge, splitB},
  smbox/.style={rounded corners=4pt, fill=figshade, draw=figshadeline},
}

\newtheorem{theorem}{Theorem}

\newtheorem{defn}[theorem]{Definition}

\newtheorem{thm}[theorem]{Theorem}
\newtheorem{lem}[theorem]{Lemma}
\newtheorem{rem}[theorem]{Remark}

\newtheorem{prop}[theorem]{Proposition}
\numberwithin{equation}{section}
\newtheorem{example}{Example}

\definecolor{jim}{rgb}{1, .5, 0.0}

\definecolor{jim2}{rgb}{.6,.4,0}

\definecolor{Gray}{gray}{0.85}
\definecolor{dgn}{rgb}{0.0, 0.5, 0.0}

\newcommand*{\threesim}{%
\mathrel{\vcenter{\offinterlineskip
\hbox{$\sim$}\vskip-.35ex\hbox{$\sim$}\vskip-.35ex\hbox{$\sim$}}}}

\DeclareSymbolFont{boldoperators}{OT1}{cmr}{bx}{n}
\SetSymbolFont{boldoperators}{bold}{OT1}{cmr}{bx}{n}

\usepackage{tcolorbox}   %
\newtcbox{\HL}[1][green]{on line, arc=7pt,colback=#1!10!white,colframe=#1!50!black,
  before upper={\rule[-3pt]{0pt}{10pt}},boxrule=1pt, boxsep=0pt,left=6pt,
  right=6pt,top=2pt,bottom=2pt}

\newtheorem{innercustomgeneric}{\customgenericname}
\providecommand{\customgenericname}{}
\newcommand{\newcustomtheorem}[2]{%
  \newenvironment{#1}[1]
  {%
   \renewcommand\customgenericname{#2}%
   \renewcommand\theinnercustomgeneric{##1}%
   \innercustomgeneric
  }
  {\endinnercustomgeneric}
}

\newcustomtheorem{customthm}{Theorem}
\newcustomtheorem{customlemma}{Lemma}

\definecolor{COM}{rgb}{0.4,0,0.4}

\definecolor{Ng}{rgb}{.5,0.15,.02}

\usepackage[normalem]{ulem}
\makeatletter
\newcommand{\authorfootnotes}{\renewcommand\thefootnote{\@fnsymbol\c@footnote}}%
\makeatother
\begin{document}

\title{{Simultaneous state splitting and decoding-window certification for constrained coding, with applications to DNA data storage}}
\author[a]{Naghmeh Akhavan\,\orcidlink{0000-0002-9474-4486}}
\affil[a]{Department of Mathematics, University of Michigan, Ann Arbor, MI, USA}
\date{}
\maketitle
\noindent
{\begin{abstract}
Efficient finite-state encoders for constrained channels must balance coding rate, state complexity and decoding-window length. We develop a unified symbolic-matrix framework that connects state-splitting constructions with exact certification of encoder properties. Simultaneous state splittings governed by label-independent connecting matrices induce label-preserving conjugacies and preserve mixed-label trace invariants, whereas independent transformations of individual labels need not preserve the labeled dynamics. Using the label-pair matrix and its ambiguity matrices, we characterize exactly the right-closing delay and all admissible sliding-block decoding windows, for encoder edges and for input tags. Combined with exact constraint-containment tests, compatibility-graph bounds and heuristic optimization, this yields encoders at prescribed coding rates. The framework improves the baseline construction in nine of ten constraint--rate pairs, and the smallest encoders found are provably state-minimal in eight, two of them by published lower bounds. For the classical $(1,7)$ and $(2,7)$ run-length-limited constraints, it recovers the optimal state counts and anticipations. For DNA data storage, we obtain optimal one-state encoders under homopolymer constraints and provably state-minimal two-state encoders under combined homopolymer and local GC-content constraints. A more demanding combined constraint yields an eight-state encoder at about $95\%$ of capacity, with about $47\%$ fewer states than the baseline and the same three-block decoding window. Global optimality is not guaranteed in general, but the admissibility and decoding properties of every encoder are certified exactly.
\end{abstract}
}
\noindent{\textbf{Keywords:} symbolic matrices; simultaneous state splitting; constrained coding; finite-state encoders; sliding-block decoding; DNA data storage.}

\noindent{\textbf{Mathematics Subject Classification:} 37B10; 94B60; 68P30; 15B36; 92D20.}

\noindent{\textbf{Corresponding author:} Naghmeh Akhavan, \href{mailto:nakhavan@umich.edu}{nakhavan@umich.edu}.}
\medskip

\section{Introduction}
The efficient and reliable storage of information often requires encoding data into sequences that satisfy prescribed physical or biochemical constraints. In magnetic and optical recording, for example, run-length-limited (RLL) constraints regulate the spacing between recorded symbols \cite{immink2004codes,marcus1998constrained}. Similarly, in DNA-based data storage, information is encoded into sequences over the alphabet $\{A,C,G,T\}$, where long homopolymer runs and imbalanced GC content can adversely affect DNA synthesis and sequencing \cite{church2012next,goldman2013towards,erlich2017dna,immink2018design}. Although these applications involve different physical mechanisms, they share a common mathematical problem: how to represent information efficiently using sequences drawn from a restricted language.

A central challenge in constrained coding is that satisfying the prescribed sequence constraints is only one of several requirements for an effective encoder. Ideally, an encoder should operate at a rate close to the capacity of the constrained system, use a small number of internal states, and allow the original information to be recovered from a short window of consecutive output symbols. A smaller number of states reduces implementation complexity, while a shorter decoding window limits the propagation of errors during decoding. These objectives are not necessarily achieved simultaneously. In particular, different encoders operating at the same rate and satisfying the same constraints may exhibit substantially different state complexities and decoding properties. This motivates the development of mathematical and computational methods that address these design objectives jointly.

A classical approach to constrained encoder construction is the state-splitting algorithm of Adler et al.\ \cite{adler1983algorithms}, which builds upon the state-splitting operations developed in symbolic dynamics by Williams \cite{williams1973classification} and related developments in information theory \cite{even1965information}. The method exploits a graph presentation of the constrained system and systematically modifies its states and transitions to support a prescribed encoding rate. Subsequent studies have investigated encoders with small decoding look-ahead, decoding delay, canonical constructions for sliding-block decoding, and the computational complexity of determining sliding-block decodability \cite{ashley1995construction,ashley1996decoding,ashley1995canonical,ashley1996complexity}. Lower bounds on the number of encoder states and decoding anticipation have also been established \cite{marcus1991bounds,ruckenstein2001lower}; comprehensive accounts of constrained coding are provided in \cite{marcus1998constrained,marcus2001introduction}. Nevertheless, the encoder obtained through state splitting depends on several construction choices, including the initial graph presentation, approximate eigenvector, splitting partitions, edge pruning, and input-tag assignments. These choices can influence both the number of states and the decoding window, making the construction of efficient encoders a challenging design problem.

These challenges are particularly relevant to DNA data storage, where multiple biochemical constraints must often be satisfied simultaneously. Existing constrained coding methods have addressed coding efficiency, biochemical admissibility, and error mitigation \cite{song2018codes,welzel2023dnaaeon,gao2024efficient,he2025efficient,yan2025stairloop}. L\"ochel et al.\ \cite{lochel2022fractal}, for example, construct codebooks satisfying GC-content, homopolymer, and motif constraints, including codebooks whose words can be freely concatenated. Whritenour et al.\ \cite{whritenour2025constrained} employ state splitting on constrained de Bruijn graphs to mitigate errors associated with nanopore sequencing and use a Viterbi decoder for information recovery. These approaches address important aspects of constrained DNA encoding. A complementary objective, pursued in the present work, is to determine how efficiently such constraints can be satisfied by finite-state encoders with few states and short sliding-block decoding windows, and to establish mathematical certificates for their properties. In particular, determining whether a given encoding rate can be achieved by a one-state encoder, or whether additional states are necessary, provides useful insight into the intrinsic complexity of the constrained coding problem.

To investigate these questions, we exploit the representation of constrained systems as sofic shifts presented by finite labeled graphs. While an ordinary adjacency matrix describes the connectivity of a graph, it does not retain the labels associated with individual transitions. These labels are essential in constrained coding because admissibility and decodability depend on sequences of output symbols rather than solely on the existence of paths through the graph. Symbolic matrices provide a natural representation of this additional structure. Specifically, a labeled graph can be represented by a symbolic matrix
\[
A=\sum_{a\in\mathcal L}aA_a,
\]
where each nonnegative integral coefficient matrix $A_a$ records transitions carrying the label $a$, and all coefficient matrices are defined on a common vertex set. Symbolic matrices have a well-established role in symbolic dynamics, including Nasu's classification of sofic shifts through symbolic matrices and bipartite codes \cite{nasu1986topological}, the study of almost Markov and shift-equivalent systems by Boyle and Krieger \cite{boyle1988almost}, developments in strong shift equivalence \cite{kim1991path,boyle2013path}, and symbolic matrix systems introduced by Matsumoto \cite{matsumoto1999presentations}.

The coefficientwise representation separates transitions according to their labels while retaining their common state space. However, this separation introduces an important mathematical distinction. Since admissible sequences arise from successive transitions that may carry different labels, properties established independently for individual coefficient matrices need not extend to the complete labeled presentation. Consequently, when state-splitting operations are formulated at the matrix level, the compatibility of these operations across all labels becomes essential. Rather than pursuing a classification of sofic shifts, we investigate how simultaneous operations on the coefficient matrices preserve the labeled dynamics of a fixed presentation. This motivates the study of simultaneous transformations governed by connecting matrices that are common to all labels.

Preserving labeled dynamics during state splitting, however, does not by itself guarantee that the resulting encoder admits a short decoding window. A further difficulty arises when distinct paths through a labeled graph generate identical output sequences. If these paths correspond to different encoder edges or input tags, the observed output may not contain sufficient information for local decoding. To characterize such ambiguities, we use the classical label product graph \cite{lind1995introduction} in its matrix representation,
\[
P_A=\sum_{a\in\mathcal L}A_a\otimes A_a.
\]
This representation describes pairs of paths that generate identical sequences of labels and provides a direct connection between the coefficientwise description of the encoder and its decoding properties. Combined with appropriate ambiguity matrices, it leads to exact criteria for the decoding properties of an encoder.

These observations motivate a unified framework in which the algebraic operations underlying state splitting are directly connected to the exact evaluation of encoder properties. Our objective is to construct finite-state encoders at prescribed rates while jointly addressing state complexity and decoding-window length. To this end, we combine simultaneous symbolic-matrix transformations with exact decoding and constraint-verification criteria, state-complexity bounds, and a heuristic search over alternative encoder configurations.

\textbf{Contributions.} The main contributions of this work are as follows.
\begin{enumerate}
\item \emph{Simultaneous symbolic-matrix transformations.} We formulate state splitting and amalgamation through connecting matrices common to all labels. We establish label-preserving conjugacy and mixed-label trace invariance under simultaneous transformations and demonstrate why analogous relations established independently for individual coefficient matrices are insufficient. Related algebraic results on diagonal refactorization, unimodular simultaneous similarity, and right-covering maps, developed in the Supplementary Material, extend this framework.
\item \emph{Exact characterization of decoding properties.} Using the label-pair matrix and its ambiguity matrices, we derive exact criteria for the right-closing delay and all admissible sliding-block decoding windows. We characterize these windows through a finite set of Pareto-minimal memory--anticipation pairs and extend the characterization to the recovery of input tags. We also investigate how simultaneous state splitting affects the decoding delay and the label-pair matrix.
\item \emph{Encoder construction and certification.} We integrate the classical state-splitting construction with a heuristic search and exact verification of constraint satisfaction and decoding properties. In addition, we formulate a compatibility-graph characterization that gives an exact existence test for one-state encoders under the finite-type constraints considered here and a lower bound on the number of states more generally; in conjunction with explicit encoder constructions, it establishes state minimality in selected cases.
\item \emph{Applications to classical constrained coding and DNA data storage.} The proposed framework recovers the best published state-count and anticipation parameters for the classical $(1,7)$ and $(2,7)$ RLL constraints. For DNA data storage, we construct one-state block encoders at rate $9\!:\!5$ under homopolymer constraints and provably state-minimal two-state encoders for two combined homopolymer and local GC-content constraints. For a more demanding combined constraint, we obtain an eight-state encoder at rate $7\!:\!4$, operating at approximately $95\%$ of capacity. Compared with the baseline construction, this encoder reduces the number of states from fifteen to eight while retaining a three-block decoding window.
\end{enumerate}

Several algebraic statements developed in this work are symbolic-matrix formulations of classical properties of state splitting. Their role is to provide a common mathematical foundation for the subsequent decoding analysis and encoder construction. Although the properties of the constructed encoders are certified exactly, the search procedure is heuristic and does not, in general, establish global optimality. Furthermore, the short decoding windows considered here limit the propagation of substitution errors but do not provide error correction.

The remainder of the paper is organized as follows. Section~\ref{Sec:split-amalg} introduces the necessary concepts from symbolic dynamics and the coefficientwise representation of symbolic matrices. Section~\ref{DecompositionTheorem} develops the algebraic framework for simultaneous splitting. Section~\ref{Sec:pair} establishes the decoding-window certificates, while Section~\ref{Sec:coding} integrates these results into the construction and certification of finite-state encoders. Section~\ref{Sec:results} presents numerical results for classical RLL constraints and DNA data storage, and Section~\ref{Sec:conclusions} discusses the conclusions and directions for future work. Detailed proofs, additional algebraic results, illustrative examples, and supplementary numerical experiments are provided in the Supplementary Material; sections, statements, figures and tables whose numbers begin with S refer to it.

\section[Mathematical framework for labeled graphs and state splitting]{Mathematical framework for labeled graphs and state splitting} \label{splitting}  \label{Sec:split-amalg}
To connect the construction of constrained encoders with their algebraic and decoding properties, we first introduce a mathematical representation that retains both the state-transition structure and the associated output labels. We describe constrained systems through labeled graph presentations (Section~\ref{sec:shifts}) and express these presentations in terms of symbolic matrices and their coefficient matrices (Section~\ref{sec:symbolic}). We then formulate state splitting and amalgamation as simultaneous matrix factorizations (Section~\ref{sec:simsplit}), providing the foundation for the subsequent analysis of label-preserving transformations and decoding properties. Additional background, illustrative examples, and technical details are provided in Section~S1 of the Supplementary Material; the terminology of symbolic dynamics follows \cite{lind1995introduction}.

\subsection[Constrained systems and labeled graph presentations]{Constrained systems and labeled graph presentations}\label{sec:shifts}
The sequence constraints considered in this work can be represented by shift spaces, while their finite-state realizations are described by labeled graphs. We first introduce these representations and distinguish the underlying state-transition dynamics from the observable output sequences, a distinction that is essential to both state splitting and local decoding.

Let $\mathcal L$ be a finite alphabet, and let $\mathcal L^{\mathbb Z}$ be the set of bi-infinite sequences $x=(x_i)_{i\in\mathbb Z}$ over $\mathcal L$. The \emph{shift map} $\sigma:\mathcal L^{\mathbb Z}\to\mathcal L^{\mathbb Z}$ is $(\sigma(x))_i=x_{i+1}$. A \emph{word} (or block) is a finite sequence of symbols, and a word $w$ \emph{occurs} in $x$ if $w=x_ix_{i+1}\cdots x_{i+k-1}$ for some $i$. A \emph{shift space} is the set $X\subseteq\mathcal L^{\mathbb Z}$ of all sequences in which no word of some set $\mathcal F$ of \emph{forbidden words} occurs; it is a \emph{shift of finite type} (SFT) if $\mathcal F$ can be chosen finite, and the \emph{full shift} is $\mathcal L^{\mathbb Z}$ itself. We write $\mathcal B_n(X)$ for the set of words of length $n$ that occur in points of $X$, and $\mathcal B(X)=\bigcup_{n\ge1}\mathcal B_n(X)$ for the \emph{language} of $X$, the set of all words that occur in points of $X$. The \emph{entropy} of $X$ is $h(X)=\lim_{n\to\infty}\frac1n\log|\mathcal B_n(X)|$, where $\log$ is the natural logarithm.

A \emph{graph} $G$ has a finite vertex set $\mathcal V$ and a finite edge set $\mathcal E$; each edge $e$ has an initial vertex $s(e)$ and a terminal vertex $t(e)$, and multiple edges and loops are allowed. A \emph{path} is a sequence of edges $e_1\cdots e_k$ with $t(e_j)=s(e_{j+1})$. The graph is \emph{irreducible} (strongly connected) if there is a path from every vertex to every other vertex. It is \emph{essential} if every vertex has at least one in-edge and at least one out-edge; then every finite path extends to a bi-infinite path. Removing the vertices that lie on no bi-infinite path does not change $X_G$. The \emph{edge shift} of $G$ is the shift space over the alphabet $\mathcal E$
\[
X_G=\big\{(e_i)_{i\in\mathbb Z}\in\mathcal E^{\mathbb Z}:\ t(e_i)=s(e_{i+1})\ \text{for all } i\in\mathbb Z\big\}.
\]
It is a shift of finite type, with the forbidden words $ef$ for $t(e)\ne s(f)$. We write $\lambda_M$ for the spectral radius of a square nonnegative matrix $M$. If $G$ is irreducible with adjacency matrix $M$, then $h(X_G)=\log\lambda_M$ \cite[Chapter~4]{lind1995introduction}.

An edge shift records the individual edges traversed along a path. In many applications, however, only symbols attached to the edges are observed, and different paths may produce the same sequence of symbols. This leads to labeled graphs and sofic shifts. A \emph{labeled graph} $\mathcal G=(G,\ell)$ is a graph $G$ together with a labeling $\ell:\mathcal E\to\mathcal L$; different edges may carry the same label. The label of a path $e_1\cdots e_k$ is the word $\ell(e_1)\cdots\ell(e_k)$. The labeling induces the labeling map
\[
\mathcal L_{\mathcal G}:X_G\to\mathcal L^{\mathbb Z},\qquad \big(\mathcal L_{\mathcal G}(x)\big)_i=\ell(e_i)\quad\text{for } x=(e_i)_{i\in\mathbb Z},
\]
and the \emph{shift space presented by} $\mathcal G$ is $X_{\mathcal G}=\mathcal L_{\mathcal G}(X_G)$, the set of label sequences of bi-infinite paths. If $G$ is essential, every finite path extends to a bi-infinite path, so $\mathcal B(X_{\mathcal G})$ is exactly the set of labels of finite paths of $\mathcal G$; this is used for the certificate of Proposition~\ref{prop:cert}. A shift space is \emph{sofic} if it is presented by some labeled graph \cite[Section~3.2]{lind1995introduction}. Every shift of finite type is sofic, but not conversely; an example is the even shift (Section~S1.1, Figure~S1).

A labeled graph is \emph{right-resolving} if the out-edges of each vertex carry distinct labels. Then $h(X_{\mathcal G})=h(X_G)$, which equals $\log\lambda_M$ for irreducible $G$ (Section~S1.1). In coding theory entropy is measured in bits: the \emph{capacity} of $X$ is $\mathrm{cap}(X)=h(X)/\log 2=\lim_{n\to\infty}\frac1n\log_2|\mathcal B_n(X)|$, in bits per symbol (Section~\ref{Sec:coding}). Constrained systems, such as the run-length-limited and DNA constraints of Section~\ref{Sec:coding}, are sofic shifts presented by right-resolving labeled graphs.

Throughout the paper we distinguish the \emph{underlying edge shift} $X_G$ of a labeled graph from the sofic shift $X_{\mathcal G}$ that it presents. For example, let $G$ have one vertex and two loops $e_1,e_2$, both labeled $a$. Then $X_G=\{e_1,e_2\}^{\mathbb Z}$ is the full shift on two symbols, with $h(X_G)=\log 2$, while $X_{\mathcal G}=\{a^\infty\}$ is a single fixed point, with entropy $0$. Different labeled graphs may present the same sofic shift although their underlying edge shifts are not conjugate (Example~S4(ii)). Several results below, in particular Theorem~\ref{thm decomposition} and Proposition~S11, concern codes between the underlying edge shifts that commute with the labelings; such a code induces a statement about the presented sofic shifts, but not conversely.

Finally, we recall the maps between shift spaces. Let $X$ and $Y$ be shift spaces. A map $\phi:X\to Y$ is a \emph{sliding block code} with memory $m$ and anticipation $n$ if there is a map $\Phi:\mathcal B_{m+n+1}(X)\to\mathcal L_Y$ to the alphabet of $Y$ with $(\phi(x))_i=\Phi(x_{i-m}\cdots x_{i+n})$ for all $x$ and $i$; it is a \emph{$1$-block code} if $m=n=0$, as is the labeling map $\mathcal L_{\mathcal G}$. An onto sliding block code is a \emph{factor code}, and a bijective one is a \emph{conjugacy}; the inverse of a conjugacy is again a sliding block code. Conjugate shift spaces have the same entropy.

\textbf{Splitting and conjugacy.} State splitting and its inverse, amalgamation, are classical operations in symbolic dynamics that preserve the conjugacy class of the underlying edge shift \cite{williams1973classification,lind1995introduction}. Their algebraic formulation is closely related to strong shift equivalence, that is, to chains of elementary equivalences $M=RS$, $N=SR$ of nonnegative integral matrices. Additional background on Williams' classification theory and its extension to sofic shifts \cite{nasu1986topological} is provided in Section~S1.1.

\subsection[Symbolic matrices and labeled paths]{Symbolic matrices and labeled paths}\label{sec:symbolic}

{Let $\mathcal G=(G,\ell)$ be a labeled graph with vertex set $\mathcal V$, edge set $\mathcal E$ and label alphabet $\mathcal L$ (Section~\ref{sec:shifts}).}
{For each $a\in\mathcal L$ the \textbf{coefficient matrix} $A_a$ is the nonnegative integral matrix
\[
A_a(I,J)=\big|\{e\in\mathcal E:\ s(e)=I,\ t(e)=J,\ \ell(e)=a\}\big|,
\]
which records the edges carrying the label $a$. The \textbf{symbolic adjacency matrix} of $\mathcal G$ is the formal sum
\begin{equation}\label{symbolicmatrix}
A_{\mathcal G}=\sum_{a\in\mathcal L}aA_a .
\end{equation}
Its $(I,J)$ entry is the formal sum of the labels of the edges from $I$ to $J$, with multiplicities, and it is $0$ (the zero formal sum) if there is no such edge. The integral adjacency matrix of the underlying graph is recovered as $M_G=\sum_{a\in\mathcal L}A_a$; the symbolic matrix retains, in addition, the labels.} A graph with four labels and its coefficient matrices are worked out in Section~S1.2 (Figure~S2).

{Unlike scalar coefficients, labels are formal symbols whose multiplication is concatenation of words, so the order of labels must be retained when symbolic matrices are multiplied. Following Boyle and Krieger \cite{boyle1988almost}, we write a symbolic matrix as a formal sum of labels times coefficient matrices; this separates the connectivity of the individual labels while keeping the common vertex set.} For a nonempty word $w=b_1b_2\cdots b_k$ over $\mathcal L$ ($b_j\in\mathcal L$, repetitions allowed) the \textbf{word matrix} is
\[
A_w=A_{b_1}A_{b_2}\cdots A_{b_k};
\]
its entry $A_w(I,J)$ is the number of paths from $I$ to $J$ whose label is $w$. Word matrices are used for the mixed-label traces of Section~\ref{DecompositionTheorem}, for pairs of paths with the same label in Section~\ref{Sec:pair} and for the block presentations of Section~\ref{Sec:coding}.

{\textbf{Notation.} For a nonnegative integral matrix $M$ we write $X_M$ for the edge shift of the graph with adjacency matrix $M$. For a symbolic matrix $A=\sum_a aA_a$ we write $G_A$ for its underlying graph, whose adjacency matrix is $M_A=\sum_aA_a$, $X_{G_A}$ for the underlying edge shift, $\mathcal L_A:X_{G_A}\to X_A$ for the labeling code and $X_A=\mathcal L_A(X_{G_A})$ for the sofic shift presented by $A$. Thus $X_{A_a}$ is the edge shift of the subgraph of the edges labeled $a$. We say that $A$ is right-resolving, irreducible, and so on, if its labeled graph is.}

Although the coefficientwise representation separates transitions according to their labels, the matrices $A_a$ are defined on a common vertex set. Consequently, admissible words depend on products of different coefficient matrices, rather than on the individual matrices alone. This observation motivates the simultaneous matrix transformations introduced in the next subsection.

\subsection[Simultaneous state splitting and amalgamation]{Simultaneous state splitting and amalgamation}\label{sec:simsplit}
{State splitting replaces a vertex by several copies and redistributes its incident edges. In an \emph{out-splitting} of a labeled graph \cite[Section~2.4]{lind1995introduction}, the out-edges of every vertex $I$ are partitioned into classes $\mathcal E_I^1,\ldots,\mathcal E_I^{m(I)}$; the vertex $I$ is replaced by copies $I^1,\ldots,I^{m(I)}$, the copy $I^k$ receives the out-edges of the class $\mathcal E_I^k$, and every edge entering $I$ is copied to every copy of $I$, with its label. An \emph{in-splitting} is defined in the same way from partitions of the in-edges, and the inverse operations are the out- and in-amalgamations; the construction at the level of individual edges, with examples, is given in Section~S1.3. Here we formulate state splitting algebraically in terms of the coefficient matrices. The central observation is that the splitting determines one connecting matrix, common to all labels.}

{\begin{defn}\label{defn:division}
A matrix $S\in\{0,1\}^{n\times m}$ is a \textbf{division matrix} if every column contains exactly one entry $1$ and every row contains at least one entry $1$. A matrix $V\in\{0,1\}^{m\times n}$ is an \textbf{amalgamation matrix} if its transpose is a division matrix.
\end{defn}
A division matrix $S$ determines the surjection $\pi:\{1,\ldots,m\}\to\{1,\ldots,n\}$ with $S(v,w)=1$ if and only if $\pi(w)=v$. For an out-splitting by a partition $\mathcal P$, with vertex set $\mathcal V$ before and $\mathcal W$ after the splitting, the \emph{division matrix of the splitting} is the $\mathcal V\times\mathcal W$ matrix with $S(I,J^k)=1$ if $I=J$ and $0$ otherwise, that is, $\pi$ sends each copy $J^k$ to $J$ \cite[Section~2.4]{lind1995introduction}; for an in-splitting the amalgamation matrix of the splitting is defined in the same way, with rows indexed by the new vertices.}

\begin{defn}\label{SSE}

{Let $A$ and $B$ be square symbolic matrices, not necessarily of the same size.
\begin{enumerate}
\item An \textbf{elementary symbolic refactorization} from $A$ to $B$ is a pair $(R,S)$ with $A=SR$ and $B=RS$, where one of the factors is symbolic and the other is a nonnegative integral matrix.
\item Let $A$ be $n\times n$ and $B$ be $m\times m$. If $A=SR$ and $B=RS$, that is, $A_a=SR_a$ and $B_a=R_aS$ for every label $a$, with an $n\times m$ division matrix $S$ and an $m\times n$ symbolic matrix $R=\sum_a aR_a$, then $B$ is an \textbf{elementary simultaneous out-splitting} of $A$, and $A$ is an \textbf{elementary simultaneous out-amalgamation} of $B$; we write $A\threesim B$. If $A=TV$ and $B=VT$, that is, $A_a=T_aV$ and $B_a=VT_a$, with an $m\times n$ amalgamation matrix $V$ and an $n\times m$ symbolic matrix $T=\sum_a aT_a$, then $B$ is an \textbf{elementary simultaneous in-splitting} of $A$, and $A$ is an \textbf{elementary simultaneous in-amalgamation} of $B$.
\item $A$ and $B$ are \textbf{splitting equivalent} with lag $\ell$, $A\approx B$, if there is a chain $A=A^0,A^1,\ldots,A^{\ell}=B$ of symbolic matrices in which every step is an elementary simultaneous splitting or amalgamation.
\end{enumerate}
Since $S$ is integral, $A=SR$ means $A_a=SR_a$ for every label $a$: the integral factor is common to all labels. The matrix $S$ records the common relationship between the original vertices and their copies, whereas the matrices $R_a$ describe how transitions carrying each label are distributed among the split vertices. We do not call these restricted relations strong shift equivalence; in the classical relation the factors need not be division or amalgamation matrices \cite{williams1973classification,lind1995introduction}, and for symbolic matrices a more general notion is used by Nasu \cite{nasu1986topological}.

These are algebraic factorizations. A zero row of $R$ (a zero column of $T$) corresponds to an empty partition class, that is, to a split vertex without out-edges (in-edges); such factorizations are needed in Proposition~\ref{prop:pairsplit}. If $R$ has no zero row (if $T$ has no zero column), we speak of a \textbf{graph out-splitting} (\textbf{graph in-splitting}); by Proposition~\ref{prop:outsplit} these are exactly the out-splittings (in-splittings) of the labeled graph with nonempty partition classes.}
\end{defn}

Following Boyle et al.\ \cite{boyle2013path}, an elementary simultaneous out-splitting is also called an \emph{elementary row splitting}, and an elementary simultaneous in-splitting an \emph{elementary column splitting}.

{\begin{prop}\label{prop:outsplit}
Let $A=\sum_{a\in\mathcal L}aA_a$ and $B=\sum_{a\in\mathcal L}aB_a$ be symbolic matrices of sizes $n\times n$ and $m\times m$. Then $B$ is obtained from $A$ by an out-splitting with nonempty partition classes if and only if there are a division matrix $S\in\{0,1\}^{n\times m}$ and a symbolic matrix $R=\sum_{a\in\mathcal L}aR_a$, $R_a\in\mathbb N_0^{m\times n}$, with no zero row, such that
\[
A_a=SR_a,\qquad B_a=R_aS\qquad\text{for every }a\in\mathcal L;
\]
equivalently, $A=SR$ and $B=RS$.
\end{prop}

}

{By transposition, $B$ is obtained from $A$ by an in-splitting with nonempty partition classes if and only if
\[
A_a=T_aV,\qquad B_a=VT_a\qquad\text{for every }a\in\mathcal L,
\]
where $V$ is an $m\times n$ amalgamation matrix and the $n\times m$ symbolic matrix $T=\sum_a aT_a$ has no zero column; this is Proposition~\ref{prop:outsplit} applied to the transposed matrices $A^{\top}=V^{\top}T^{\top}$ and $B^{\top}=T^{\top}V^{\top}$.}

Proposition~\ref{prop:outsplit} identifies label-preserving graph splittings with matrix factorizations in which the connecting matrix is common to all labels. This provides the algebraic foundation for the next section, where we investigate the dynamical properties preserved by such transformations and demonstrate why analogous relations established separately for individual labels are insufficient.

\section[Preservation of labeled dynamics under simultaneous splitting]{Preservation of labeled dynamics under simultaneous splitting} \label{DecompositionTheorem}

{The simultaneous factorizations introduced in Section~\ref{sec:simsplit} provide a mechanism for modifying the internal structure of labeled graph presentations. We now investigate their dynamical consequences. In particular, we establish that simultaneous splittings induce label-preserving conjugacies (Theorem~\ref{thm decomposition}), demonstrate why independent coefficientwise transformations are insufficient (Example~\ref{ex:labelwise}), and introduce mixed-label traces as algebraic obstructions to such transformations (Proposition~\ref{prop:traces}). These results provide the foundation for the encoder construction in Section~\ref{Sec:coding}. Throughout this section, $A=\sum_{a\in\mathcal L}aA_a$ and $B=\sum_{a\in\mathcal L}aB_a$ are symbolic matrices over a common alphabet $\mathcal L$.}

{\begin{defn}\label{defn:simdec}
Two symbolic matrices $A$ and $B$ over the same alphabet $\mathcal L$ are \textbf{simultaneously decomposable} if they are splitting equivalent in the sense of Definition~\ref{SSE}.
\end{defn}
Thus simultaneous decomposability requires a single chain $A=A^0,\allowbreak A^1,\allowbreak\ldots,\allowbreak A^m=B$ of symbolic matrices in which every step is an elementary simultaneous out- or in-splitting or amalgamation, with a division or amalgamation matrix that does not depend on the label. This is stronger than the existence of separate splitting and amalgamation chains for each pair of coefficient matrices $A_a$ and $B_a$. The following theorem establishes its dynamical significance.
}

\begin{thm}[{Label-preserving conjugacy under simultaneous splitting}]\label{thm decomposition}
{Let $A$ and $B$ be simultaneously decomposable symbolic matrices over the same alphabet $\mathcal L$. Then there is a conjugacy $\phi:X_{G_A}\to X_{G_B}$ of the underlying edge shifts such that
\[
\mathcal L_B\circ\phi=\mathcal L_A .
\]
In particular, $A$ and $B$ present the same sofic shift, $X_A=X_B$.}

\end{thm}

{Theorem~\ref{thm decomposition} establishes that simultaneous state splitting preserves not only the constrained system presented by a labeled graph but also its underlying edge dynamics, through a label-preserving conjugacy (Figure~S4). From the perspective of constrained coding, this allows the internal state structure of a presentation to be modified without changing the admissible output sequences or the capacity of the constrained system. This preservation property is particularly important for the encoder construction in Section~\ref{Sec:coding}, where successive state splittings are used to obtain a graph supporting a prescribed coding rate. The theorem is the symbolic-matrix form of a classical property of state splitting, and the label-preserving conjugacy extends to general elementary symbolic refactorizations through the classical bipartite construction (Remark~S3). The converse is not asserted: equality of the presented sofic shifts does not imply simultaneous decomposability, since different presentations of the same sofic shift may have non-conjugate underlying edge shifts (Example~S4(ii)). Nor do we claim an analogue of Williams' Decomposition Theorem, namely that every label-preserving conjugacy arises from simultaneous splittings.}

{The requirement of a common connecting matrix cannot be replaced by conjugacy of the edge shifts of the individual coefficient matrices, as the following example demonstrates.}
    {
    	\begin{example}\label{ex:labelwise}
    		Let
\begin{align*}
A&=\begin{bmatrix}
a_1 & 0 \\
0 & a_2
\end{bmatrix}
=
a_1\begin{bmatrix}
1 & 0 \\
0 & 0
\end{bmatrix}
+
a_2\begin{bmatrix}
0 & 0 \\
0 & 1
\end{bmatrix},\quad \\
B&=\begin{bmatrix}
0 & 0 \\
0 & a_1+a_2
\end{bmatrix}
=
a_1\begin{bmatrix}
0 & 0 \\
0 & 1
\end{bmatrix}
+
a_2\begin{bmatrix}
0 & 0 \\
0 & 1
\end{bmatrix}
\end{align*}
Here, {the edge shifts $X_{A_1}$ and $X_{B_1}$ are conjugate (each is a single fixed point)}, indeed $B_1=Q^{-1}A_1Q$ for the permutation matrix $Q=\left[\begin{smallmatrix}0&1\\1&0\end{smallmatrix}\right]$, and $A_2=B_2$; however, {the sofic shifts $X_A$ and $X_B$ are not conjugate}. {Indeed, $A$ presents the sofic shift $\{a_1^\infty, a_2^\infty\}$ consisting of two fixed points, which has entropy $0$, while $B$ presents the full shift on $\{a_1,a_2\}$, which has entropy $\log 2$.}
\end{example}
}
{Example~\ref{ex:labelwise} demonstrates that the relative arrangement of label-specific transitions on the common vertex set is essential to the dynamics of a labeled presentation. Although the corresponding coefficient matrices of $A$ and $B$ are permutation-similar, their mixed products need not preserve the same information. This motivates the use of the word matrices of Section~\ref{sec:symbolic} to construct algebraic invariants that capture interactions among different labels. For a nonempty word $w=b_1\cdots b_k$ over $\mathcal L$, we define the \textbf{mixed-label trace} by
\begin{equation}\label{eq:mixed_trace}
T_w(A)=\operatorname{tr}(A_w)=\operatorname{tr}(A_{b_1}\cdots A_{b_k}).
\end{equation}
It counts the closed edge paths carrying the word $w$, with a distinguished starting position, and is invariant under elementary symbolic refactorizations.
\begin{prop}[Invariance of mixed-label traces]\label{prop:traces}
Let $A$ and $B$ be symbolic matrices connected by a finite chain of elementary symbolic refactorizations (Definition~\ref{SSE}). Then $T_w(A)=T_w(B)$ for every nonempty word $w\in\mathcal L^*$. In particular, mixed-label traces are invariant under simultaneous splitting and amalgamation.
\end{prop}

The reason is the cyclic invariance of the trace together with the common connecting matrix. For one step $A=SR$, $B=RS$ with $S$ integral, $A_a=SR_a$ and $B_a=R_aS$ for every label, so that
\[
T_w(A)=\operatorname{tr}\big(SR_{b_1}SR_{b_2}\cdots SR_{b_k}\big)=\operatorname{tr}\big(R_{b_1}SR_{b_2}S\cdots R_{b_k}S\big)=T_w(B);
\]
the case of an integral factor $R$ is the same, and the complete proof is given in Section~S2.

The traces $T_w$ with $w=a^k$ only see the single coefficient matrices. In Example~\ref{ex:labelwise}, $T_{a_i^k}(A)=T_{a_i^k}(B)=1$ for all $i$ and $k$, but
\[
T_{a_1a_2}(A)=\operatorname{tr}(A_1A_2)=0\neq 1=\operatorname{tr}(B_1B_2)=T_{a_1a_2}(B).
\]
Thus, although the individual coefficient matrices have the same periodic-point counts, a mixed-label trace distinguishes the labeled graphs. Proposition~\ref{prop:traces} gives an algebraic obstruction: if $T_w(A)\neq T_w(B)$ for some nonempty word $w$, then $A$ and $B$ are not simultaneously decomposable, and not even connected by elementary symbolic refactorizations. Equality of all mixed-label traces is a necessary condition; we make no sufficiency claim. Moreover, the traces are invariants of the labeled presentation, not of the presented sofic shift alone: $[2a]$ and $[a]$ both present $\{a^\infty\}$ but have different traces (Remark~S2).

The importance of common connecting matrices extends beyond simultaneous state splitting. In the Supplementary Material, we develop additional results on symbolic diagonal refactorization (Proposition~S7), unimodular simultaneous similarity (Theorem~S9), and label-preserving right-covering maps (Proposition~S11); see Sections~S3 and~S4. These results further demonstrate that algebraic and dynamical relations established separately for individual coefficient matrices need not extend to the complete labeled presentation (Examples~S3 and~S4).

For constrained encoder construction, however, preserving the admissible label sequences is only one part of the problem. It is also necessary to determine whether the underlying transitions and input information can be recovered from a finite window of output labels. As we show in the next section, decoding ambiguities may arise from interactions between different labels, even when the individual coefficient graphs have favorable decoding properties. This motivates an exact characterization of decoding windows based on the complete symbolic-matrix representation.
}

{\section[Exact characterization of decoding windows]{Exact characterization of decoding windows} \label{Sec:pair}

{Whether the edges of a labeled graph can be recovered from finitely many output labels depends on interactions between different labels and cannot, in general, be determined from the coefficient matrices separately (Example~\ref{ex:rc} below). To capture these interactions, we introduce the label-pair matrix, which records pairs of paths carrying identical label sequences. It provides exact criteria for the right-closing delay, for sliding-block decoding windows and for the recovery of input tags.}

Let $\mathcal G$ be a labeled graph with vertex set $\mathcal V$, $|\mathcal V|=N$, and symbolic matrix $A=\sum_{a\in\mathcal L} aA_a$. Recall that $\mathcal G$ is \emph{right-closing with delay $D$} if any two paths of length $D+1$ that start at the same vertex and carry the same label have the same initial edge, and that $\mathcal G$ is \emph{$(m,\alpha)$-definite} if any two paths of length $m+\alpha+1$ that carry the same label have the same $(m+1)$-st edge \cite{lind1995introduction}. A right-resolving graph is right-closing with delay $0$. {The two notions answer different questions. Right-closing delay measures how much future output is needed to distinguish the edges leaving a \emph{known} state. Definiteness addresses a stronger, state-independent recovery problem: the central edge must be determined from a finite window of output labels, without knowledge of the underlying state.} A third question arises when the edges carry input tags: only the tag of the central edge has to be recovered. For constrained coding, recovering the input tag is ultimately sufficient, even when the corresponding encoder edge cannot be uniquely identified (Proposition~\ref{rem:tags}).

\begin{example}\label{ex:rc}
Let $\mathcal G$ have vertices $s,u,v$, edges $s\to u$ and $s\to v$ labeled $a$, loops at $u$ and at $v$ labeled $b$, and edges $u\to s$ and $v\to s$ labeled $c$:
\[
A=a\begin{bmatrix}0&1&1\\0&0&0\\0&0&0\end{bmatrix}+b\begin{bmatrix}0&0&0\\0&1&0\\0&0&1\end{bmatrix}+c\begin{bmatrix}0&0&0\\1&0&0\\1&0&0\end{bmatrix}.
\]
The graph $\mathcal G$ is strongly connected. The graph of $A_a$ has no path of length $2$, so it is right-closing with delay $1$ (the condition on paths of length $2$ is vacuous), and the graphs of $A_b$ and $A_c$ are right-resolving. However, for every $D$ the two paths with label $ab^D$ from $s$, through $u$ and through $v$, have different initial edges, so $\mathcal G$ is not right-closing.
\end{example}
Example~\ref{ex:rc} shows that decoding ambiguities can arise through successive edges carrying different labels, even when each coefficient graph is right-closing. Consequently, a test that examines the labels independently cannot characterize the right-closing property of the complete presentation; the following matrix records exactly these cross-label interactions.

\begin{defn}
The \textbf{label-pair matrix} of $A$ is the $N^2\times N^2$ nonnegative integral matrix
\[
P_A=\sum_{a\in\mathcal L} A_a\otimes A_a ,
\]
indexed by $\mathcal V\times\mathcal V$. Let $\Delta(A_a)$ denote the $N^2\times N^2$ matrix with $\Delta(A_a)\big((I,I),(J,J)\big)=A_a(I,J)$ and all other entries $0$, and put $P_A^{\neq}=P_A-\sum_a\Delta(A_a)$. {Here $\otimes$ is the Kronecker product, and below $\mathrm{nnz}(M)$ denotes the number of nonzero entries of a matrix $M$.}
\end{defn}

By definition, $P_A\big((I,J),(I',J')\big)=\sum_a A_a(I,I')A_a(J,J')$ is the number of ordered pairs of edges $(e,f)$ with the same label, $e$ from $I$ to $I'$ and $f$ from $J$ to $J'$; the matrix $P_A^{\neq}$ counts only the pairs with $e\neq f$. Thus $P_A$ records all synchronized edge pairs, while $P_A^{\neq}$ identifies potential edge-decoding ambiguities. By the mixed-product property of the Kronecker product,
\[
P_A^{\ell}=\sum_{|w|=\ell} A_w\otimes A_w,\qquad A_w=A_{w_1}A_{w_2}\cdots A_{w_\ell},
\]
so $P_A^\ell$ counts pairs of paths of length $\ell$ carrying identical words, summed over all words of length $\ell${; a particular word $w$ contributes the term $A_w\otimes A_w$}. Note that $P_A$ is built from all {coefficient matrices} at once; it is the matrix form of the label product graph \cite{lind1995introduction}, which follows two paths at once under the requirement that their labels agree. For a vertex $u\in\mathcal V\times\mathcal V$ define
\begin{gather*}
\rho(u)=\sup\{\ell\ge 0:\ \text{row } u \text{ of } P_A^{\ell} \text{ is nonzero}\},\\
\lambda(u)=\sup\{\ell\ge 0:\ \text{column } u \text{ of } P_A^{\ell} \text{ is nonzero}\},
\end{gather*}
with values in $\mathbb N_0\cup\{\infty\}$. The quantities $\lambda(u)$ and $\rho(u)$ measure the maximum lengths of synchronized path segments ending and starting at $u$, respectively. An ambiguous edge pair can therefore remain indistinguishable over a decoding window only when it admits synchronized extensions of sufficient length in both directions. This observation provides the basis for the following exact characterization.

\begin{thm}\label{thm:pair}
Let $A=\sum_a aA_a$ be the symbolic matrix of a labeled graph $\mathcal G$, and let $m,\alpha\ge0$ be integers.
\begin{enumerate}
\item $\mathcal G$ is right-closing with delay $D$ if and only if $\rho(u')\le D-1$ for every $I\in\mathcal V$ and every $u'$ with $P_A^{\neq}\big((I,I),u'\big)>0$. The smallest delay is $D_{\min}=\max\big(\rho(u')+1\big)$ over these $u'$ (and $D_{\min}=0$ if there are none){; $D_{\min}=\infty$ means that $\mathcal G$ is not right-closing}.
\item $\mathcal G$ is $(m,\alpha)$-definite if and only if, for every pair $(u,u')$ with $P_A^{\neq}(u,u')>0$, either $\lambda(u)<m$ or $\rho(u')<\alpha$.
\item {For $\alpha\ge 0$ put
\[
m_{\min}(\alpha)=1+\max\big\{\lambda(u):\ P_A^{\neq}(u,u')>0,\ \rho(u')\ge\alpha\big\},\qquad \max\varnothing=-1 .
\]
Here $m_{\min}(\alpha)=\infty$ if $\lambda(u)=\infty$ for some pair in the set; this means that no finite memory works with anticipation $\alpha$. Then $\mathcal G$ is $(m,\alpha)$-definite if and only if $m\ge m_{\min}(\alpha)$. The function $m_{\min}$ is nonincreasing and takes finitely many values, so the set of all admissible windows is described by finitely many Pareto-minimal pairs $(m,\alpha)$. Given the sparse matrices $P_A$ and $P_A^{\neq}$, the functions $\rho$ and $\lambda$, the delay $D_{\min}$ and the whole function $m_{\min}$, hence all Pareto-minimal windows, can be computed in time $O(N^2+\mathrm{nnz}(P_A))$ with unit-cost arithmetic. Constructing $P_A$ and $P_A^{\neq}$ from the coefficient matrices takes $O(N^2+\sum_a\mathrm{nnz}(A_a)^2)$ operations.}
\end{enumerate}
\end{thm}

Theorem~\ref{thm:pair} characterizes the entire set of admissible decoding windows, rather than testing a single prescribed window. Since increasing memory or anticipation cannot destroy definiteness, the Pareto-minimal pairs describe the possible trade-offs between past and future output information. This characterization allows candidate encoders to be compared according to their decoding-window requirements during the construction process.

\begin{prop}[{Tag-decoding windows}]\label{rem:tags}
{Let $\tau$ assign an input tag to every edge of $\mathcal G$, and let $A_{a,t}$ count the edges with label $a$ and tag $t$, so that $A_a=\sum_tA_{a,t}$. Put
\[
P_A^{\tau}=\sum_a\sum_{t\neq s}A_{a,t}\otimes A_{a,s}=P_A-\sum_{a,t}A_{a,t}\otimes A_{a,t},
\]
which counts the pairs of edges $(e,f)$ with the same label and $\tau(e)\neq\tau(f)$. Then the tag of the $(m+1)$-st edge is determined by the label of every path of length $m+\alpha+1$ if and only if, for every pair $(u,u')$ with $P_A^{\tau}(u,u')>0$, either $\lambda(u)<m$ or $\rho(u')<\alpha$, where $\lambda$ and $\rho$ are computed from $P_A$ as before. Parts (2) and (3) of Theorem~\ref{thm:pair} hold with $P_A^\tau$ in place of $P^{\neq}_A$.}
\end{prop}

Since $P_A^\tau\le P_A^{\neq}$ entrywise, every admissible edge-decoding window is also admissible for tag decoding, but the converse need not hold. Recovering input information may therefore require a shorter output window than reconstructing the underlying encoder edge. This distinction is exploited in the encoder optimization and numerical comparisons presented below. The complexity bound of Theorem~\ref{thm:pair} applies to the analysis of a given matrix $P_A^\tau$; constructing $P_A^\tau$ requires the tag-resolved coefficient matrices $A_{a,t}$ (Section~S5).

{We next examine how simultaneous state splitting affects the decoding properties of a labeled graph. The following proposition gives a uniform bound on the increase of the right-closing delay after one out-splitting.}

\begin{prop}\label{prop:delay}
Let $\mathcal G$ be right-closing with delay $D$, and let $\mathcal H$ be obtained from $\mathcal G$ by a simultaneous out-splitting, that is, $A_a=SR_a$ and $B_a=R_aS$ for all labels $a$ with one division matrix $S$. Then $\mathcal H$ is right-closing with delay at most $D+1$. In particular, if $\mathcal G$ is right-resolving, then after $r$ rounds of simultaneous out-splitting the graph is right-closing with delay at most $r$.
\end{prop}

Thus successive simultaneous out-splittings preserve right-closing and provide an a priori bound on the resulting delay. The state-independent tag-decoding window, however, must still be determined separately using Proposition~\ref{rem:tags}.

{Simultaneous splittings are also compatible with the label-pair matrix itself.}
\begin{prop}\label{prop:pairsplit}
{Let $A_a=SR_a$ and $B_a=R_aS$ for all labels $a$, with one division matrix $S$, and put $Q=\sum_aR_a\otimes R_a$. Then
\[
P_A=(S\otimes S)\,Q,\qquad P_B=Q\,(S\otimes S),
\]
and $S\otimes S$ is a division matrix. Hence the label-pair graph of $B$ is obtained from the label-pair graph of $A$ by an elementary row splitting in which empty partition classes are allowed; their edge shifts are conjugate and $P_A$, $P_B$ have the same nonzero spectrum, with multiplicities. Moreover $\operatorname{tr}(P_A^\ell)=\sum_{|w|=\ell}T_w(A)^2$ for every $\ell\ge1$.}
\end{prop}

Although the label-pair matrix transforms through an induced elementary splitting, the corresponding ambiguity matrices and admissible decoding windows need not be preserved. Proposition~\ref{prop:pairsplit} establishes compatibility between the algebraic and decoding representations rather than invariance of the decoding properties.

The results of this section provide exact criteria for evaluating the decoding properties of labeled graph presentations and characterize how these properties are related to simultaneous state splitting. Together with the preservation results of Section~\ref{DecompositionTheorem}, they allow graph presentations to be modified while retaining the constrained system and subsequently assessing their decoding requirements. In the next section, we combine these results with exact constraint verification and state-complexity bounds to construct and certify finite-state encoders at prescribed coding rates.

}

{\section[Construction and certification of constrained encoders]{Construction and certification of constrained encoders} \label{Sec:coding}

\subsection[Encoder design problem]{Encoder design problem}\label{sec:encoders}
We now combine the preservation results of Section~\ref{DecompositionTheorem} with the decoding certificates of Section~\ref{Sec:pair} to construct finite-state encoders at prescribed coding rates. Let $X$ be a \emph{constrained system}, that is, a sofic shift presented by an essential, right-resolving labeled graph $\mathcal G$, with capacity $\mathrm{cap}(X)=\log_2\lambda_{M_G}$, $M_G=\sum_aA_a$ (Section~\ref{sec:shifts}). Given a rate $p/q\le\mathrm{cap}(X)$, the objective is a lossless finite-state encoder that generates only admissible sequences, with few states and a short sliding-block decoding window.

A \emph{rate $p\!:\!q$ finite-state encoder} for $X$ is a labeled graph $\mathcal E$ {such that (i)} every state has exactly $2^p$ out-edges, and the out-edges of each state carry distinct \emph{input tags} in $\{0,1\}^p$; {(ii) every edge is labeled by a $q$-block, and the label of every finite path of $\mathcal E$ is a word of $X$; in particular, every bi-infinite output sequence generated by $\mathcal E$ lies in $X$ after concatenation of its output blocks; (iii) $\mathcal E$ is lossless: two distinct paths with the same initial and terminal states have different labels \cite{marcus2001introduction}. Property (iii) follows from a finite right-closing delay (Section~S6.2), which we certify with Theorem~\ref{thm:pair}. Property (ii) is certified exactly by Proposition~\ref{prop:cert} below. We write $n=2^p$ for the number of tags; in this section $n$ is not a matrix size.}

Encoding a stream of $p$-bit tags means following the corresponding edges and writing their labels. If $\mathcal E$ is $(m,\alpha)$-definite {for the tags (Proposition~\ref{rem:tags})}, the tag at time $t$ is determined by the output blocks $w_{t-m},\ldots,w_{t+\alpha}$, which gives a \emph{sliding-block decoder} (Section~S6.5). {If block synchronization is preserved, a substitution in one received block affects only the $m+\alpha+1$ windows that contain it, so at most $m+\alpha+1$ decoded blocks are affected. The encoders limit error propagation but do not correct errors; insertions and deletions destroy synchronization and are not covered by this bound.} A rate $p\!:\!q$ encoder exists if and only if $p/q\le\mathrm{cap}(X)$ \cite{adler1983algorithms,lind1995introduction}. For shifts of finite type, sliding-block decodable encoders exist at every such rate \cite{adler1983algorithms}; see \cite{karabed1988sliding} for extensions to sofic systems. {For a given lossless encoder graph, however, a finite tag-decoding window need not exist, and when it exists it depends on the tag assignment; we therefore certify the window of every constructed encoder, with its tags, by Proposition~\ref{rem:tags}.}

These requirements establish the validity of an encoder, not its quality. For an encoder $\mathcal E$ let $N(\mathcal E)=|\mathcal V(\mathcal E)|$ be its number of states and let $L(\mathcal E)$ be the length of its shortest tag-decoding window, the minimum of $m+\alpha+1$ over the pairs $(m,\alpha)$ admissible for tag decoding (Proposition~\ref{rem:tags}), with $L(\mathcal E)=\infty$ if there is none. At a prescribed coding rate, we seek encoders that are nondominated with respect to $N$ and $L$: an encoder is \emph{dominated} if another one has no more states and no longer window, with strict improvement in at least one of the two.

\subsection{Simultaneous state-splitting construction}\label{sec:construction}
To encode $p$ input bits into $q$ output symbols, we replace the constraint graph by its $q$-th power, so that each transition corresponds to an entire output block, and seek a presentation in which each state supports at least $2^p$ outgoing transitions; an approximate eigenvector guides the necessary redistribution of transitions through state splitting. Let $\mathcal G^q$ be the $q$-th power of $\mathcal G$, whose edges are the paths of length $q$ in $\mathcal G$ and whose labels are $q$-blocks. {It presents the \emph{$q$-th power} $X^q$ of $X$, the shift space over the alphabet of $q$-blocks whose points are the sequences of $X$ cut into consecutive $q$-blocks.} Its symbolic matrix is $A^{(q)}=\sum_{|w|=q} wA_w$, with the word matrices $A_w$ of Section~\ref{sec:symbolic}, and its integral matrix is $M^{(q)}=\sum_{|w|=q}A_w=M_A^q$. Put $n=2^p$. An \emph{$(A^{(q)},n)$-approximate eigenvector} is a nonzero integral vector $x\ge 0$ with $M^{(q)}x\ge nx$; one is found by Franaszek's algorithm \cite{franaszek1982construction}. The entries of $x$ are integer state weights that are redistributed during splitting until a constant-outdegree encoder can be obtained. The Adler--Coppersmith--Hassner (ACH) algorithm \cite{adler1983algorithms} repeatedly applies \emph{$x$-consistent out-splittings}: a vertex $I$ with $x_I>1$ is split into $I^1,I^2$ with weights $x^1+x^2=x_I$, $x^1,x^2\ge 1$, using a partition $\mathcal E_I=\mathcal E^1\cup\mathcal E^2$ of its out-edges with $\sum_{e\in\mathcal E^k}x_{t(e)}\ge n\,x^k$.

\begin{thm}\label{thm:ACH}
Every $x$-consistent out-splitting of $\mathcal G^q$ is a simultaneous splitting in the sense of Definition~\ref{defn:simdec}: there is one division matrix $S$ and integral matrices $R_w$ such that
\[
A_w=SR_w\quad\text{and}\quad B_w=R_wS\qquad\text{for every $q$-block } w,
\]
where $B=\sum_w wB_w$ is the split symbolic matrix. The new weight vector $x'$, with $x'(I^k)=x^k$ and $x'(J)=x_J$ for $J\neq I$, satisfies $Sx'=x$ and $\big(\sum_wB_w\big)x'\ge nx'$. Consequently:
\begin{enumerate}
\item by Theorem~\ref{thm decomposition}, every graph obtained from $\mathcal G^q$ solely through simultaneous $x$-consistent out-splittings presents the same constrained system as $\mathcal G^q$, through a label-preserving conjugacy;
\item if $\mathcal G$ is right-resolving (as are all constraint graphs below), then by Proposition~\ref{prop:delay}, after $r$ rounds the graph is right-closing with delay at most $r$;
\item {if $\mathcal G$ is right-resolving and} all weights lie in $\{0,1\}$, deleting the states of weight $0$ leaves a graph in which every state has at least $n$ out-edges; keeping $n$ of them and assigning tags gives a {lossless} rate $p\!:\!q$ encoder.
\end{enumerate}
\end{thm}

{

The splitting stage therefore preserves $X^q$; deleting the states of weight $0$ and pruning edges may remove admissible sequences, so the final encoder satisfies only $X_{\mathcal E}\subseteq X^q$, which Proposition~\ref{prop:cert} certifies. The implemented search for splitting steps is heuristic and need not succeed for every approximate eigenvector (Section~S6.1).}

\subsection{Exact encoder certification}\label{sec:cert}
The construction generates candidate encoders through state splitting and pruning, but encoder validity must be established independently of the construction choices: every possible output must satisfy the constraint, and the encoded information must be recoverable. We therefore combine an exact constraint-containment test with the decoding certificates of Section~\ref{Sec:pair}. The test tracks all states of the original constraint graph that remain compatible with each output prefix generated by the encoder.
\begin{prop}\label{prop:cert}
{Let $\mathcal G_0$ be an essential labeled graph presenting $X$ (every vertex has in- and out-edges), so that the labels of its finite paths are exactly the words of $X$; let $\mathcal V_0$ be its vertex set, and let $\mathcal E$ be a labeled graph whose edges are labeled by $q$-blocks. For $T\subseteq\mathcal V_0$ and a block $w$, let $T\cdot w$ be the set of terminal vertices of the paths in $\mathcal G_0$ that start in $T$ and carry the label $w$. Let $\Gamma$ be the graph with vertices $(s,T)$, $s$ a state of $\mathcal E$ and $T\subseteq\mathcal V_0$, and an edge $(s,T)\to(t,T\cdot w)$ for every edge $s\to t$ of $\mathcal E$ with label $w$. Then the label of every path of $\mathcal E$ is a word of $X$ if and only if no vertex $(t,\varnothing)$ is reachable in $\Gamma$ from the vertices $(s,\mathcal V_0)$.}
\end{prop}

For the constraint presentations of our experiments the reachable part of $\Gamma$ has at most a few hundred vertices; in the worst case $\Gamma$ has $N(\mathcal E)\,2^{|\mathcal V_0|}$ vertices (Section~S6.2). A complete encoder certificate consists of (a) the coding rate (block length $q$, out-degree $2^p$); (b) distinct input tags at every state; (c) constraint containment (Proposition~\ref{prop:cert}); (d) losslessness, through the sufficient condition of a finite right-closing delay (Theorem~\ref{thm:pair}); and (e) the Pareto-minimal tag-decoding windows (Proposition~\ref{rem:tags}).

\subsection{Lower bounds on encoder complexity}\label{sec:lb}
Exact certification establishes the validity of a constructed encoder, but not whether a simpler encoder exists. Since the optimization of Section~\ref{sec:opt} is heuristic, lower bounds on state complexity are needed to assess the constructions and, when possible, to establish their optimality. We combine an exact compatibility-graph test for one-state encoders (block codes) with the classical Marcus--Roth bound.
\begin{prop}\label{prop:blocklb}
Let $K$ be the graph whose vertices are the $q$-blocks $u$ such that $uu$ is a word of $X$, with $u$ and $v$ adjacent when $uv$ and $vu$ are words of $X$. If a one-state rate $p\!:\!q$ encoder for $X$ exists, its $2^p$ labels form a clique in $K$. Hence, if the clique number $\omega(K)$ is less than $2^p$, every rate $p\!:\!q$ encoder for $X$ has at least two states. Conversely, if $X$ is a shift of finite type whose forbidden words have length at most $q+1$, every clique of size $2^p$ in $K$ is the label set of a one-state encoder.
\end{prop}

A one-state encoder is a codebook of $2^p$ freely concatenable blocks. Unlike constructing a feasible codebook of this kind \cite{lochel2022fractal}, computing the maximum clique determines the largest possible one, which establishes the nonexistence of a one-state encoder and, together with an explicit two-state construction, certifies state minimality.
\begin{prop}[{\cite{marcus1991bounds}, \cite[Theorem~7.2]{marcus2001introduction}}]\label{prop:mr}
{Let $\mathcal H$ be a deterministic (right-resolving) presentation of a constrained system $S$ with $\mathrm{cap}(S)\ge\log_2 n$. Then every $(S,n)$-encoder, that is, every lossless graph with out-degree $n$ whose labels are words of $S$, has at least $\min_x\max_v x_v$ states, where $x$ ranges over the $(A_{\mathcal H},n)$-approximate eigenvectors.}
\end{prop}
{We apply it to $S=X^q$, presented by $\mathcal G^q$ and by its Moore minimization, with $n=2^p$. The bound is computed by Franaszek's iteration (Section~S6.4). Marcus and Roth \cite{marcus1991bounds} also prove stronger bounds, which we do not evaluate. The compatibility-graph test, which is exact under the assumption of Proposition~\ref{prop:blocklb}, shows by itself at most that two states are needed, whereas the Marcus--Roth bound can exceed two. Combining them with the upper bound given by a constructed encoder $\mathcal E$, the smallest number $N_{\min}$ of states of a rate $p\!:\!q$ encoder satisfies
\[
\max\{N_{\mathrm{clique}},\,N_{\mathrm{MR}}\}\ \le\ N_{\min}\ \le\ N(\mathcal E),\qquad N_{\mathrm{clique}}=\begin{cases}1,&\omega(K)\ge 2^p,\\ 2,&\omega(K)<2^p,\end{cases}
\]
where $N_{\mathrm{MR}}$ is the bound of Proposition~\ref{prop:mr}. When the two bounds coincide, the encoder is provably state-minimal, as for the two-state DNA encoders of Section~\ref{sec:lbres}; for the eight-state encoder, $2\le N_{\min}\le 8$ leaves global optimality open.}

\subsection{Encoder optimization}\label{sec:opt}
The construction does not uniquely determine an encoder: the graph presentation, the approximate eigenvector, the splitting partitions, the pruned edges and the input-tag assignment all affect the number of states and the decoding window. We explore these choices by a combination of exact tests and heuristic optimization, organized in four stages.
\begin{enumerate}
\item \emph{Exact block-code test.} If a one-state encoder exists, it is optimal for both criteria (one state, window $(0,0)$). Proposition~\ref{prop:blocklb} decides this exactly under its finite-type assumption, which holds for the constraints considered here.
\item \emph{Reduction of the initial state complexity.} States of $\mathcal G^q$ with equal follower sets are merged (Moore minimization); the \emph{follower set} of a state is the set of labels of the finite paths that start at it. Since a state of weight $x_I$ gives rise to $x_I$ states of weight $1$, the sum $\sum_I x_I$ bounds the number of states before merging, and we seek an approximate eigenvector with a small sum of entries. In a preliminary merging step \cite[Prop.~5.8]{marcus2001introduction}, if the follower set of $u$ is contained in that of $u'$ and $x_u=x_{u'}$, then all edges entering $u'$ are redirected to $u$ and $u'$ is deleted; $x$ remains an approximate eigenvector.
\item \emph{Exploration of alternative encoder structures.} $x$-consistent splittings are applied alternately in the deterministic order of the baseline construction and in a randomized order, in which the states are examined, and ties between splitting classes are broken, at random. If the rows of two states then share at least $n$ edges (counted with label and target), both rows are pruned to the same $n$ edges and the states are merged. Every state keeps $n$ out-edges, and after the pruning the two rows coincide, so the merge is a simultaneous in-amalgamation of the pruned graph.
\item \emph{Information recovery and certification.} The input tags are reassigned by random permutations at each state, scored by Proposition~\ref{rem:tags}; this can shorten the decoding window without changing the encoder graph. Every candidate is certified as in Section~\ref{sec:cert}, and candidates with infinite right-closing delay, or without a finite tag-decoding window ($L(\mathcal E)=\infty$), are rejected.
\end{enumerate}
{The operations preserve different things. Splittings and the merging of identical rows are label-preserving conjugacies (Theorem~\ref{thm decomposition}); Moore minimization preserves the constrained system and its capacity but in general not the edge shift (Section~S6.6); preliminary merging and pruning can only shrink the presented system; tag assignment does not change the graph. Hence every candidate generates only sequences of $X$, and this is certified again for the final encoders.}

The retained candidates are compared according to their number of states $N(\mathcal E)$ and shortest tag-decoding window $L(\mathcal E)$ (Section~\ref{sec:encoders}). The search records the nondominated pairs $(N,L)$ of all candidates, that is, their Pareto frontier, and exports two encoders: one with the fewest states (ties broken by $L$) and one with the shortest window (ties broken by $N$); both are verified as in Table~S2. While the Pareto-minimal decoding windows $(m,\alpha)$ of a fixed encoder are computed exactly (Theorem~\ref{thm:pair}(3)), this frontier in state complexity and decoding-window length is restricted to the encoders explored by the heuristic search. The search is randomized but seeded, so the tables are reproducible; its implementation parameters are given in Section~S6.6, and its sensitivity to the seed and to the individual steps is studied in Section~S7.2.

The framework thus separates encoder construction from mathematical certification: alternative encoder configurations are explored heuristically, but their constraint satisfaction, losslessness and decoding windows are verified exactly. The next section applies it to classical RLL constraints and to DNA storage constraints.

\section{{Numerical results}}\label{Sec:results}
We evaluate the framework of Section~\ref{Sec:coding} on ten constraint--rate pairs. The experiments assess the improvements over the baseline state-splitting construction (Section~\ref{sec:optres}), the agreement with established RLL encoder parameters and bounds (Section~\ref{sec:rllres}), the state minimality of DNA encoders under individual and combined constraints (Section~\ref{sec:lbres}), and the robustness of the heuristic search (Section~\ref{sec:robust}).

\subsection[Experimental design and constrained systems]{Experimental design and constrained systems}\label{sec:constraints}
The classical benchmarks are the binary $(d,k)$ run-length-limited (RLL) constraints \cite{immink2004codes,marcus1998constrained}, in which successive $1$'s are separated by at least $d$ zeros and no run of zeros is longer than $k$ (forbidden words $10^j1$, $0\le j<d$, and $0^{k+1}$), namely $(1,3)$, $(2,7)$ and $(1,7)$; the golden mean shift of Section~S6.3 is a small, interpretable system. The DNA homopolymer constraints show when block codes exist, and the combined constraints how the construction behaves closer to capacity.

In DNA-based data storage, synthesis and sequencing error rates increase at long homopolymer runs {(maximal blocks of identical bases)} and in regions of extreme GC content {(the fraction of bases $G$ or $C$)} \cite{ross2013characterizing}, so practical systems restrict both \cite{erlich2017dna,immink2018design}. {Constraints differ between works (for example, GC content may be balanced over a whole strand), so rates can be compared only for identical constraints.} We consider:
\begin{itemize}
\item $r\le\ell$: no homopolymer run longer than $\ell$. This is presented by a graph with $4\ell$ states $(x,r)$, the last base $x$ and the current run length $r\le\ell$.
\item $r\le\ell$, GC: in addition, every window of $4$ consecutive bases contains between $1$ and $3$ bases from $\{G,C\}$. The states are the last three bases, restricted to the irreducible component of the graph ($60$ states for $\ell=2$, $64$ for $\ell=3$).
\end{itemize}
The GC constraint is local, so the system has a finite graph presentation. A rate $p\!:\!q$ means $R=p/q$ bits per nucleotide, and the efficiency $R/\mathrm{cap}(X)$ is relative to the capacity of the specific constrained system. The rate is prescribed: the optimization changes the number of states $N$, the right-closing delay $D$ and the shortest tag-decoding window $(m,\alpha)$, of length $L=m+\alpha+1$, not the rate. The baseline is the encoder of the basic construction of Section~\ref{sec:construction} (Section~S7.1).

\subsection[Improvements in state complexity and decoding windows]{Improvements in state complexity and decoding windows}\label{sec:optres}
Figure~\ref{fig:comparison} and Table~\ref{tab:optimized} compare the baseline and the optimized encoders. The framework improves the baseline in nine of the ten pairs: the number of states is reduced in eight (by $33\%$ to $87.5\%$), the shortest tag-decoding window in six, and both in five, at unchanged rates. The largest reductions, from six and eight states to one, occur for the DNA homopolymer constraints at rate $9\!:\!5$; they come from the exact block-code test, not from the splitting search (Section~\ref{sec:lbres}). For $(2,7)$ the two objectives select different encoders; no five-state encoder with a four-block window was found. For DNA, $r\le1$ at rate $3\!:\!2$ there is no improvement, and optimality is unresolved.
\begin{figure}[ht]
\centering
\begin{adjustbox}{max width=\linewidth}
\begin{tikzpicture}[font=\footnotesize,yscale=0.8]
\definecolor{cmpbase}{HTML}{B5127A}\definecolor{cmpopt}{HTML}{18A499}
\node[anchor=east] at (-0.15,5.700) {RLL $(1,3)$, $1\!:\!2$};
\node[anchor=east] at (-0.15,5.100) {RLL $(2,7)$, $1\!:\!2$};
\node[anchor=east] at (-0.15,4.500) {RLL $(1,7)$, $2\!:\!3$};
\node[anchor=east] at (-0.15,3.900) {DNA, $r\le 1$, $3\!:\!2$};
\node[anchor=east] at (-0.15,3.300) {DNA, $r\le 2$, $9\!:\!5$};
\node[anchor=east] at (-0.15,2.700) {DNA, $r\le 3$, $9\!:\!5$};
\node[anchor=east] at (-0.15,2.100) {DNA, $r\le 2$, GC, $5\!:\!3$};
\node[anchor=east] at (-0.15,1.500) {DNA, $r\le 2$, GC, $7\!:\!4$};
\node[anchor=east] at (-0.15,0.900) {DNA, $r\le 3$, GC, $7\!:\!4$};
\node[anchor=east] at (-0.15,0.300) {golden mean, $2\!:\!3$};
\draw[black!12] (0.000,0) -- (0.000,6.000);
\node[anchor=north, black!60] at (0.000,0) {0};
\draw[black!12] (1.650,0) -- (1.650,6.000);
\node[anchor=north, black!60] at (1.650,0) {5};
\draw[black!12] (3.300,0) -- (3.300,6.000);
\node[anchor=north, black!60] at (3.300,0) {10};
\draw[black!12] (4.950,0) -- (4.950,6.000);
\node[anchor=north, black!60] at (4.950,0) {15};
\draw[black!45] (0.000,0) -- (0.000,6.000);
\node[anchor=north] at (2.640,-0.38) {number of states};
\fill[cmpbase] (0.000,5.720) rectangle (0.660,5.940);
\node[anchor=west, inner sep=1.5pt, font=\scriptsize, black!75] at (0.660,5.830) {2};
\fill[cmpopt] (0.000,5.460) rectangle (0.660,5.680);
\node[anchor=west, inner sep=1.5pt, font=\scriptsize, black!75] at (0.660,5.570) {2};
\fill[cmpbase] (0.000,5.120) rectangle (3.960,5.340);
\node[anchor=west, inner sep=1.5pt, font=\scriptsize, black!75] at (3.960,5.230) {12};
\fill[cmpopt] (0.000,4.860) rectangle (1.650,5.080);
\node[anchor=west, inner sep=1.5pt, font=\scriptsize, black!75] at (1.650,4.970) {5};
\fill[cmpbase] (0.000,4.520) rectangle (3.630,4.740);
\node[anchor=west, inner sep=1.5pt, font=\scriptsize, black!75] at (3.630,4.630) {11};
\fill[cmpopt] (0.000,4.260) rectangle (1.320,4.480);
\node[anchor=west, inner sep=1.5pt, font=\scriptsize, black!75] at (1.320,4.370) {4};
\fill[cmpbase] (0.000,3.920) rectangle (1.320,4.140);
\node[anchor=west, inner sep=1.5pt, font=\scriptsize, black!75] at (1.320,4.030) {4};
\fill[cmpopt] (0.000,3.660) rectangle (1.320,3.880);
\node[anchor=west, inner sep=1.5pt, font=\scriptsize, black!75] at (1.320,3.770) {4};
\fill[cmpbase] (0.000,3.320) rectangle (1.980,3.540);
\node[anchor=west, inner sep=1.5pt, font=\scriptsize, black!75] at (1.980,3.430) {6};
\fill[cmpopt] (0.000,3.060) rectangle (0.330,3.280);
\node[anchor=west, inner sep=1.5pt, font=\scriptsize, black!75] at (0.330,3.170) {1};
\fill[cmpbase] (0.000,2.720) rectangle (2.640,2.940);
\node[anchor=west, inner sep=1.5pt, font=\scriptsize, black!75] at (2.640,2.830) {8};
\fill[cmpopt] (0.000,2.460) rectangle (0.330,2.680);
\node[anchor=west, inner sep=1.5pt, font=\scriptsize, black!75] at (0.330,2.570) {1};
\fill[cmpbase] (0.000,2.120) rectangle (2.970,2.340);
\node[anchor=west, inner sep=1.5pt, font=\scriptsize, black!75] at (2.970,2.230) {9};
\fill[cmpopt] (0.000,1.860) rectangle (0.660,2.080);
\node[anchor=west, inner sep=1.5pt, font=\scriptsize, black!75] at (0.660,1.970) {2};
\fill[cmpbase] (0.000,1.520) rectangle (4.950,1.740);
\node[anchor=west, inner sep=1.5pt, font=\scriptsize, black!75] at (4.950,1.630) {15};
\fill[cmpopt] (0.000,1.260) rectangle (2.640,1.480);
\node[anchor=west, inner sep=1.5pt, font=\scriptsize, black!75] at (2.640,1.370) {8};
\fill[cmpbase] (0.000,0.920) rectangle (1.320,1.140);
\node[anchor=west, inner sep=1.5pt, font=\scriptsize, black!75] at (1.320,1.030) {4};
\fill[cmpopt] (0.000,0.660) rectangle (0.660,0.880);
\node[anchor=west, inner sep=1.5pt, font=\scriptsize, black!75] at (0.660,0.770) {2};
\fill[cmpbase] (0.000,0.320) rectangle (0.990,0.540);
\node[anchor=west, inner sep=1.5pt, font=\scriptsize, black!75] at (0.990,0.430) {3};
\fill[cmpopt] (0.000,0.060) rectangle (0.660,0.280);
\node[anchor=west, inner sep=1.5pt, font=\scriptsize, black!75] at (0.660,0.170) {2};
\draw[black!12] (6.300,0) -- (6.300,6.000);
\node[anchor=north, black!60] at (6.300,0) {0};
\draw[black!12] (7.300,0) -- (7.300,6.000);
\node[anchor=north, black!60] at (7.300,0) {2};
\draw[black!12] (8.300,0) -- (8.300,6.000);
\node[anchor=north, black!60] at (8.300,0) {4};
\draw[black!12] (9.300,0) -- (9.300,6.000);
\node[anchor=north, black!60] at (9.300,0) {6};
\draw[black!12] (10.300,0) -- (10.300,6.000);
\node[anchor=north, black!60] at (10.300,0) {8};
\draw[black!45] (6.300,0) -- (6.300,6.000);
\node[anchor=north] at (8.300,-0.38) {decoding window length (blocks)};
\fill[cmpbase] (6.300,5.720) rectangle (7.300,5.940);
\node[anchor=west, inner sep=1.5pt, font=\scriptsize, black!75] at (7.300,5.830) {2};
\fill[cmpopt] (6.300,5.460) rectangle (6.800,5.680);
\node[anchor=west, inner sep=1.5pt, font=\scriptsize, black!75] at (6.800,5.570) {1};
\fill[cmpbase] (6.300,5.120) rectangle (9.800,5.340);
\node[anchor=west, inner sep=1.5pt, font=\scriptsize, black!75] at (9.800,5.230) {7};
\fill[cmpopt] (6.300,4.860) rectangle (8.300,5.080);
\node[anchor=west, inner sep=1.5pt, font=\scriptsize, black!75] at (8.300,4.970) {4};
\fill[cmpbase] (6.300,4.520) rectangle (9.300,4.740);
\node[anchor=west, inner sep=1.5pt, font=\scriptsize, black!75] at (9.300,4.630) {6};
\fill[cmpopt] (6.300,4.260) rectangle (7.800,4.480);
\node[anchor=west, inner sep=1.5pt, font=\scriptsize, black!75] at (7.800,4.370) {3};
\fill[cmpbase] (6.300,3.920) rectangle (7.300,4.140);
\node[anchor=west, inner sep=1.5pt, font=\scriptsize, black!75] at (7.300,4.030) {2};
\fill[cmpopt] (6.300,3.660) rectangle (7.300,3.880);
\node[anchor=west, inner sep=1.5pt, font=\scriptsize, black!75] at (7.300,3.770) {2};
\fill[cmpbase] (6.300,3.320) rectangle (7.300,3.540);
\node[anchor=west, inner sep=1.5pt, font=\scriptsize, black!75] at (7.300,3.430) {2};
\fill[cmpopt] (6.300,3.060) rectangle (6.800,3.280);
\node[anchor=west, inner sep=1.5pt, font=\scriptsize, black!75] at (6.800,3.170) {1};
\fill[cmpbase] (6.300,2.720) rectangle (7.300,2.940);
\node[anchor=west, inner sep=1.5pt, font=\scriptsize, black!75] at (7.300,2.830) {2};
\fill[cmpopt] (6.300,2.460) rectangle (6.800,2.680);
\node[anchor=west, inner sep=1.5pt, font=\scriptsize, black!75] at (6.800,2.570) {1};
\fill[cmpbase] (6.300,2.120) rectangle (7.300,2.340);
\node[anchor=west, inner sep=1.5pt, font=\scriptsize, black!75] at (7.300,2.230) {2};
\fill[cmpopt] (6.300,1.860) rectangle (7.300,2.080);
\node[anchor=west, inner sep=1.5pt, font=\scriptsize, black!75] at (7.300,1.970) {2};
\fill[cmpbase] (6.300,1.520) rectangle (7.800,1.740);
\node[anchor=west, inner sep=1.5pt, font=\scriptsize, black!75] at (7.800,1.630) {3};
\fill[cmpopt] (6.300,1.260) rectangle (7.800,1.480);
\node[anchor=west, inner sep=1.5pt, font=\scriptsize, black!75] at (7.800,1.370) {3};
\fill[cmpbase] (6.300,0.920) rectangle (7.300,1.140);
\node[anchor=west, inner sep=1.5pt, font=\scriptsize, black!75] at (7.300,1.030) {2};
\fill[cmpopt] (6.300,0.660) rectangle (7.300,0.880);
\node[anchor=west, inner sep=1.5pt, font=\scriptsize, black!75] at (7.300,0.770) {2};
\fill[cmpbase] (6.300,0.320) rectangle (7.800,0.540);
\node[anchor=west, inner sep=1.5pt, font=\scriptsize, black!75] at (7.800,0.430) {3};
\fill[cmpopt] (6.300,0.060) rectangle (7.300,0.280);
\node[anchor=west, inner sep=1.5pt, font=\scriptsize, black!75] at (7.300,0.170) {2};
\fill[cmpbase] (0,6.250) rectangle (0.4,6.450);\node[anchor=west] at (0.45,6.350) {baseline construction (Table~S2)};
\fill[cmpopt] (6.3,6.250) rectangle (6.7,6.450);\node[anchor=west] at (6.75,6.350) {optimized search (Table~\ref{tab:optimized})};
\end{tikzpicture}
\end{adjustbox}
\caption{{Baseline and optimized encoders. Left: number of states of the baseline encoder (Table~S2) and of the fewest-state encoder found (Table~\ref{tab:optimized}). Right: shortest tag-decoding window length $L=m+\alpha+1$ of the baseline encoder and of the shortest-window encoder found; for the baseline encoders the shortest edge window has the same length. For $(2,7)$ these are different encoders, $(N,L)=(5,5)$ and $(6,4)$. All encoders are certified (Section~\ref{sec:cert}).}}
\label{fig:comparison}
\end{figure}
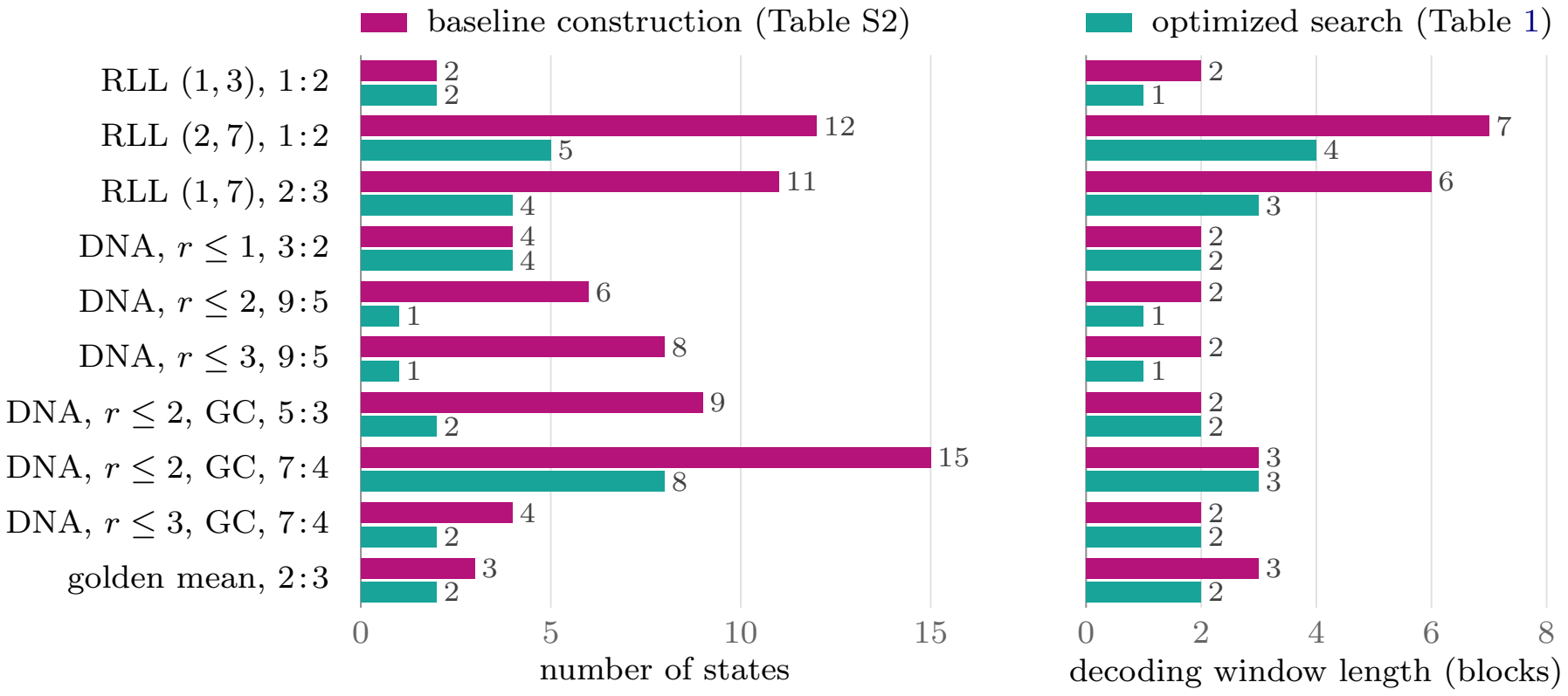
\begin{table}[ht]
\centering
\small
\setlength{\tabcolsep}{3.5pt}\begin{adjustbox}{max width=\textwidth}
\begin{tabular}{lcrr|rcc|rcc|r|rc}
& & & & \multicolumn{3}{c|}{fewest states} & \multicolumn{3}{c|}{shortest window} & & & \\
constraint & rate & eff.\,(\%) & base & states & $D$ & $(m,\alpha)$ & states & $D$ & $(m,\alpha)$ & $E_{\mathrm{obs}}$ & bound & min.\\\hline
RLL $(1,3)$ & $1/2$ & 90.7 & 2 & 2 & 0 & $(0,0)$ & 2 & 0 & $(0,0)$ & 1 & 2 & yes \\
RLL $(2,7)$ & $1/2$ & 96.6 & 12 & 5 & 4 & $(0,4)$ & 6 & 3 & $(0,3)$ & 5 & 4 & yes$^\dagger$ \\
RLL $(1,7)$ & $2/3$ & 98.1 & 11 & 4 & 2 & $(0,2)$ & 4 & 2 & $(0,2)$ & 3 & 3 & yes$^\dagger$ \\
DNA, $r\le 1$ & $3/2$ & 94.6 & 4 & 4 & 0 & $(1,0)$ & 4 & 0 & $(1,0)$ & 2 & 2 & open \\
DNA, $r\le 2$ & $9/5$ & 93.6 & 6 & 1 & 0 & $(0,0)$ & 1 & 0 & $(0,0)$ & 1 & 1 & yes \\
DNA, $r\le 3$ & $9/5$ & 90.8 & 8 & 1 & 0 & $(0,0)$ & 1 & 0 & $(0,0)$ & 1 & 1 & yes \\
DNA, $r\le 2$, GC & $5/3$ & 90.5 & 9 & 2 & 0 & $(1,0)$ & 2 & 0 & $(1,0)$ & 2 & 2 & yes \\
DNA, $r\le 2$, GC & $7/4$ & 95.0 & 15 & 8 & 1 & $(1,1)$ & 8 & 1 & $(1,1)$ & 3 & 2 & open \\
DNA, $r\le 3$, GC & $7/4$ & 93.1 & 4 & 2 & 0 & $(1,0)$ & 2 & 0 & $(1,0)$ & 2 & 2 & yes \\
golden mean & $2/3$ & 96.0 & 3 & 2 & 1 & $(0,1)$ & 2 & 1 & $(0,1)$ & 2 & 2 & yes \\
\end{tabular}
\end{adjustbox}
\caption{Optimized encoders at the prescribed rates, all certified exactly (Section~\ref{sec:cert}). eff.: $R/\mathrm{cap}(X)$; base: states of the baseline encoder of Table~S2; $D$: right-closing delay of the encoder graph (Theorem~\ref{thm:pair}), which concerns the edges leaving a known state; $(m,\alpha)$: memory and anticipation of the sliding-block decoder for the input tags (Proposition~\ref{rem:tags}), which needs no knowledge of the state, so $D$ and $\alpha$ are different quantities; $E_{\mathrm{obs}}$: largest number of wrongly decoded blocks (incorrect tags or erasures) observed after one substitution, over both encoders; the guaranteed bound is $m+\alpha+1$; bound: the larger of the two computed lower bounds on the number of states (Section~\ref{sec:lb}, Table~S5); min.: whether the fewest-state encoder is proved state-minimal ($^\dagger$by the stronger bounds of Table~\ref{tab:literature}).}
\label{tab:optimized}
\end{table}

\subsection[Validation against established RLL encoders]{Validation against established RLL encoders}\label{sec:rllres}
\begin{table}[ht]
\centering
\small
\setlength{\tabcolsep}{3.5pt}\begin{adjustbox}{max width=\textwidth}
\begin{tabular}{llccc}
constraint & encoder & states & anticipation & decoder $(m,\alpha)$\\\hline
\multirow{6}{*}{RLL $(2,7)$, $1\!:\!2$} & Franaszek \cite{marcus2001introduction} & 6 & 3 & $(0,3)$ \\
 & Howell \cite{marcus2001introduction} & 5 & 4 & -- \\
 & lower bound \cite{marcus1991bounds,ruckenstein2001lower} & 5 & 3 & -- \\
 & this paper, baseline (Table~S2) & 12 & 3 & $(3,3)$ \\
 & this paper, fewest states & 5 & 4 & $(0,4)$ \\
 & this paper, shortest window & 6 & 3 & $(0,3)$ \\
\hline
\multirow{6}{*}{RLL $(1,7)$, $2\!:\!3$} & Adler--Hassner--Moussouris \cite{adler1983patent} & 5 & -- & -- \\
 & Weathers--Wolf \cite{weathers1991new} & 4 & 2 & $(0,2)$ \\
 & lower bound \cite{marcus1991bounds,ruckenstein2001lower} & 4 & 2 & -- \\
 & this paper, baseline (Table~S2) & 11 & 2 & $(3,2)$ \\
 & this paper, fewest states & 4 & 2 & $(0,2)$ \\
 & this paper, shortest window & 4 & 2 & $(0,2)$ \\
\hline
\end{tabular}
\end{adjustbox}
\caption{Comparison with published encoders for the two classical RLL constraints. Published values are as reported in \cite[Sections 4.3, 7.2 and 7.4]{marcus2001introduction}; ``--'' means the value is not reported there. The lower bounds on the number of states are from \cite{marcus1991bounds}, and those on the anticipation from \cite{ruckenstein2001lower}. {The windows of our encoders determine the input tag (Proposition~\ref{rem:tags}); for the baseline encoders they coincide with the shortest windows that determine the edge (Theorem~\ref{thm:pair}).}}
\label{tab:literature}
\end{table}

The classical RLL constraints test whether the automated construction recovers established encoder parameters (Table~\ref{tab:literature}). For $(1,7)$ at rate $2\!:\!3$ the search reduces the number of states from eleven to four and the tag-decoding window from six to three blocks. The encoder has anticipation $2$ and a $(0,2)$ sliding-block decoder. These are the parameters of the Weathers--Wolf encoder, and both the number of states and the anticipation meet the known lower bounds \cite{marcus1991bounds,ruckenstein2001lower}. For $(2,7)$ at rate $1\!:\!2$ the search finds two nondominated encoders. One has five states and anticipation $4$, the parameters of Howell's encoder; five is the minimum number of states. The other has six states, anticipation $3$ and a $(0,3)$ decoder, the parameters of Franaszek's encoder; $3$ is the minimum anticipation. (Neither bound shows that the tag windows are the shortest possible.) The trade-off between the two published codes is therefore recovered automatically. We only claim that the parameters coincide, not that the encoders are identical.

{The windows in Tables~\ref{tab:optimized} and~\ref{tab:literature} determine the input tags. For the optimized RLL encoders the shortest edge windows need one more block of memory (Section~S7.1): reconstructing the edge is unnecessarily strong when only the input is to be recovered (Proposition~\ref{rem:tags}). Otherwise the two windows coincide.}

\subsection[State minimality and near-capacity DNA encoders]{State minimality and near-capacity DNA encoders}\label{sec:lbres}
Table~\ref{tab:optimized} gives the larger of the two lower bounds of Section~\ref{sec:lb}, and Table~S5 both. {The two bounds are complementary: the Marcus--Roth bound gives $4$ states for $(2,7)$ and $3$ for $(1,7)$, where the clique test gives only $2$, while for DNA, $r\le 1$ it gives $1$ and the clique test gives $2$.} With the stronger published bounds for these two RLL constraints (Table~\ref{tab:literature}), the fewest-state encoders are provably state-minimal in eight of the ten pairs. The open cases are DNA, $r\le1$ at rate $3\!:\!2$ ($2\le N_{\min}\le4$) and DNA, $r\le2$, GC at rate $7\!:\!4$ ($2\le N_{\min}\le8$).

\emph{One-state encoders.} For the homopolymer constraints at rate $9\!:\!5$ the largest compatible codebooks have $540$ ($r\le2$) and $728$ ($r\le3$) five-blocks, more than the $2^9=512$ needed. So one-state encoders exist; each block is decoded by itself, a substitution affects one decoded block, and both the number of states and the window are optimal. The randomized splitting search does not find these block codes (it stops at two states, Table~S3), so the exact test complements it.

\emph{State-minimal two-state encoders.} For the combined constraints no block code exists: the largest compatible codebook has $24<32$ blocks at rate $5\!:\!3$ under $r\le2$, GC, and $112<128$ at rate $7\!:\!4$ under $r\le3$, GC. The two-state encoders, reduced from nine and from four states, attain this bound, so their state minimality is proved independently of the heuristic search.

\emph{Near-capacity encoding.} The most demanding case is $r\le2$, GC at rate $7\!:\!4$: $1.75$ bits per nucleotide, about $95.0\%$ of $\mathrm{cap}(X)\approx1.8414$. {The search finds an $8$-state encoder with right-closing delay $1$ and decoding window $(1,1)$, so that one substitution corrupts at most $3$ decoded blocks; it is the only point of the Pareto frontier of all candidates. It keeps the three-block window of the $15$-state baseline encoder and the rate, with about $47\%$ fewer states.} For the same constraint at rate $5\!:\!3$ ($90.5\%$ of capacity), and at rate $7\!:\!4$ with the homopolymer limit relaxed to three, two states suffice. Eight is the smallest number of states found, not a proven minimum: both lower bounds only show that at least two states are needed ($84<128$, and the Marcus--Roth bound is $2$), so $2\le N_{\min}\le 8$, and the global Pareto frontier remains unknown.

\subsection[Robustness and computational performance]{Robustness and computational performance}\label{sec:robust}
Since the search is heuristic, we repeated it with ten random seeds and with one step switched off at a time (Section~S7.2). For every pair, all ten seeds of the full search give the same fewest number of states and the same shortest window. Each step matters for some constraint: without preliminary merging the $(1,7)$ search finds six states instead of four; without merging through pruning the homopolymer searches at rate $9\!:\!5$ find more states; without the tag search the windows for $(1,3)$ and $(1,7)$ are one block longer. The two kinds of splitting are complementary: for $(2,7)$, deterministic splittings alone give seven states instead of five; for DNA, $r\le2$, GC at rate $7\!:\!4$, random splittings alone give the eight-state encoder only with a five-block window, whereas deterministic splittings, alone or alternated with random ones, give the three-block window. Alternating them gives the best result in both cases. Decoding takes at most $3.5$ microseconds per block for the encoders of Table~\ref{tab:optimized} on the machine of Section~S7.2. These findings are limited to the tested constraints and budgets.

\section{{Conclusions}}\label{Sec:conclusions}

Efficient finite-state encoders for constrained channels must balance coding rate, state complexity and decoding-window length. We have developed a symbolic-matrix framework that connects the construction of such encoders by state splitting with the exact certification of these properties.

Simultaneous state splitting, governed by connecting matrices common to all labels, preserves the labeled dynamics, and mixed-label traces provide algebraic obstructions to lifting relations established separately for the individual labels. The label-pair matrix and its ambiguity matrices characterize exactly the right-closing delay and the sliding-block decoding windows, for encoder edges and for input tags. Exact constraint-containment tests and lower bounds on the number of states complement these results.

Combined with heuristic optimization, the framework improves the baseline encoder in nine of the ten constraint--rate pairs, reducing the number of states in eight and the tag-decoding window in six. For the classical $(1,7)$ and $(2,7)$ RLL constraints it recovers the optimal number of states and the optimal anticipation, for $(2,7)$ with two different encoders. For DNA storage it yields optimal one-state encoders at rate $9\!:\!5$ under homopolymer constraints and provably state-minimal two-state encoders under two combined homopolymer and local GC-content constraints. In the most demanding case ($r\le2$, GC) it gives an eight-state rate $7\!:\!4$ encoder at about $95\%$ of capacity, with about $47\%$ fewer states than the baseline and the same three-block window.

The validity and the decoding properties of the constructed encoders are certified exactly, but the search is heuristic and does not in general guarantee global optimality: for the eight-state encoder the lower bounds give only $2\le N_{\min}\le8$. The robustness study covers only the tested constraints and configurations. Short windows bound the propagation of substitution errors when block synchronization is preserved, but the encoders do not correct errors.

Open problems include stronger lower bounds on the number of states; the exact joint optimization of the number of states and the window length, including the tag assignment, a constrained assignment problem related to \cite{ashley1996complexity}; and incremental updates of $P_A$ and of the decoding certificates during splitting (Proposition~\ref{prop:pairsplit}), although the ambiguity matrices are not invariant. Further directions are reverse-complement and secondary-structure constraints and the combination with codes that correct substitutions, insertions and deletions.

In summary, the heuristic construction of constrained encoders can be combined with exact guarantees of admissibility and decoding and, in selected cases, with certificates of state minimality.
}

\paragraph{Supplementary information.}
The Supplementary Material follows the references. It contains the proofs, examples, figures and tables that are referred to in the text as Sections~S1--S7, Figures~S1--S6 and Tables~S1--S5.

\section*{Declarations}

\paragraph{Funding.}
This research was supported by the National Institutes of Health, National Center for Complementary and Integrative Health (grant R01AT013188) and the National Science Foundation (grant DMS-2619580).

\paragraph{Competing interests.}
The author has no competing interests to declare that are relevant to the content of this article.

\paragraph{Data availability.}
The transition tables of all encoders (state, input tag, output block, next state) and the random seeds are available at \url{https://github.com/Naghmeh-Akhavan/simultaneous_state_splitting}.

\paragraph{Code availability.}
The Python implementation used to construct, certify and verify the encoders is available at \url{https://github.com/Naghmeh-Akhavan/simultaneous_state_splitting}.

{\small
\bibliographystyle{ieeetr}
\bibliography{References}
}

\clearpage
\setcounter{section}{0}\setcounter{subsection}{0}\setcounter{figure}{0}\setcounter{table}{0}
\setcounter{theorem}{0}\setcounter{example}{0}\setcounter{equation}{0}
\renewcommand{\thesection}{S\arabic{section}}
\renewcommand{\thefigure}{S\arabic{figure}}
\renewcommand{\thetable}{S\arabic{table}}
\renewcommand{\thetheorem}{S\arabic{theorem}}
\renewcommand{\theexample}{S\arabic{example}}
\makeatletter
\def\theHsection{S\arabic{section}}\def\theHsubsection{\theHsection.\arabic{subsection}}
\def\theHfigure{S\arabic{figure}}\def\theHtable{S\arabic{table}}\def\theHtheorem{S\arabic{theorem}}
\def\theHexample{S\arabic{example}}\def\theHequation{\theHsection.\arabic{equation}}
\makeatother
\phantomsection\pdfbookmark[0]{Supplementary Material}{supplement}
\begin{center}{\LARGE Supplementary Material\par}\end{center}
\medskip

\section{Supplement to Section~2: Mathematical framework for labeled graphs and state splitting}

\subsection{Additional background on symbolic dynamics}\label{sec:background}

\begin{figure}[ht]
\centering
\begin{adjustbox}{max width=\linewidth}
\begin{tikzpicture}[>=Stealth]
  \node[smstate] (u) at (0,0) {$u$};
  \node[smstate] (v) at (3,0) {$v$};
  \draw[smedge] (u) to[out=150,in=210,looseness=7] node[smlabel,left] {$1$} (u);
  \draw[smedge] (u) to[bend left=25] node[smlabel,above] {$0$} (v);
  \draw[smedge] (v) to[bend left=25] node[smlabel,below] {$0$} (u);
\end{tikzpicture}
\end{adjustbox}
\caption{{A right-resolving presentation of the even shift, which is sofic but not of finite type.}}
\label{fig:even}
\end{figure}
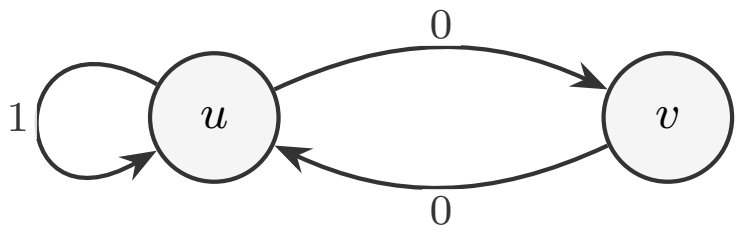

Let $\mathcal L^{\mathbb Z}$ carry the product topology. A shift space is, equivalently, a closed subset $X\subseteq\mathcal L^{\mathbb Z}$ with $\sigma(X)=X$, and sliding block codes are exactly the continuous maps that commute with the shift \cite[Section~6.2]{lind1995introduction}. A shift space is sofic if and only if it is a factor of a shift of finite type \cite[Section~3.2]{lind1995introduction}. Every shift of finite type is sofic, but not conversely: the \emph{even shift} of binary sequences in which every maximal block of $0$'s between two $1$'s has even length is presented by the labeled graph with vertices $u,v$ and edges $u\xrightarrow{1}u$, $u\xrightarrow{0}v$, $v\xrightarrow{0}u$, but it is not of finite type \cite[Section~3.1]{lind1995introduction} (Figure~\ref{fig:even}). A shift space $X$ is \emph{irreducible} if for all $u,v\in\mathcal B(X)$ there is a word $w$, possibly empty, with $uwv\in\mathcal B(X)$.

\emph{Entropy of a right-resolving presentation.} Let the labeled graph $\mathcal G=(G,\ell)$ be right-resolving. Then a word is the label of at most one path from a given vertex, hence of at most $|\mathcal V|$ paths, so $|\mathcal B_n(X_G)|/|\mathcal V|\le|\mathcal B_n(X_{\mathcal G})|\le|\mathcal B_n(X_G)|$ and $h(X_{\mathcal G})=h(X_G)$; for irreducible $G$ this is $\log\lambda_M$.

\emph{Williams' theorems.} Williams' Decomposition Theorem states that every conjugacy between edge shifts is a composition of splitting codes, amalgamation codes {and codes induced by graph isomorphisms}, and his Classification Theorem states that the edge shifts of two nonnegative integral matrices $M$ and $N$ are conjugate if and only if $M$ and $N$ are strong shift equivalent over $\mathbb Z_+$ \cite[Chapter~7]{lind1995introduction}. Here, for square matrices $M$ and $N$ (of possibly different sizes) over a semiring $\mathcal U$, such as $\mathbb Z_+$ or a subring of $\mathbb R$, an \emph{elementary strong shift equivalence} is a pair of (rectangular) matrices $R,S$ over $\mathcal U$ with $M=RS$ and $N=SR$; $M$ and $N$ are \emph{strong shift equivalent} over $\mathcal U$ if they are joined by a finite chain of elementary strong shift equivalences, and \emph{shift equivalent} over $\mathcal U$ with lag $\ell\ge1$ if there are $R,S$ over $\mathcal U$ with $M^\ell=RS$, $N^\ell=SR$, $MR=RN$ and $SM=NS$. Strong shift equivalence implies shift equivalence. Nasu \cite{nasu1986topological} extended the classification to sofic shifts, using symbolic matrices and bipartite codes. His theory relates suitable presentations of conjugate sofic shifts; in this paper we study label-preserving operations on a fixed presentation, and two symbolic matrices that present the same sofic shift need not be related by the simultaneous splittings of Section~2.3 (Example~\ref{C-1}(ii)).

\subsection{Symbolic matrices and illustrative examples}\label{sec:symbolicexamples}

{Formally, let $\mathcal L^*$ be the free monoid of finite words over $\mathcal L$, including the empty word, and let $\mathbb N_0\langle\mathcal L\rangle$ be the semiring of formal sums of words with nonnegative integer coefficients, with coefficientwise addition and multiplication induced by concatenation. Symbolic matrices are matrices over $\mathbb N_0\langle\mathcal L\rangle$; those of labeled graphs lie in the degree-one part
$\mathcal M_{\mathcal L}(n,m)=\big\{\sum_{a\in\mathcal L} aA_a:\ A_a\in\mathbb N_0^{n\times m}\big\}$.
For the degree-one symbolic matrices considered throughout this paper, equality is equivalent to equality of the coefficient matrices:
\[
A=B\quad\Longleftrightarrow\quad A_a=B_a\ \text{ for every }a\in\mathcal L .
\] Products are formal, $(MN)(I,J)=\sum_K M(I,K)N(K,J)$ with concatenation of labels, so that $AB=\sum_{a,b}ab\,A_aB_b$ contains words of length two, while the product of a symbolic matrix with a nonnegative integral matrix $S$ is again of the form (2.1), for example $SA=\sum_a a\,SA_a$. Relabelings of the alphabet and permutations of the vertices are treated as separate equivalence relations. For similarity over a ring $\mathcal U$ (Section~\ref{Sec:Path-Method}), {the coefficient matrices have entries in $\mathcal U$, and the symbolic matrices are regarded as matrices over $\mathcal U\langle\mathcal L\rangle$}.}

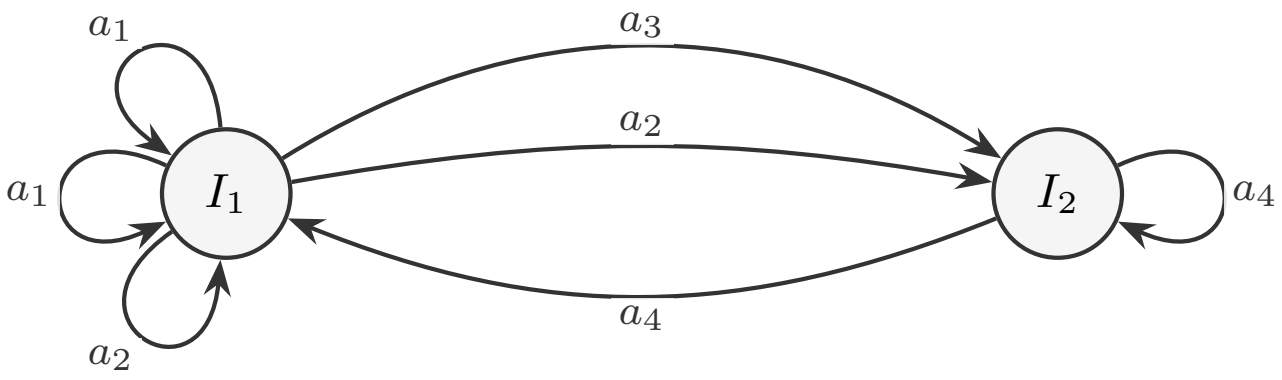
\begin{figure}[ht]
    \centering
    \begin{adjustbox}{max width=\linewidth}
\begin{tikzpicture}[>=Stealth]
      \node[smstate] (I) at (0,0) {$I_1$};
      \node[smstate] (J) at (5.5,0) {$I_2$};
      \draw[smedge] (I) to[out=95,in=145,looseness=7] node[smlabel,above left] {$a_1$} (I);
      \draw[smedge] (I) to[out=155,in=205,looseness=7] node[smlabel,left] {$a_1$} (I);
      \draw[smedge] (I) to[out=215,in=265,looseness=7] node[smlabel,below left] {$a_2$} (I);
      \draw[smedge] (I) to[bend left=32] node[smlabel,above] {$a_3$} (J);
      \draw[smedge] (I) to[bend left=10] node[smlabel,above] {$a_2$} (J);
      \draw[smedge] (J) to[bend left=22] node[smlabel,below] {$a_4$} (I);
      \draw[smedge] (J) to[out=25,in=-25,looseness=7] node[smlabel,right] {$a_4$} (J);
    \end{tikzpicture}
\end{adjustbox}
    \caption{{Labeled graph $\mathcal{G}$ with symbolic matrix \eqref{SymbolicMatrix}
    }}
    \label{Fig:GraphExample}
\end{figure}

For instance, assume the labeled graph $\mathcal{G}$ in Figure~{\ref{Fig:GraphExample}}, with the label set $\mathcal L = \{a_1, a_2, a_3, a_4\}$. The symbolic adjacency matrix $A_{\mathcal{G}}$ is expressed as
\begin{align} \label{SymbolicMatrix}
    A_{\mathcal{G}}=\begin{bmatrix}
    2a_1+a_2 & a_2+a_3 \\
    a_4 & a_4
    \end{bmatrix}.
\end{align}

For the labeled graph in Figure~\ref{Fig:GraphExample}, the coefficientwise representation is

\begin{equation} \label{Firstgraph}
A_{\mathcal{G}}=\begin{bmatrix}
2a_1+a_2 & a_2+a_3 \\
a_4 & a_4
\end{bmatrix}
=
a_1\begin{bmatrix}
2 & 0 \\
0 & 0
\end{bmatrix}
+
a_2\begin{bmatrix}
1 & 1 \\
0 & 0
\end{bmatrix}
+
a_3\begin{bmatrix}
0 & 1 \\
0 & 0
\end{bmatrix}
+
a_4\begin{bmatrix}
0 & 0 \\
1 & 1
\end{bmatrix}.
\end{equation}

\subsection{Graph-theoretic construction of state splittings}\label{sec:vertexsplit}

{State splitting replaces a vertex by several copies and redistributes its incident edges; the edge shift of the new graph is conjugate to that of the old one (Section~3). There are two elementary operations: an \emph{out-splitting} partitions the outgoing edges of a vertex and duplicates its incoming edges, and an \emph{in-splitting} partitions the incoming edges and duplicates the outgoing edges. In a labeled graph every new edge inherits the label of the edge from which it is obtained.}

{\textbf{Out-splitting of a labeled graph} \cite[Section~2.4]{lind1995introduction}. For a vertex $I$ let $\mathcal E_I$ be the set of edges starting at $I$ and $\mathcal E^I$ the set of edges ending at $I$, and for a set $F$ of edges let $|F|_a$ be the number of edges in $F$ with label $a$. Choose for every vertex $I$ a partition $\mathcal E_I=\mathcal E_I^1\cup\cdots\cup\mathcal E_I^{m(I)}$, and let $\mathcal P$ be the collection of these partitions. The \emph{out-split graph} has the vertices $I^k$, $1\le k\le m(I)$, and for every edge $e\in\mathcal E_I^k$ from $I$ to $J$ it has $m(J)$ edges, from $I^k$ to $J^1,\ldots,J^{m(J)}$, all with the label of $e$. Thus each vertex is replaced by copies that share its out-edges among them, and every edge entering $I$ is copied to every copy of $I$. The \emph{in-split graph} is defined in the same way from partitions of the sets $\mathcal E^J$ of in-edges; the in-splitting of one vertex is described in detail below. The inverse operations are called out- and in-amalgamations.}

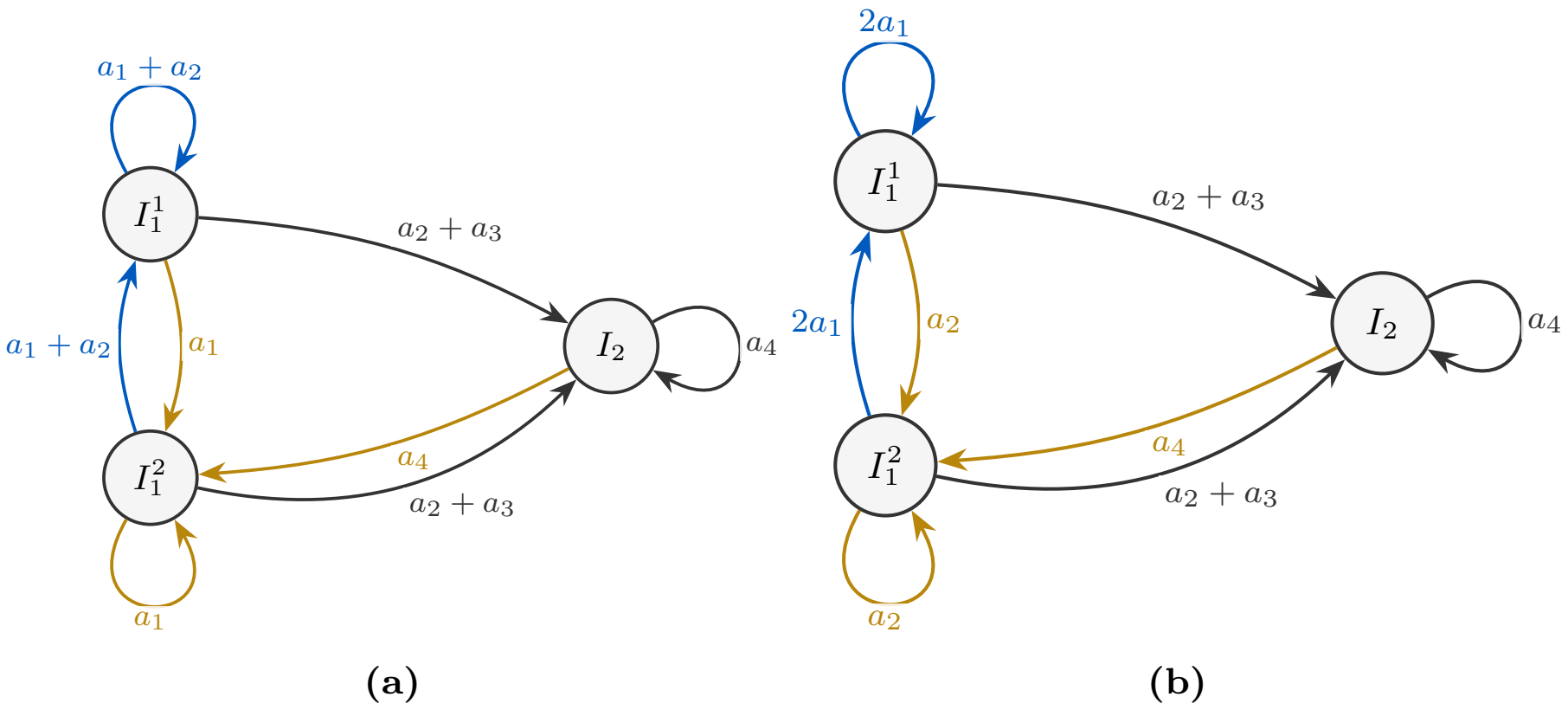
\begin{figure}
\centering
\begin{subfigure}{.5\textwidth}
  \centering
  \begin{adjustbox}{max width=\linewidth}
\begin{tikzpicture}[>=Stealth, scale=.95, every node/.append style={transform shape}]
    \node[smstate] (I1) at (0,2.4) {$I_1^1$};
    \node[smstate] (I2) at (0,0) {$I_1^2$};
    \node[smstate] (J) at (4.2,1.2) {$I_2$};
    \draw[smA] (I1) to[out=120,in=60,looseness=7] node[smlabel,above] {$a_1+a_2$} (I1);
    \draw[smA] (I2) to[bend left=18] node[smlabel,left] {$a_1+a_2$} (I1);
    \draw[smB] (I1) to[bend left=18] node[smlabel,right] {$a_1$} (I2);
    \draw[smB] (I2) to[out=-120,in=-60,looseness=7] node[smlabel,below] {$a_1$} (I2);
    \draw[smB] (J) to[bend left=12] node[smlabel,below right] {$a_4$} (I2);
    \draw[smedge] (I1) to[bend left=12] node[smlabel,above right] {$a_2+a_3$} (J);
    \draw[smedge] (I2) to[bend right=28] node[smlabel,below right] {$a_2+a_3$} (J);
    \draw[smedge] (J) to[out=30,in=-30,looseness=7] node[smlabel,right] {$a_4$} (J);
  \end{tikzpicture}
\end{adjustbox}
   \caption{}
  \label{fig:sub1}
\end{subfigure}%
\begin{subfigure}{.5\textwidth}
  \centering
  \begin{adjustbox}{max width=\linewidth}
\begin{tikzpicture}[>=Stealth, scale=.95, every node/.append style={transform shape}]
    \node[smstate] (I1) at (0,2.4) {$I_1^1$};
    \node[smstate] (I2) at (0,0) {$I_1^2$};
    \node[smstate] (J) at (4.2,1.2) {$I_2$};
    \draw[smA] (I1) to[out=120,in=60,looseness=7] node[smlabel,above] {$2a_1$} (I1);
    \draw[smA] (I2) to[bend left=18] node[smlabel,left] {$2a_1$} (I1);
    \draw[smB] (I1) to[bend left=18] node[smlabel,right] {$a_2$} (I2);
    \draw[smB] (I2) to[out=-120,in=-60,looseness=7] node[smlabel,below] {$a_2$} (I2);
    \draw[smB] (J) to[bend left=12] node[smlabel,below right] {$a_4$} (I2);
    \draw[smedge] (I1) to[bend left=12] node[smlabel,above right] {$a_2+a_3$} (J);
    \draw[smedge] (I2) to[bend right=28] node[smlabel,below right] {$a_2+a_3$} (J);
    \draw[smedge] (J) to[out=30,in=-30,looseness=7] node[smlabel,right] {$a_4$} (J);
  \end{tikzpicture}
\end{adjustbox}
   \caption{}
  \label{fig:sub2}
\end{subfigure}
\caption{{In-splitting of vertex $I_1$ of the graph $\mathcal G$ in Figure~\ref{Fig:GraphExample} by two partitions of its in-edges. (a) $\mathcal P_1=\{e^{(1)}_{a_1},e_{a_2}\}$, $\mathcal P_2=\{e^{(2)}_{a_1},f_{a_4}\}$; (b) $\mathcal P_1=\{e^{(1)}_{a_1},e^{(2)}_{a_1}\}$, $\mathcal P_2=\{e_{a_2},f_{a_4}\}$.} {Each arrow carries the corresponding entry of the symbolic matrix $A'$ (resp.\ $A''$). Edges entering $I_1^1$ (class $\mathcal P_1$) are blue and edges entering $I_1^2$ (class $\mathcal P_2$) are gold.}
}
\label{fig:test}
\end{figure}

{We now describe the in-splitting of one vertex in detail.} {For vertices $I,J$ and a label $a$ let $E_a(I,J)=\{e\in\mathcal E:\ s(e)=I,\ t(e)=J,\ \ell(e)=a\}$, so that $A_a(I,J)=|E_a(I,J)|$, and let $\mathcal E^I$ be the set of edges ending at $I$. Let $\mathcal V=\{I_1,\ldots,I_\ell\}$, and let $\mathcal P(I_1)=\{\mathcal P_1,\ldots,\mathcal P_m\}$ be a partition of $\mathcal E^{I_1}$ into nonempty classes. The classes are sets of \emph{edges}, not of labels: two edges with the same label may lie in different classes. The \textbf{in-splitting} of $I_1$ by $\mathcal P(I_1)$ replaces $I_1$ by $m$ vertices $I_1^1,\ldots,I_1^m$. An edge of class $\mathcal P_k$ is redirected so that it ends at $I_1^k$, and every edge that starts at $I_1$ (including a loop at $I_1$) is copied once to each of $I_1^1,\ldots,I_1^m$, with its label. Hence the coefficient matrices $B_a$ of the split graph, with vertex set $\{I_1^1,\ldots,I_1^m,I_2,\ldots,I_\ell\}$, are
\begin{align*}
B_a(I_1^\beta,I_1^k)&=|E_a(I_1,I_1)\cap\mathcal P_k|, & 1&\le\beta,k\le m,\\
B_a(I_\alpha,I_1^k)&=|E_a(I_\alpha,I_1)\cap\mathcal P_k|, & 2&\le\alpha\le\ell,\ 1\le k\le m,\\
B_a(I_1^k,I_\alpha)&=A_a(I_1,I_\alpha), & 1&\le k\le m,\ 2\le\alpha\le\ell,\\
B_a(I_\alpha,I_\beta)&=A_a(I_\alpha,I_\beta), & 2&\le\alpha,\beta\le\ell .
\end{align*}
Splitting several vertices at once, and out-splitting, are described above.

For the graph of Figure~\ref{Fig:GraphExample}, the edges ending at $I_1$ are the two loops $e^{(1)}_{a_1},e^{(2)}_{a_1}$ labeled $a_1$, the loop $e_{a_2}$ labeled $a_2$, and the edge $f_{a_4}$ from $I_2$ labeled $a_4$. The partition $\mathcal P_1=\{e^{(1)}_{a_1},e_{a_2}\}$, $\mathcal P_2=\{e^{(2)}_{a_1},f_{a_4}\}$ gives the in-split matrix $A'$ (Figure~\ref{fig:test}(a)):}

{\setlength{\arraycolsep}{2.5pt}\begin{align}
A'= \begin{bmatrix}
a_1+a_2 & a_1 & a_2+a_3 \\
a_1+a_2 & a_1 & a_2+a_3 \\
{0} & a_4 & a_4
\end{bmatrix}
=&\,
a_1 \begin{bmatrix}
1 & 1 & 0 \\
1 & 1 & 0 \\
0 & 0 & 0 \\
\end{bmatrix}
+
a_2 \begin{bmatrix}
1 & 0 & 1 \\
1 & 0 & 1 \\
0 & 0 & 0 \\
\end{bmatrix}
+
a_3 \begin{bmatrix}
0 & 0 & 1 \\
0 & 0 & 1 \\
0 & 0 & 0 \\
\end{bmatrix}+\\
&\,a_4 \begin{bmatrix}
0 & 0 & 0 \\
0 & 0 & 0 \\
0 & 1 & 1 \\
\end{bmatrix}. \nonumber
\end{align}}

{The partition $\mathcal P_1=\{e^{(1)}_{a_1},e^{(2)}_{a_1}\}$, $\mathcal P_2=\{e_{a_2},f_{a_4}\}$ gives $A''$ (Figure~\ref{fig:test}(b)):}

\[
A''= \begin{bmatrix}
2a_1 & a_2 & a_2+a_3 \\
2a_1 & a_2 & a_2+a_3 \\
0 & a_4 & a_4
\end{bmatrix},
\]
{whose coefficient matrices are read off in the same way.}

\subsection{Proofs and additional properties of simultaneous splitting}\label{sec:splitproofs}

{Boyle et al.\ \cite{boyle2013path} defined elementary row and column splittings over unital subrings of $\mathbb R$. Following them, when $A=SR$ and $B=RS$ with $S$ an integral division matrix and $R$ symbolic, $B$ is also called an \textit{elementary row splitting} of $A$; when $A=RS$ and $B=SR$ with $S$ an integral amalgamation matrix and $R$ symbolic, $B$ is called an \textit{elementary column splitting} of $A$. These are the elementary simultaneous out- and in-splittings of Definition~2.}

The {\bf symbolic edge matrix} $R$ for a partition $\mathcal{P}$ is a matrix of size $\mathcal W \times \mathcal V$ with entries
\begin{align}
    R(I^k, J) = {\sum_{a\in \mathcal{L}} a\, R_a(I^k, J)},
\end{align}
where {$R_a(I^k, J)= |\mathcal{E}_I^k \cap \mathcal{E}^J|_a$ is the number of edges labeled $a$ in the class $\mathcal E_I^k$ that end at $J$.}

\begin{proof}[Proof of Proposition~3]
Let $\mathcal V$ and $\mathcal W$ be the vertex sets of the original and of the split graph, let $\pi:\mathcal W\to\mathcal V$ send each split vertex to the vertex it was split from, and let $S$ be the division matrix of the splitting, $S(v,w)=1$ if and only if $\pi(w)=v$. Let $R$ be the symbolic edge matrix, so that $R_a(w,u)$ is the number of edges labeled $a$ in the class of $w$ that end at $u$. Since the classes at $v$ partition the out-edges of $v$,
\[
A_a(v,u)=\sum_{w\in\pi^{-1}(v)}R_a(w,u)=(SR_a)(v,u).
\]
In the out-split graph every edge of the class of $w$ that ends at $u$ is copied once to each $w'\in\pi^{-1}(u)$, so
\[
B_a(w,w')=R_a(w,\pi(w'))=(R_aS)(w,w').
\]
Since the classes are nonempty, $R$ has no zero row.

Conversely, let $S$ and $R$ with no zero row satisfy the identities, and let $\pi$ be the surjection determined by $S$. By $A_a(v,u)=\sum_{w\in\pi^{-1}(v)}R_a(w,u)$, the edges labeled $a$ from $v$ to $u$ can be distributed among the classes indexed by $w\in\pi^{-1}(v)$, exactly $R_a(w,u)$ of them to the class of $w$. Since the same $S$, hence the same $\pi$, is used for every label, this defines one partition of the out-edges of each vertex, independent of the labels, and the classes are nonempty because $R$ has no zero row. As above, the out-split graph has the coefficient matrices $R_a(w,\pi(w'))=(R_aS)(w,w')=B_a(w,w')$.

Finally, since $S$ is integral, $A=\sum_a aSR_a=SR$ and $B=\sum_a aR_aS=RS$.
\end{proof}

\begin{example}
{Let $A=A_{\mathcal G}$ be the symbolic matrix \eqref{SymbolicMatrix} of the graph in Figure~\ref{Fig:GraphExample}. The out-edges of $I_1$ are the two loops $e^{(1)}_{a_1},e^{(2)}_{a_1}$ labeled $a_1$, the loop $e_{a_2}$ labeled $a_2$, and the edges $g_{a_2}$ and $g_{a_3}$ to $I_2$ labeled $a_2$ and $a_3$. Let $\mathcal P=\{\mathcal P_1,\mathcal P_2\}$ be the partition of these out-edges with $\mathcal P_1=\{e^{(1)}_{a_1},e_{a_2},g_{a_2}\}$ and $\mathcal P_2=\{e^{(2)}_{a_1},g_{a_3}\}$.
Then the out-splitting matrix is
\[
\adjustbox{max width=\linewidth}{$\displaystyle
B=\begin{bmatrix}
a_1+a_2 & a_1+a_2 & a_2 \\
a_1 & a_1 & a_3 \\
a_4 & a_4 & a_4
\end{bmatrix}=
a_1 \begin{bmatrix}
1 & 1 & 0 \\
1 & 1 & 0 \\
0 & 0 & 0
\end{bmatrix}+
a_2 \begin{bmatrix}
1 & 1 & 1 \\
0 & 0 & 0 \\
0 & 0 & 0
\end{bmatrix}+
a_3 \begin{bmatrix}
0 & 0 & 0 \\
0 & 0 & 1 \\
0 & 0 & 0
\end{bmatrix}+
a_4 \begin{bmatrix}
0 & 0 & 0 \\
0 & 0 & 0 \\
1 & 1 & 1
\end{bmatrix},
$}
\]
and $A=SR$, $B=RS$ with
\[S=\begin{bmatrix}
1 & 1 & 0 \\
0 & 0 & 1
\end{bmatrix},\qquad
R =\sum_{i=1}^4 a_i R_i=
 \begin{bmatrix}
a_1+a_2 & a_2 \\
a_1 & a_3 \\
a_4 & a_4
\end{bmatrix},
\]
where
\[R_1=\begin{bmatrix}
1 & 0 \\
1 & 0 \\
0 & 0
\end{bmatrix},\
R_2=\begin{bmatrix}
1 & 1 \\
0 & 0 \\
0 & 0
\end{bmatrix},\
R_3=\begin{bmatrix}
0 & 0 \\
0 & 1 \\
0 & 0
\end{bmatrix}
\ \mbox{and} \
R_4=\begin{bmatrix}
0 & 0 \\
0 & 0 \\
1 & 1
\end{bmatrix}.
\]
Note that $A_i=SR_i$ and $B_i=R_iS$ for every label $a_i$, with the \emph{same} division matrix $S$.}

\end{example}

{Different simultaneous amalgamations of the same symbolic matrix may identify different sets of vertices. {By Definition~2 and Proposition~3, a set of vertices can be merged by a simultaneous out-amalgamation exactly when their columns agree in every coefficient matrix $A_a$ (the rows of the merged vertices are added); for an in-amalgamation, their rows must agree.} The following lemma shows that two amalgamations of the same type always have a common coarsening; for edge shifts and integral matrices see \cite{kitchens2012symbolic}.}

\begin{lem}[{Common simultaneous amalgamation}] \label{Kitchens-splitting}
{Let $A=\sum_{a}aA_a$ be a symbolic matrix, and let $B^{(1)}$ and $B^{(2)}$ be simultaneous out-amalgamations of $A$, obtained by merging the classes of equivalence relations $\sim_1$ and $\sim_2$ on $\mathcal V(A)$; here vertices in one class have equal columns in every $A_a$. Then there is a symbolic matrix $C$ that is a simultaneous out-amalgamation of both $B^{(1)}$ and $B^{(2)}$. The same holds for in-amalgamations (vertices with equal rows in every $A_a$).}
\end{lem}

\begin{proof}[Proof of Lemma~\ref{Kitchens-splitting}]
{Let $\sim$ be the equivalence relation generated by $\sim_1$ and $\sim_2$. If $v\sim w$, there is a chain $v=v_0,v_1,\ldots,v_r=w$ in which consecutive vertices are related by $\sim_1$ or $\sim_2$. Equality of columns is transitive, so the columns of $v$ and $w$ agree in every $A_a$. Hence merging the classes of $\sim$ is a simultaneous out-amalgamation of $A$, with result $C_a([I],[J])=\sum_{I'\in[I]}A_a(I',J)$ for any $J\in[J]$.
Every class of $\sim$ is a union of classes of $\sim_1$. In $B^{(1)}_a$ the entry in row $[I]_1$ and column $[v]_1$ is $\sum_{I'\in[I]_1}A_a(I',v)$, so for $v\sim w$ the columns $[v]_1$ and $[w]_1$ of $B^{(1)}_a$ are equal for every $a$. Merging the $\sim_1$-classes that lie in a common $\sim$-class is therefore a simultaneous out-amalgamation of $B^{(1)}$, and its result has entries $\sum_{I'\in[I]}A_a(I',J)$, that is, it equals $C$. The same argument applies to $B^{(2)}$, and the in-amalgamation case follows by transposition.

Mixed in- and out-amalgamations are not covered by the lemma.}
\end{proof}

\section{Supplement to Section~3: Preservation of labeled dynamics under simultaneous splitting}

\begin{proof}[Proof of Theorem~5]
It suffices to consider one elementary step. Suppose first that $A_a=SR_a$ and $B_a=R_aS$ for every $a\in\mathcal L$, with a division matrix $S$ that does not depend on $a$, and let $\pi:\mathcal W\to\mathcal V$ be the surjection determined by $S$ from the vertex set of $G_B$ to that of $G_A$. As in the proof of Proposition~3 (whose converse part does not use the absence of zero rows), the matrices $R_a$ distribute the out-edges of each vertex $v$ of $G_A$ among the classes indexed by $w\in\pi^{-1}(v)$; for an edge $e$ of $G_A$ let $c(e)\in\mathcal W$ be the index of its class. Up to isomorphism, $G_B$ has, for every edge $e$ of $G_A$ and every $w'\in\pi^{-1}(t(e))$, one edge from $c(e)$ to $w'$ with the label of $e$. The map sending each such edge to $e$ induces a $1$-block code $\psi:X_{G_B}\to X_{G_A}$ with $\mathcal L_A\circ\psi=\mathcal L_B$. Conversely, a bi-infinite path $(e_i)_{i\in\mathbb Z}$ of $G_A$ has exactly one preimage: its $i$-th edge is the copy of $e_i$ from $c(e_i)$ to $c(e_{i+1})$. Hence $\psi$ is a conjugacy, and its inverse is a $2$-block code with memory $0$ and anticipation $1$. A vertex of $G_B$ whose class is empty (a zero row of $R$) has no out-edges and lies on no bi-infinite path, so empty classes do not affect this argument.

For an in-splitting, $A_a=T_aV$ and $B_a=VT_a$, the same argument applied to the graphs with all edges reversed gives a label-preserving $1$-block conjugacy $\psi:X_{G_B}\to X_{G_A}$ whose inverse has memory $1$ and anticipation $0$. An amalgamation step is the inverse of a splitting step. Composing the conjugacies of the $m$ steps gives a conjugacy $\phi:X_{G_A}\to X_{G_B}$ with $\mathcal L_B\circ\phi=\mathcal L_A$ (in general a sliding block code, not a $1$-block code). Since $\phi$ is onto,
\[
X_A=\mathcal L_A(X_{G_A})=\mathcal L_B(\phi(X_{G_A}))=\mathcal L_B(X_{G_B})=X_B .
\]
\end{proof}

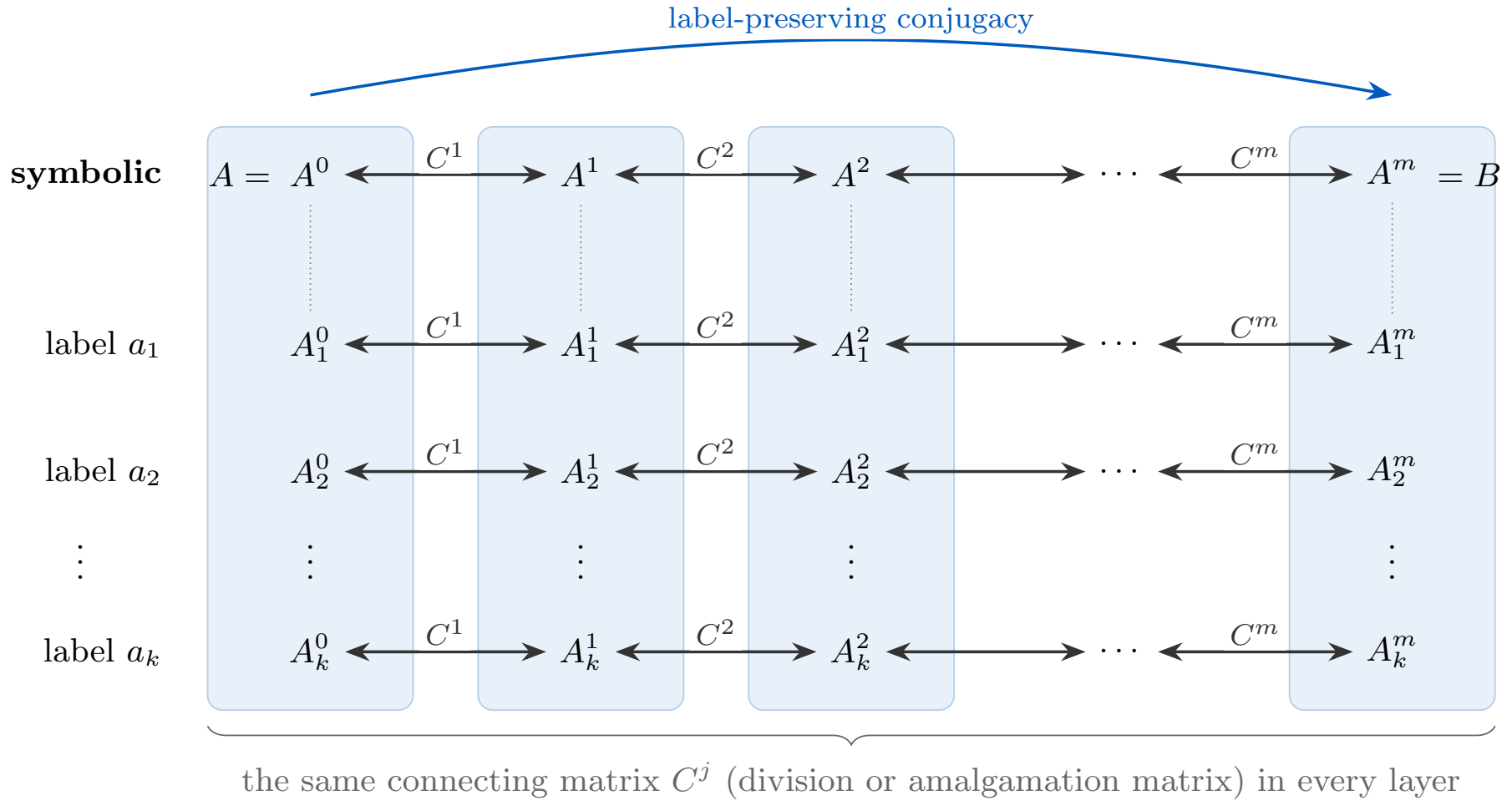
\begin{figure}[ht]
\centering
\begin{adjustbox}{max width=\linewidth}
\begin{tikzpicture}[>=Stealth, x=2.55cm, y=1cm, font=\small]
  \foreach \c in {0,1,2,4}{
    \filldraw[fill=figshade, draw=figshadeline, rounded corners=4pt] (\c-0.38,0.45) rectangle (\c+0.38,-5.05);
  }
  \node[anchor=east, font=\small\bfseries] at (-0.5,0) {symbolic};
  \node[anchor=east] at (-0.5,-1.6) {label $a_1$};
  \node[anchor=east] at (-0.5,-2.8) {label $a_2$};
  \node[anchor=east] at (-0.5,-4.5) {label $a_k$};
  \node at (-0.85,-3.55) {$\vdots$};
  \foreach \r/\y/\s in {0/0/{}, 1/-1.6/1, 2/-2.8/2, 3/-4.5/k}{
    \node (n0\r) at (0,\y) {$A^{0}_{\s}$};
    \ifnum\r=0 \node[left=-2pt, font=\small] at (n0\r.west) {$A=$}; \fi
    \node (n1\r) at (1,\y) {$A^{1}_{\s}$};
    \node (n2\r) at (2,\y) {$A^{2}_{\s}$};
    \node (n3\r) at (3,\y) {$\cdots$};
    \node (n4\r) at (4,\y) {$A^{m}_{\s}$};
    \ifnum\r=0 \node[right=-2pt, font=\small] at (n4\r.east) {$=B$}; \fi
    \draw[smedge,<->] (n0\r) -- node[smlabel,above] {$C^1$} (n1\r);
    \draw[smedge,<->] (n1\r) -- node[smlabel,above] {$C^2$} (n2\r);
    \draw[smedge,<->] (n2\r) -- (n3\r);
    \draw[smedge,<->] (n3\r) -- node[smlabel,above] {$C^m$} (n4\r);
  }
  \foreach \c in {0,1,2,4}{
    \draw[densely dotted, black!50] (n\c0) -- (n\c1);
    \node at (\c,-3.55) {$\vdots$};
  }

  \draw[decorate, decoration={brace, amplitude=5pt, mirror}, black!60] (-0.38,-5.2) -- (4.38,-5.2)
     node[midway, below=6pt] {the same connecting matrix $C^j$ (division or amalgamation matrix) in every layer};
  \draw[smA] (0,0.75) to[bend left=10] node[smlabel,above] {label-preserving conjugacy} (4,0.75);
\end{tikzpicture}
\end{adjustbox}
\caption{{Simultaneous splitting and amalgamation of symbolic matrices (Theorem~5). At each step the same connecting matrix $C^j$ acts on all coefficient matrices (shaded columns). The chain induces a label-preserving conjugacy between the underlying edge shifts of $A$ and $B$. Chains chosen independently for each label need not have this property (Example~1).}}
\label{Fig:DT}
\end{figure}

\begin{proof}[Proof of Proposition~6]
It suffices to consider one step, $A=SR$ and $B=RS$, where one factor is integral and the other symbolic. If $S$ is integral, then $A_a=SR_a$ and $B_a=R_aS$ for every label, and for $w=b_1\cdots b_k$ the cyclic invariance of the trace gives
\[
T_w(A)=\operatorname{tr}\big(SR_{b_1}SR_{b_2}\cdots SR_{b_k}\big)=\operatorname{tr}\big(R_{b_1}SR_{b_2}S\cdots R_{b_k}S\big)=T_w(B).
\]
If $R$ is integral, then $A_a=S_aR$ and $B_a=RS_a$, and the same argument applies. This covers out-splittings ($A_a=SR_a$) and in-splittings ($A_a=T_aV$); since the identity is symmetric in $A$ and $B$, it also covers amalgamations. For the empty word the statement fails, since $T_\varepsilon(A)$ is the number of vertices.
\end{proof}

For simultaneous splittings Proposition~6 also follows from Theorem~5, since $T_w$ is the number of points $x$ of the underlying edge shift with $\sigma^k(x)=x$ whose label begins with $w$, and a label-preserving conjugacy preserves this number; for general elementary symbolic refactorizations it follows in the same way from Remark~\ref{rem:bipartite}. The trace computation above is a direct algebraic proof.

\begin{rem}
The mixed-label traces are invariants of the presentation under label-preserving conjugacy of the underlying edge shifts, not invariants of the presented sofic shift alone. For the one-vertex graph with two loops labeled $a$ of Section~2.1, $A=[2a]$ and $A'=[a]$ both present $\{a^\infty\}$, but $T_{a^k}(A)=2^k\neq1=T_{a^k}(A')$.
\end{rem}

\begin{rem}\label{rem:bipartite}
{The conclusion of Theorem~5 holds for every elementary symbolic refactorization (Definition~2), not only for simultaneous splittings. This is the bipartite construction that underlies elementary strong shift equivalence and Nasu's bipartite codes \cite[Section~7.2]{lind1995introduction}, \cite{nasu1986topological}; we include it as an interpretation, not as a new result. Let $A=SR$ and $B=RS$ with $S$ nonnegative integral and $R=\sum_a aR_a$ symbolic. Consider the graph with vertex set $\mathcal V(A)\sqcup\mathcal V(B)$ that has $S(v,w)$ unlabeled edges from $v\in\mathcal V(A)$ to $w\in\mathcal V(B)$ and $R_a(w,v')$ edges labeled $a$ from $w$ to $v'\in\mathcal V(A)$. Since $A_a=SR_a$ and $B_a=R_aS$, the edges of $G_A$ labeled $a$ from $v$ to $v'$ can be identified with the paths $(s,r)$ of length two from $v$ to $v'$ whose second edge $r$ has label $a$, and the edges of $G_B$ with the paths $(r,s)$. The map
\[
\big((s_i,r_i)\big)_{i\in\mathbb Z}\longmapsto\big((r_i,s_{i+1})\big)_{i\in\mathbb Z}
\]
is a conjugacy from $X_{G_A}$ onto $X_{G_B}$: it is a $2$-block code, and its inverse, which recovers $(s_i,r_i)$ from the coordinates $i-1$ and $i$ of the image, is also a $2$-block code. At position $i$ both edges carry the label of $r_i$, so the conjugacy preserves labels. If instead $S$ is symbolic and $R$ integral, the label is carried by $s_i$, and $((s_i,r_i))_i\mapsto((r_{i-1},s_i))_i$ is label-preserving. Hence symbolic matrices connected by a chain of elementary symbolic refactorizations, for example by the diagonal refactorizations of Section~\ref{Sec:Path-Method}, have edge shifts related by a label-preserving conjugacy, and they present the same sofic shift.}
\end{rem}

\section{{Diagonal refactorization and simultaneous similarity}} \label{Sec:Path-Method}
{{%
The results of Section~3 show that label-independent connecting matrices preserve both the underlying edge dynamics and the mixed-label trace invariants. We now investigate more general algebraic relations between symbolic matrices.}

{Kim and Roush \cite{kim1991path} and Boyle et al.\ \cite{boyle2013path} studied strong shift equivalence and shift equivalence over subrings of $\mathbb R$. We extend the diagonal refactorization framework of Boyle et al.\ to symbolic matrices (Section~\ref{sec:diagref}) and establish conditions under which elementary splittings yield a simultaneous similarity over the integers (Section~\ref{sec:unimod}). As in the preceding section, the essential distinction is between relations that share a common connecting matrix and relations established independently for the individual labels (Section~\ref{sec:simsim}).}

}

\subsection{{Symbolic diagonal refactorization}}\label{sec:diagref}

\begin{defn}\label{defn diag}
A diagonal refactorization for symbolic matrices $A$ and $B$ is an {elementary symbolic refactorization (Definition~2)} such that $A=DX$ and $B=XD$, where $D$ is a non-degenerate symbolic diagonal matrix and $X$ is a {nonnegative} integral matrix. {A matrix is \emph{non-degenerate} if it has no zero row and no zero column; for a diagonal matrix this means that every diagonal entry is nonzero.}
\end{defn}

{ The canonical factorization of a non-degenerate integral matrix was introduced by Williams as the ``Williams factorization'', \cite{williams1973classification}.
Also, {Boyle et al.\ \cite{boyle2013path}} expressed diagonal refactorization and canonical refactorization for matrices over semiring $\mathcal U$. {We use its symbolic version.}
}

{\begin{defn}[Williams factorization]\label{defn:williams}
Let $M$ be a non-degenerate symbolic matrix with row index set $\mathcal I$ and column index set $\mathcal J$, and let
\[
\mathcal E=\{(i,j)\in\mathcal I\times\mathcal J:\ M(i,j)\neq 0\}.
\]
The \textbf{Williams factorization} of $M$ is $M=U_MD_MV_M$, where $U_M$ is the $\mathcal I\times\mathcal E$ division matrix, $V_M$ the $\mathcal E\times\mathcal J$ amalgamation matrix and $D_M$ the $\mathcal E\times\mathcal E$ symbolic diagonal matrix given by
\[
\adjustbox{max width=\linewidth}{$\displaystyle
U_M\big(i',(i,j)\big)=\mathbf 1_{\{i'=i\}},\qquad V_M\big((i,j),j'\big)=\mathbf 1_{\{j'=j\}},\qquad D_M\big((i,j),(i,j)\big)=M(i,j)
$}
\]
\cite[Definition~2.8]{boyle2013path}.
\end{defn}
The factorization holds because each nonzero entry $M(i,j)$ is associated with exactly one intermediate index $(i,j)\in\mathcal E$; $U_M$ is a division matrix because $M$ has no zero row, and $V_M$ is an amalgamation matrix because $M$ has no zero column.}

{The following example illustrates the construction.}

Suppose
\begin{align}
M=\begin{bmatrix}
	a & 0 & c\\
	b & a & 0 \\
	0 & 0 & d
	\end{bmatrix}.
\end{align}
For matrix $M$, we have $\mathcal E = \{(1,1), (1,3), (2,1), (2,2), (3,3)\}$.
For the matrix $U_M$, the rows are from index set $\mathcal I = \{1,2,3\}$ and columns are from $\mathcal E$. Therefore,
\begin{align}
U_M=\begin{bmatrix}
	1 & 1 & 0 & 0 & 0\\
	0 & 0 & 1 & 1 & 0 \\
	0 & 0 & 0 & 0 & 1
	\end{bmatrix}.
\end{align}
Also, we can define for $V_M$ that index set $\mathcal J = \{1,2,3\}$ as below;
\begin{align}
V_M=\begin{bmatrix}
	1 & 0 & 0\\
	0 & 0 & 1\\
	1 & 0 & 0\\
	0 & 1 & 0\\
	0 & 0 & 1
	\end{bmatrix}.
\end{align}
{and $D_M=\operatorname{diag}(a,c,b,a,d)$, so that $M=U_MD_MV_M$.}

\begin{prop}[~\cite{boyle2013path}] \label{Boyle-2.10}
Suppose $A=RS$ and $B=SR$ is an elementary strong shift equivalence over a semiring $\mathcal U$ containing $\{0,1\}$; $\mathcal U$ has no zero divisors; and the matrices $A, B$ are non-degenerate. Then there are non-degenerate matrices $C_1, C_2, D$ over $\mathcal U$ such that $D$ is diagonal and
\begin{enumerate}
    \item $C_1$ is an elementary row splitting of $A$,
    \item There is a matrix $X$ over $\mathcal U$ such that $DX=C_1$ and $XD=C_2$,
    \item $C_2$ is an elementary column splitting of $B$.
\end{enumerate}
\end{prop}

{Applied to each step of a chain of elementary strong shift equivalences, Proposition~\ref{Boyle-2.10} gives a diagonal refactorization for every step; in general this does not give a single diagram of this form connecting the ends of the chain.}
{The next proposition is the symbolic analogue of Proposition~\ref{Boyle-2.10} when one of the two factors is integral.}

\begin{prop} \label{SSE-DR}
{Let $A=RS$ and $B=SR$ be non-degenerate symbolic matrices, where $R=\sum_a aR_a$ is a symbolic matrix and $S$ is a nonnegative integral matrix. Then there are symbolic matrices $C_1,C_2$, a non-degenerate symbolic diagonal matrix $D$ and a nonnegative integral matrix $X$ such that
\begin{enumerate}
\item $C_1$ is an elementary row splitting of $A$,
\item $C_2$ is an elementary column splitting of $B$,
\item $C_1=DX$ and $C_2=XD$.
\end{enumerate}
In terms of {coefficient matrices}, $(C_1)_a=D_aX$ and $(C_2)_a=XD_a$ for every label $a$, with the same $X$ for all labels.}
\end{prop}
\begin{proof}
{Let $R=UDV$ be the Williams factorization of $R$ (Definition~\ref{defn:williams}), where $U=U_R$ is a division matrix, $V=V_R$ is an amalgamation matrix (both because $R$ has no zero row or column: {a zero row of $R$ would give a zero row of $A=RS$, and a zero column of $R$ a zero column of $B=SR$}) and $D=D_R=\sum_a aD_a$ is symbolic diagonal. Then
\[
A=UDVS,\qquad B=SUDV .
\]
Put $C_1=DVSU$, $C_2=VSUD$ and $X=VSU$. Since $A=U(DVS)$ and $C_1=(DVS)U$ with $U$ a division matrix, $C_1$ is an elementary row splitting of $A$. Since $B=(SUD)V$ and $C_2=V(SUD)$ with $V$ an amalgamation matrix, $C_2$ is an elementary column splitting of $B$. The matrix $X$ is a product of nonnegative integral matrices, and $C_1=DX$, $C_2=XD$. Finally, $X$ is integral, so $DX=\sum_a a\,D_aX$ and $XD=\sum_a a\,XD_a$.
No product of two symbolic matrices occurs in this argument. If instead $R$ is integral and $S$ is symbolic, write $S=UDV$. Then $B=U(DVR)$ and $A=(RUD)V$, so $C'_2=DVRU$ is an elementary row splitting of $B$, $C'_1=VRUD$ is an elementary column splitting of $A$, and $C'_2=DX'$, $C'_1=X'D$ with $X'=VRU$: the roles of $A$ and $B$, and of row and column splittings, are interchanged.}
\end{proof}
{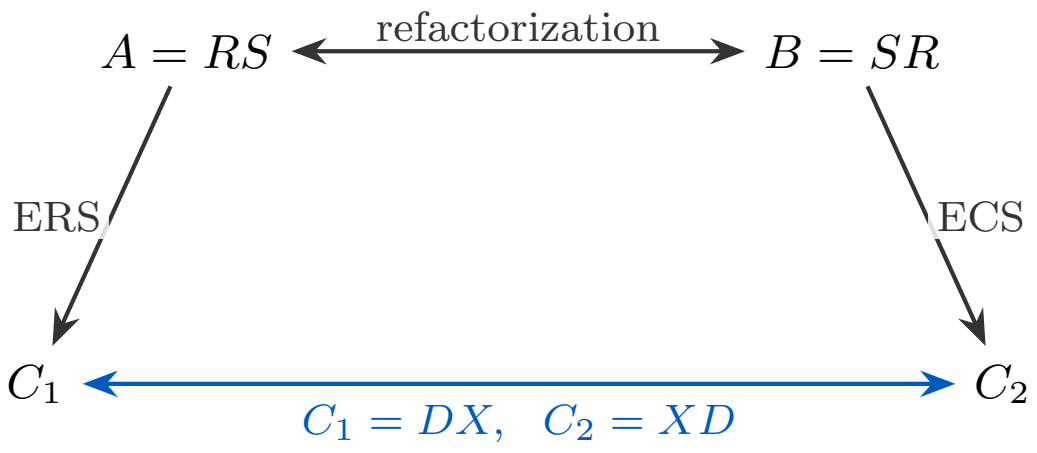
\begin{figure}[ht]
\centering
\begin{adjustbox}{max width=\linewidth}
\begin{tikzpicture}[>=Stealth, font=\small]
  \node (A) at (0,2.2) {$A=RS$};
  \node (B) at (4.4,2.2) {$B=SR$};
  \node (C1) at (-1,0) {$C_1$};
  \node (C2) at (5.4,0) {$C_2$};
  \draw[smedge,<->] (A) -- node[smlabel,above] {refactorization} (B);
  \draw[smedge] (A) -- node[smlabel,left] {ERS} (C1);
  \draw[smedge] (B) -- node[smlabel,right] {ECS} (C2);
  \draw[smedge,<->,splitA] (C1) -- node[smlabel,below=2pt] {$C_1=DX,\ \ C_2=XD$} (C2);
\end{tikzpicture}
\end{adjustbox}
\caption{Proposition~\ref{SSE-DR}: with $R=UDV$, the elementary row splitting (ERS) $C_1=DVSU$ of $A$ and the elementary column splitting (ECS) $C_2=VSUD$ of $B$ are related by a diagonal refactorization with the integral matrix $X=VSU$.}
\label{fig:SSE-DR}
\end{figure}
}
{The construction is performed on the symbolic factor as a whole, so the division and amalgamation matrices are common to all labels. In particular, no multiplication of two degree-one symbolic factors is required.}

{Proposition~\ref{Boyle-2.10} establishes diagonal refactorization over a general semiring under the stated hypotheses, and Proposition~\ref{SSE-DR} specializes this construction to symbolic refactorizations with one integral factor. If both factors are symbolic, $RS$ contains products $ab$ of two labels, and the relation between the coefficient matrices is no longer label by label.}

\subsection{{Unimodular similarity after splitting}}\label{sec:unimod}

\begin{defn}\label{defn: matrix conjugate}
{Let $\mathcal U\subset\mathbb R$ be a unital subring, and let $A=\sum_a aA_a$ and $B=\sum_a aB_a$ be square symbolic matrices of size $n\ge 1$ whose coefficient matrices $A_a$ and $B_a$ have entries in $\mathcal U$ (for the symbolic matrix of a graph the entries lie in $\mathbb N_0\subset\mathcal U$). Then $A$ and $B$} are {\textbf{similar over $\mathcal U$}} if there exists a matrix $W \in GL(n, \mathcal U)$ such that $AW=WB$. { ( See \cite{campbell1991two})}
\end{defn}
{Thus similarity means $A_aW=WB_a$ for every label $a$ with the \emph{same} invertible matrix $W$ (Proposition~\ref{Sym-conj}). This is an algebraic relation, simultaneous similarity of the coefficient matrices over $\mathcal U$, and should not be confused with topological conjugacy of the associated shift spaces.}

{Similarity over $\mathcal U$ preserves the mixed traces $T_w$ of Proposition~6, since $W^{-1}A_{a_1}\cdots A_{a_k}W=B_{a_1}\cdots B_{a_k}$.}

{Proposition~\ref{SSE-DR} gives a diagonal refactorization in which the diagonal factor $D$ is symbolic and the second factor $X$ is integral: $C_1=DX$, $C_2=XD$. We now consider the complementary setting, in which the diagonal factor is integral and the second factor is symbolic: $A=DC$ and $B=CD$ with $C=\sum_a aC_a$, that is, $A_a=DC_a$ and $B_a=C_aD$ with one integral diagonal matrix $D$ for all labels. Theorem~\ref{mainThm} therefore does not follow from Proposition~\ref{SSE-DR}. The additional structure allows us to construct a common unimodular similarity after one elementary row splitting and one elementary column splitting.}

\begin{thm}[{Unimodular simultaneous similarity after diagonal refactorization}] \label{mainThm}
{Let $A=\sum_{a}aA_a$ and $B=\sum_{a}aB_a$ be $n\times n$ symbolic matrices. Suppose there are nonnegative integral matrices $C_a$ and one integral diagonal matrix
\[
D=\begin{bmatrix}E&0\\0&I_{n-k}\end{bmatrix},\qquad E=\mathrm{diag}(e_1,\ldots,e_k),\quad e_j\in\mathbb Z,\ e_j\ge 2,
\]
such that $A_a=DC_a$ and $B_a=C_aD$ for every label $a$; equivalently, $A=DC$ and $B=CD$ with $C=\sum_a aC_a$. Then there are symbolic matrices $A'$ and $B'$ such that $A'$ is an elementary row splitting of $A$, $B'$ is an elementary column splitting of $B$, and $A'W=WB'$ for a matrix $W\in GL(n+k,\mathbb Z)$ that does not depend on the label.}
\end{thm}

{\begin{proof}
For each label $a$, write the coefficient matrix $C_a$ in block form
\[
C_a=\begin{bmatrix}C_{11,a}&C_{12,a}\\ C_{21,a}&C_{22,a}\end{bmatrix},
\]
where $C_{11,a}$ is of size $k\times k$. Define the division and amalgamation matrices
\[
U=\begin{bmatrix}I_k&I_k&0\\0&0&I_{n-k}\end{bmatrix},\qquad V=U^{\top};
\]
both are independent of the label. For each $a\in\mathcal L$ define
\[
\adjustbox{max width=\linewidth}{$\displaystyle
X_a=\begin{bmatrix}C_{11,a}&C_{12,a}\\(E-I_k)C_{11,a}&(E-I_k)C_{12,a}\\ C_{21,a}&C_{22,a}\end{bmatrix},\qquad
Y_a=\begin{bmatrix}C_{11,a}&C_{11,a}(E-I_k)&C_{12,a}\\ C_{21,a}&C_{21,a}(E-I_k)&C_{22,a}\end{bmatrix}.
$}
\]
Since $E-I_k$ is a nonnegative integral diagonal matrix, $X_a$ and $Y_a$ are nonnegative integral matrices. (For non-integral $E$, for instance $E=\frac12I_k$, these blocks can be negative.) Direct multiplication gives
\[
UX_a=DC_a=A_a,\qquad Y_aV=C_aD=B_a .
\]
Therefore, with $X=\sum_a aX_a$ and $Y=\sum_a aY_a$, we obtain $A=UX$ and $B=YV$, and the symbolic matrices
\[
A'=XU,\qquad B'=VY
\]
are an elementary row splitting of $A$ and an elementary column splitting of $B$, respectively. Now define
\[
W=\begin{bmatrix}0&I_k&0\\ I_k&E-2I_k&0\\ 0&0&I_{n-k}\end{bmatrix}.
\]
For every label $a$, block multiplication yields $X_aUW=WVY_a$, that is, $A'_aW=WB'_a$, and by coefficientwise equality $A'W=WB'$. Finally,
\[
W^{-1}=\begin{bmatrix}2I_k-E&I_k&0\\ I_k&0&0\\ 0&0&I_{n-k}\end{bmatrix},\qquad \det W=(-1)^k,
\]
so $W\in GL(n+k,\mathbb Z)$, and the same unimodular matrix establishes the similarity for every coefficient matrix. The common diagonal matrix $D$ ensures that the splitting matrices $U,V$ and the unimodular matrix $W$ can be chosen independently of the label: $U$ and $V$ depend only on $k$, and $W$ only on $E$.
\end{proof}
}

{Over $\mathbb Q$ the conclusion of Theorem~\ref{mainThm} is weaker than what is already true before splitting: $D$ is invertible and $D^{-1}A_aD=C_aD=B_a$, so $A$ and $B$ are similar over $\mathbb Q$. The point of Theorem~\ref{mainThm} is that one row splitting and one column splitting make the similarity \emph{unimodular and integral}, although $D$ itself is not unimodular. Similarity is an algebraic relation; it does not imply topological conjugacy or strong shift equivalence over $\mathbb Z_+$.

The row splitting of $A$ in the proof replaces each vertex $j\le k$ by two copies whose rows in $X_a$ are the $j$-th row of $C_a$ and $e_j-1$ times this row, for every label $a$; the column splitting of $B$ does the same with the columns of $Y_a$. If partition classes are required to be nonempty, one assumes in addition that the first $k$ rows and the first $k$ columns of $\sum_aC_a$ are nonzero.

\begin{example}\label{ex:unimod}
Let $k=1$, $D=\mathrm{diag}(3,1)$ and $C=\left[\begin{smallmatrix}0&1\\3&0\end{smallmatrix}\right]$, and let $A$ and $B$ be the symbolic matrices with one label $a$ and
\[
A_a=DC=\begin{bmatrix}0&3\\3&0\end{bmatrix},\qquad B_a=CD=\begin{bmatrix}0&1\\9&0\end{bmatrix}.
\]
They are similar over $\mathbb Q$, but not over $\mathbb Z$: every entry of $A_a$ is divisible by $3$, hence so is every entry of $W^{-1}A_aW$ for $W\in GL(2,\mathbb Z)$, whereas $B_a$ has an entry $1$. The construction in the proof of Theorem~\ref{mainThm} gives
\[
A'_a=\begin{bmatrix}0&0&1\\0&0&2\\3&3&0\end{bmatrix},\qquad
B'_a=\begin{bmatrix}0&0&1\\0&0&1\\3&6&0\end{bmatrix},\qquad
W=\begin{bmatrix}0&1&0\\1&1&0\\0&0&1\end{bmatrix},
\]
and $A'_aW=WB'_a$, although $A'_a\neq B'_a$. Here $W$ is unimodular but not a permutation matrix. (When all $e_j=2$, the block formulas give $A'=B'$, and $W$ is a permutation matrix.)
\end{example}

\subsection{{Simultaneous similarity and its obstructions}}\label{sec:simsim}

\begin{prop} \label{Sym-conj}
Suppose $\mathcal{U}$ is a unital subring of $\mathbb{R}$.
Let $A=\sum_{a_i\in \mathcal{P}}a_iA_i$ and $B=\sum_{a_i\in \mathcal{P}}a_iB_i$ be two $n \times n$ symbolic matrices where $A_i,\, B_i$ are their respective {coefficient matrices}, and let $W\in GL(n,\mathcal U)$. Then $AW=WB$ if and only if $W^{-1}A_iW=B_i$ for every $a_i\in\mathcal P$. In particular, $A$ and $B$ are similar over $\mathcal U$ (Definition~\ref{defn: matrix conjugate}) if and only if one matrix $W\in GL(n,\mathcal U)$, diagonal or not, satisfies $W^{-1}A_iW=B_i$ for all $i$.
\end{prop}
\begin{proof}
We have $AW=\sum_i a_iA_iW$ and $WB=\sum_i a_iWB_i$. Since the labels $a_i$ are distinct, two symbolic matrices are equal if and only if their {coefficient matrices} are equal label by label. Hence $AW=WB$ if and only if $A_iW=WB_i$ for all $i$.
\end{proof}

This elementary observation shows that the relevant condition is simultaneous similarity of the {coefficient matrices}. The assumption that one matrix $W$ works for all labels cannot be dropped:

\begin{example}\label{ex:diag}
Let
\[
A_1=\begin{bmatrix} 0&2\\ 1&0\end{bmatrix},\quad
B_1=\begin{bmatrix} 0&1\\ 2&0\end{bmatrix},\quad
A_2=B_2=\begin{bmatrix} 0&1\\ 2&0\end{bmatrix},
\]
and $A=a_1A_1+a_2A_2$, $B=a_1B_1+a_2B_2$. For each label separately the {coefficient matrices} are similar: $W_1^{-1}A_1W_1=B_1$ with $W_1=\mathrm{diag}(2,1)$ (or with the permutation matrix $\left[\begin{smallmatrix}0&1\\1&0\end{smallmatrix}\right]$, so even over $\mathbb Z$), and $W_2=I$. However,
\[
\adjustbox{max width=\linewidth}{$\displaystyle
T_{a_1a_2}(A)=\operatorname{tr}(A_1A_2)=\operatorname{tr}\begin{bmatrix}4&0\\0&1\end{bmatrix}=5,\qquad
T_{a_1a_2}(B)=\operatorname{tr}(B_1B_2)=\operatorname{tr}\begin{bmatrix}2&0\\0&2\end{bmatrix}=4 .
$}
\]
If $W^{-1}A_iW=B_i$ for $i=1,2$ with one invertible $W$, then $B_1B_2=W^{-1}A_1A_2W$ and the traces would agree. Hence no invertible matrix $W$, diagonal or not and over any field, satisfies $AW=WB$.
\end{example}
{These examples illustrate that the existence of a common connecting matrix is central to lifting algebraic relations from the individual coefficient matrices to symbolic matrices. We next investigate an analogous question for graph-induced factor codes.}
}

\section{{Label-preserving factor codes and right-covering maps}} \label{Sec:rightclosing}

{The preceding sections considered conjugacies and algebraic relations between symbolic matrices. We now turn to graph-induced factor codes, which need not be invertible. Our objective is to characterize label-preserving right-covering maps directly in terms of the coefficient matrices. As before, a common connecting matrix plays a central role, whereas relations established separately for individual labels may fail to extend to the complete labeled presentation.}

{We recall the properties of factor codes used below \cite[Chapters~5 and~8]{lind1995introduction}. A factor code $\phi:X\to Y$ is \emph{finite-to-one} if every point of $Y$ has finitely many preimages, \emph{constant-to-one} if every point of $Y$ has the same finite number of preimages, and \emph{open} if it maps open sets to open sets. Two points $x,x'$ are \emph{left asymptotic} if $x_i=x'_i$ for all $i\le k$, for some $k$, and \emph{right asymptotic} if $x_i=x'_i$ for all $i\ge k$. The code $\phi$ is \emph{right-closing} if $\phi(x)=\phi(x')$ for left asymptotic points $x,x'$ implies $x=x'$, \emph{left-closing} if the same holds for right asymptotic points, and \emph{bi-closing} if it is both. A labeled graph is \emph{right-closing with delay $D$} if any two paths of length $D+1$ that start at the same vertex and carry the same label have the same initial edge, and \emph{right-closing} if this holds for some $D$; this is a weak form of right-resolving, since a right-resolving graph is right-closing with delay $0$. For an essential labeled graph $\mathcal G$, the labeling code $\mathcal L_{\mathcal G}$ is right-closing if and only if $\mathcal G$ is right-closing. A \emph{graph homomorphism} $\Phi:G\to H$ consists of a vertex map $\partial\Phi$ and an edge map $\Phi$ with $s(\Phi(e))=\partial\Phi(s(e))$ and $t(\Phi(e))=\partial\Phi(t(e))$; it induces the $1$-block code $\Phi_\infty:X_G\to X_H$, $(\Phi_\infty(x))_i=\Phi(x_i)$. It is \emph{right-resolving} if it maps the out-edges of each vertex $I$ injectively into the out-edges of $\partial\Phi(I)$, and \emph{right-covering} if it maps them bijectively onto them; the induced code is then also called right-resolving.}
{The following proposition characterizes label-preserving right-covering graph maps given by one amalgamation matrix in terms of the coefficient matrices.}

\begin{prop}\label{r-r.sym}
{Let $A=\sum_{i}a_iA_i$ and $B=\sum_{i}a_iB_i$ be symbolic matrices with underlying graphs $G_A$ and $G_B$, and let $\mathcal L_A:X_{G_A}\to X_A$ and $\mathcal L_B:X_{G_B}\to X_B$ be the labeling maps from the edge shifts onto the sofic shifts they present. Let $S$ be a $\mathcal V(A)\times\mathcal V(B)$ amalgamation matrix, and let $\partial\Phi$ be the vertex map with $S(I,\partial\Phi(I))=1$. The following are equivalent:
\begin{enumerate}
\item $AS=SB$;
\item $A_iS=SB_i$ for every label $a_i$;
\item there is a label-preserving graph homomorphism $\Phi:G_A\to G_B$ with vertex map $\partial\Phi$ that is right-covering, that is, $\Phi$ maps the out-edges of every vertex $I$ bijectively onto the out-edges of $\partial\Phi(I)$.
\end{enumerate}
In this case the $1$-block code $\phi=\Phi_\infty:X_{G_A}\to X_{G_B}$ is a right-resolving factor code with $\mathcal L_B\circ\phi=\mathcal L_A$. Consequently $\phi$ is finite-to-one, $h(X_{G_A})=h(X_{G_B})$, and $X_A=X_B$.}
\end{prop}
\begin{proof}
{(1)$\Leftrightarrow$(2): $AS=\sum_i a_iA_iS$ and $SB=\sum_i a_iSB_i$, and symbolic matrices are equal if and only if their coefficient matrices are equal.
(2)$\Leftrightarrow$(3): $(A_iS)(I,J)=\sum_{K:\,\partial\Phi(K)=J}A_i(I,K)$ is the number of edges labeled $a_i$ from $I$ to vertices over $J$, and $(SB_i)(I,J)=B_i(\partial\Phi(I),J)$ is the number of edges labeled $a_i$ from $\partial\Phi(I)$ to $J$. These numbers agree for all $I$, $J$ and $i$ exactly when there is, for every $I$, a label-preserving bijection from the out-edges of $I$ onto the out-edges of $\partial\Phi(I)$ that is compatible with $\partial\Phi$ on terminal vertices, i.e.\ a label-preserving right-covering $\Phi$ \cite[Section~8.2]{lind1995introduction}.
Given (3), $\phi$ is right-resolving, and $\mathcal L_B\circ\phi=\mathcal L_A$ because $\Phi$ preserves labels. Since $S$ has a $1$ in every column, $\partial\Phi$ is onto; every finite path of $G_B$ then lifts to $G_A$ (forward, because $\Phi$ is right-covering), and $\phi$ is onto: {given $y\in X_{G_B}$, choose for every $j\ge1$ a lift of the central window $y_{[-j,j]}$; since $G_A$ is finite, a diagonal argument gives a subsequence of these lifts that converges at every coordinate, and the limit is a bi-infinite path $x$ of $G_A$ with $\phi(x)=y$.} Finiteness can also be seen directly. A lift of a finite path of $G_B$ is uniquely determined by its initial vertex in $G_A$, since $\Phi$ is a bijection on the out-edges of every vertex; hence every finite path has at most $|\mathcal V(A)|$ lifts. The same bound holds for points of $X_{G_B}$: if a point had more than $|\mathcal V(A)|$ preimages, a finite window would distinguish more than $|\mathcal V(A)|$ of them, and their restrictions to that window would be distinct lifts of one finite path. The same count gives $|\mathcal B_\ell(X_{G_B})|\le|\mathcal B_\ell(X_{G_A})|\le|\mathcal V(A)|\,|\mathcal B_\ell(X_{G_B})|$, so $h(X_{G_A})=h(X_{G_B})$ (see also \cite[Chapter~8]{lind1995introduction}). Finally $X_A=\mathcal L_A(X_{G_A})=\mathcal L_B(\phi(X_{G_A}))=\mathcal L_B(X_{G_B})=X_B$.}
\end{proof}

{As in Theorem~5, the code $\phi$ satisfies $\mathcal L_B\circ\phi=\mathcal L_A$ and $X_A=X_B$, but unlike there, $\phi$ need not be injective: a right-covering map may identify several vertices, and this is the central difference between the two results.

Proposition~\ref{r-r.sym} uses one amalgamation matrix for all labels, and it concerns graph-induced codes between edge shifts, not arbitrary factor codes between the sofic shifts. Without the uniformity assumption, properties of factor maps do not pass between the edge shifts $X_{A_i}$, $X_{B_i}$ of the {coefficient matrices} and the sofic shifts $X$, $Y$ presented by the symbolic matrices. The following example shows this for constant-to-one factor maps, in both directions. It compares factor codes between the coefficient-matrix edge shifts with factor codes between the presented sofic shifts, which is not exactly the setting of the graph-induced maps of Proposition~\ref{r-r.sym}.

\begin{example}\label{C-1}
\begin{enumerate}
\item[(i)] Consider the symbolic matrices of Example~1. For each label $a_i$, the edge shifts $X_{A_i}$ and $X_{B_i}$ consist of a single fixed point and hence admit a one-to-one factor code. Nevertheless, $X_A$ consists of two fixed points, whereas $X_B$ is the full shift on two symbols. Therefore, no factor code from $X_A$ onto $X_B$ exists.
\item[(ii)] Let
\[
A=\begin{bmatrix}a_1+a_2\end{bmatrix},\qquad B=\begin{bmatrix}a_1&a_1+a_2\\a_1+a_2&a_2\end{bmatrix}.
\]
Every state of the graph of $B$ has outgoing edges with both labels, so $A$ and $B$ both present the full shift on $\{a_1,a_2\}$. Hence {$X_A=X_B$}, and the identity is a one-to-one factor map {$\psi:X_A\to X_B$}. However, $X_{A_1}$ is a single fixed point, while $B_1=\left[\begin{smallmatrix}1&1\\1&0\end{smallmatrix}\right]$, so $X_{B_1}$ is infinite (it has positive entropy $\log\frac{1+\sqrt5}{2}$). So there is no factor map from $X_{A_1}$ onto $X_{B_1}$. Note that {$X_A=X_B$ as sofic shifts}, while the underlying edge shifts $X_{G_A}$ and $X_{G_B}$ have adjacency matrices $[2]$ and $\left[\begin{smallmatrix}1&2\\2&1\end{smallmatrix}\right]$ and entropies $\log 2$ and $\log 3$, so they are not conjugate.
\end{enumerate}
\end{example}
The right-closing property does not pass from the {coefficient matrices} to the symbolic matrix either (Example~2).
}

{Example~2 shows that decoding ambiguities can arise through successive edges carrying different labels, even when each coefficient graph is right-closing. Consequently, a coefficientwise test that examines the labels independently cannot characterize the right-closing property of the complete presentation. The right-closing property also plays a central role in the theory of factor codes; for example, by a theorem of Jung \cite[Theorem~1.1]{jung2009open}, for a factor code onto an irreducible sofic shift any two of the properties open, constant-to-one and right (or left) closing imply the third. In the next section we introduce a synchronized product matrix that captures precisely these cross-label interactions.}

\section{Supplement to Section~4: Exact characterization of decoding windows}

\begin{proof}[Proof of Theorem~8]
(1) $\mathcal G$ fails to be right-closing with delay $D$ exactly when there are two paths $e_0e_1\cdots e_D$ and $f_0f_1\cdots f_D$ with the same label, $s(e_0)=s(f_0)=I$ and $e_0\neq f_0$. The pair $(e_0,f_0)$ contributes to $P_A^{\neq}\big((I,I),u'\big)$ with $u'=(t(e_0),t(f_0))$, and the remaining $D$ pairs of edges form a pair of paths of length $D$ with the same label starting at $u'$, i.e.\ row $u'$ of $P_A^D$ is nonzero. Hence a violation exists if and only if $\rho(u')\ge D$ for some such $u'$.

(2) Similarly, $\mathcal G$ fails to be $(m,\alpha)$-definite exactly when there are two label-equal paths of length $m+\alpha+1$ whose $(m+1)$-st edges $e\neq f$ differ. With $u=(s(e),s(f))$ and $u'=(t(e),t(f))$ this means $P^{\neq}_A(u,u')>0$, column $u$ of $P_A^m$ is nonzero and row $u'$ of $P_A^\alpha$ is nonzero, i.e.\ $\lambda(u)\ge m$ and $\rho(u')\ge\alpha$.

(3) {By (2), $\mathcal G$ is $(m,\alpha)$-definite if and only if $m>\lambda(u)$ for every pair with $P^{\neq}_A(u,u')>0$ and $\rho(u')\ge\alpha$, that is, $m\ge m_{\min}(\alpha)$; the set of such pairs shrinks as $\alpha$ grows, so $m_{\min}$ is nonincreasing, and it can only change at the values $\alpha=\rho(u')+1$. Regard $P_A$ as the adjacency matrix of a directed graph $\Pi$ on $N^2$ vertices. Then $\rho(u)$ is the supremum of the lengths of directed walks in $\Pi$ starting at $u$ (walks may repeat vertices), and $\rho(u)=\infty$ if and only if $u$ can reach a cycle of $\Pi$. Computing the strongly connected components of $\Pi$ and processing them in reverse topological order gives all values of $\rho$ in time $O(N^2+\mathrm{nnz}(P_A))$ (the term $N^2$ accounts for vertices of $\Pi$ without edges); $\lambda$ is obtained in the same way from the transpose of $P_A$. The pairs with $P^{\neq}_A(u,u')>0$ are at most $\mathrm{nnz}(P_A)$; grouping them by the value $\rho(u')\in\{0,\ldots,N^2-1,\infty\}$ (bucket sort) and taking suffix maxima of $\lambda(u)$ gives $m_{\min}(\alpha)$ for all $\alpha$ at once. Finally, every nonzero entry of $P_A$ arises from a pair of nonzero entries of one {coefficient matrix} $A_a$, which gives the cost of constructing $P_A$; $P_A^{\neq}$ is obtained by subtracting the diagonal terms $\Delta(A_a)$, and $\operatorname{supp}(P_A^{\neq})\subseteq\operatorname{supp}(P_A)$.}

In the computation, $m_{\min}$ is stored as its values for $0\le\alpha\le\alpha^*$, where $\alpha^*=1+\max\big(\{-1\}\cup\{\rho(u'):\rho(u')<\infty\}\big)$, since $m_{\min}(\alpha)=m_{\min}(\alpha^*)$ for all $\alpha\ge\alpha^*$; in particular $\alpha^*=0$ when no value of $\rho$ is finite. The matrices $P_A$ and $P_A^{\neq}$ are built by a sparse accumulation of the products of nonzero entries.
\end{proof}

{The ambiguity matrix is needed: $P_A$ alone does not determine it. For the one-vertex symbolic matrices $A=[2a]$ and $B=[a+b+c+d]$ we have $P_A=P_B=[4]$, but $P_A^{\neq}=[2]$ and $P_B^{\neq}=[0]$; the first graph has two indistinguishable loops and the second is right-resolving, so $D_{\min}(A)=\infty$ and $D_{\min}(B)=0$. For the graph of Example~2, $P^{\neq}_A\big((s,s),(u,v)\big)=1$ and the vertex $(u,v)$ carries a loop labeled $b$ in the label-pair graph, so $\rho\big((u,v)\big)=\infty$ and part~(1) gives $D_{\min}=\infty$, in agreement with the example.}

\begin{proof}[Proof of Proposition~9]
{As in Theorem~8(2): the tag is not determined exactly when there are two label-equal paths of length $m+\alpha+1$ whose $(m+1)$-st edges $e,f$ have different tags. The pair $(e,f)$ is counted by $P^\tau_A(u,u')$ with $u=(s(e),s(f))$, $u'=(t(e),t(f))$, and the parts of the two paths before and after it are arbitrary label-equal pairs of paths, counted by $P_A^m$ and $P_A^\alpha$.}
\end{proof}

{Since $\tau(e)\neq\tau(f)$ implies $e\neq f$, $P_A^\tau\le P_A^{\neq}$ entrywise, so the tag window is never longer than the edge window, and it can be shorter. Edge recovery is sufficient but not necessary for input-tag recovery: distinct edges may carry the same input tag, and then an ambiguity at the edge level need not produce an ambiguity in the decoded information. This is why the tags are assigned, and optimized, after the encoder graph has been constructed (Section~5.5). It depends on $\tau$: the output matrix $A$ alone does not determine it. This is the window of a sliding-block decoder in the usual sense \cite{marcus1998constrained}. Certifying a given tag assignment is therefore easy; finding a tag assignment with a prescribed window is a different, combinatorial problem (see \cite{ashley1996complexity} for complexity results on sliding-block decodability), and in Section~5.5 we use a randomized search for it. Computing $P^\tau_A$ requires the tagged coefficient matrices $A_{a,t}$. {With sparse accumulation, $P_A^\tau=P_A-\sum_{a,t}A_{a,t}\otimes A_{a,t}$ is built with
\[
O\Big(N^2+\sum_a\mathrm{nnz}(A_a)^2+\sum_{a,t}\mathrm{nnz}(A_{a,t})^2\Big)
\]
operations in general; the last term can dominate when parallel edges with the same label carry different tags. A lossless graph, in particular an encoder with finite right-closing delay, has no two distinct edges with the same label and the same endpoints. Then, for each label $a$, the supports of the matrices $A_{a,t}$ are disjoint, $\sum_t\mathrm{nnz}(A_{a,t})^2\le\mathrm{nnz}(A_a)^2$, and the cost reduces to $O(N^2+\sum_a\mathrm{nnz}(A_a)^2)$, as for $P_A$.} Since $P^\tau_A\le P_A$, the complexity bound of Theorem~8(3) then applies.}

The number of nonzero entries of $P_A$ is at most $\sum_a \mathrm{nnz}(A_a)^2$. For an encoder graph with $N$ states, $2^p$ edges per state and at most $c$ out-edges with the same label at any state, it is at most $c\,2^pN^2$. In Section~6 the test is applied to encoders with a few thousand edges.

\begin{proof}[Proof of Proposition~10]
Let $\pi$ be the map from $\mathcal H$ to $\mathcal G$ that sends each split vertex $I^k$ to $I$ and each edge to the edge it was copied from; $\pi$ preserves labels. Suppose two label-equal paths of length $D+2$ in $\mathcal H$ start at the same vertex and have different first edges $e\neq f$. If $\pi(e)\neq\pi(f)$, then their images are two label-equal paths of length $D+2$ in $\mathcal G$ from the same vertex with different first edges, contradicting delay $D$. If $\pi(e)=\pi(f)$, then $e$ and $f$ are two copies of the same edge of $\mathcal G$ ending at two different copies $J^1\neq J^2$ of a vertex $J$. The out-edges of $J^1$ and $J^2$ are copies of two disjoint sets of out-edges of $J$, so the second edges of the two paths project to two \emph{different} edges of $\mathcal G$ starting at $J$, followed by label-equal paths of length $D$. This again contradicts delay $D$.
\end{proof}

\begin{proof}[Proof of Proposition~11]
{By the mixed-product property, $(S\otimes S)(R_a\otimes R_a)=SR_a\otimes SR_a=A_a\otimes A_a$ and $(R_a\otimes R_a)(S\otimes S)=B_a\otimes B_a$; summing over $a$ gives the two identities. If $S(v,w)=1$ exactly when $\pi(w)=v$, then $(S\otimes S)\big((v,v'),(w,w')\big)=1$ exactly when $(\pi(w),\pi(w'))=(v,v')$, so every column of $S\otimes S$ has exactly one $1$ and every row has at least one: $S\otimes S$ is a division matrix, and the identities define an elementary row-splitting factorization, possibly with empty partition classes. The conjugacy of the associated edge shifts follows from Theorem~5, applied to $P_A$ and $P_B$ regarded as symbolic matrices with a single label; its proof allows empty classes. The equality of the nonzero spectra, including algebraic multiplicities, follows from the standard fact that rectangular products $UV$ and $VU$ have the same nonzero eigenvalues, counted with algebraic multiplicity. Finally $\operatorname{tr}(P_A^\ell)=\sum_{|w|=\ell}\operatorname{tr}(A_w\otimes A_w)=\sum_{|w|=\ell}\operatorname{tr}(A_w)^2$.}
\end{proof}

{Empty classes do occur, even when every class of the splitting of $A$ is nonempty. Split the single vertex of $A=[a+b]$ according to the label, $R_a=\left[\begin{smallmatrix}1\\0\end{smallmatrix}\right]$, $R_b=\left[\begin{smallmatrix}0\\1\end{smallmatrix}\right]$. Then $Q=R_a\otimes R_a+R_b\otimes R_b=(1,0,0,1)^{\top}$, so the product vertices $(1,2)$ and $(2,1)$ have no out-edges. Such vertices lie on no bi-infinite path; after they are removed, the construction is an ordinary out-splitting of the essential parts of the label-pair graphs, and the splitting code is the usual conjugacy of their edge shifts.}

{Proposition~11 connects the two halves of the paper: during the encoder construction of Section~5, the label-pair matrix is transformed by splittings of its own, so that in principle it could be updated incrementally rather than rebuilt after each round. Our implementation rebuilds it, and the experiments below make no claim about incremental updates. The matrix $P^{\neq}$ is not preserved, in accordance with Proposition~10: the delay can grow by one.}

\section{Supplement to Section~5: Construction and certification of constrained encoders}

\subsection{Simultaneous state-splitting construction}

\begin{proof}[Proof of Theorem~12]
The division matrix $S$ is the $\mathcal V\times\mathcal W$ matrix of the splitting of $I$, and $R_w(I^k,J)$ is the number of edges of $\mathcal E^k$ with label $w$ ending at $J$ (for $J\neq I$ the rows of $R_w$ are those of $A_w$). This $S$ does not depend on $w$, and Proposition~3 gives $A_w=SR_w$ and $B_w=R_wS$. {Next, $Sx'=x$, since $(Sx')(I)=x^1+x^2=x_I$ and $(Sx')(J)=x_J$ for $J\neq I$. Hence
\[
\Big(\sum_wB_w\Big)x'=\sum_wR_wSx'=\sum_wR_wx\ \ge\ nx',
\]
where the inequality holds row by row: for the row $I^k$, $\big(\sum_wR_wx\big)(I^k)=\sum_{e\in\mathcal E^k}x_{t(e)}\ge nx^k$ by $x$-consistency, and for every other row $J$ the rows of $R_w$ are those of $A_w$, so the entry equals $\big(\sum_wA_wx\big)(J)\ge nx_J$.} Items (1) and (2) follow from the cited results, and (3) holds because $\big(\sum_wB_w\big)x'\ge nx'$ with $x'\in\{0,1\}^{\mathcal W}$ says that every state of weight $1$ has at least $n$ out-edges to states of weight $1$. {The pruned graph is a subgraph of a graph that is right-closing by (2), so it is right-closing and hence lossless, and by (1) its labels are words of the constrained system.}
\end{proof}

If $H$ is an irreducible labeled graph, $x$ is a strictly positive $(A_H,n)$-approximate eigenvector, and the all-ones vector is \emph{not} an $(A_H,n)$-approximate eigenvector, then a non-trivial $x$-consistent splitting exists \cite[Proposition~5.7]{marcus2001introduction}. The last hypothesis cannot be dropped: for one state with two loops, $A=[2]$, $n=2$ and $x=[3]$, every partition of the two loops into two nonempty classes gives classes of weight $3$, while a class of weight $x^k=2$ would need weight at least $4$. A consistent splitting also need not exist at a state of largest weight. For
\[
M=\begin{bmatrix}0&2&0\\1&0&3\\1&0&0\end{bmatrix},\qquad x=\begin{bmatrix}3\\3\\1\end{bmatrix},\qquad n=2,
\]
we have $Mx=(6,6,3)^{\top}\ge 2x$, the graph is irreducible and the all-ones vector is not an approximate eigenvector. The first state has weight $3$ and two out-edges, each of weight $3$; a nontrivial splitting must divide its weight as $1+2$, and the class of weight $2$ needs out-weight at least $4$, so no consistent splitting of this state exists. The second state, also of weight $3$, can be split: its two edges to the third state have total weight $2=n\cdot 1$, and the remaining two edges have weight $4=n\cdot 2$.

\label{esm:impl}\emph{Implementation.} Franaszek's iteration $x\mapsto\min\big(x,\lfloor Mx/n\rfloor\big)$, with $M=\sum_wA_w$, is componentwise nonincreasing; started at $L\mathbf 1$ it returns the largest approximate eigenvector with entries at most $L$, or $0$ if there is none \cite{franaszek1982construction}. We start with $L=1$ and double $L$ until a nonzero vector is obtained. If $L=1$ succeeds, $x\in\{0,1\}^{\mathcal V}$ and no splitting is necessary. States of weight $0$ are deleted. In each round the implementation examines the states $I$ with $x_I>1$ in order of decreasing weight (for the random splittings of Section~5.5, in random order, and with the out-edges of each state shuffled, which can change the class selected among those of minimal weight). For each such state it computes a nonempty set $\mathcal E^1$ of out-edges of minimal total weight $W_1=\sum_{e\in\mathcal E^1}x_{t(e)}\equiv 0\pmod n$, a subset-sum problem modulo $n$ solved by dynamic programming in $O(|\mathcal E_I|\,n)$ operations. The state is accepted if $0<W_1<nx_I$. Then $x^1=W_1/n$ and $x^2=x_I-x^1$ are positive integers, and with $W=\sum_{e\in\mathcal E_I}x_{t(e)}\ge nx_I$ and $W_2=W-W_1$ both consistency inequalities hold: $W_1=nx^1$ and $W_2\ge nx_I-nx^1=nx^2$. Otherwise the next state is examined. Since only partitions with $W_1\equiv0\pmod n$ are considered, this search is not guaranteed to find a consistent splitting; if no state is accepted, the baseline construction stops with an error, which did not occur in our experiments, and a trial of the randomized search of Section~5.5 is discarded. Splitting continues until all weights are at most $1$, as in Theorem~12(3), even if every state already has at least $n$ out-edges. After pruning, states with identical symbolic rows are merged. This is a simultaneous in-amalgamation, which again uses one amalgamation matrix for all labels. Theorem~8 is then used to certify the decoding delay and the decoding window of the final encoder.

\subsection{Exact encoder certification}

\begin{proof}[Proof of Proposition~13]
{After following a path of $\mathcal E$ from $s$ with label $w_1\cdots w_k$, the second component is $\mathcal V_0\cdot(w_1\cdots w_k)$, which is empty if and only if $w_1\cdots w_k$ is not a word of $X$. Since $X$ is closed, it contains every bi-infinite sequence all of whose finite subwords are words of $X$.}
\end{proof}

{Right-resolvingness of $\mathcal G_0$ is not needed for the proof, only convenient for the computation. Without essentiality, the test still certifies that every bi-infinite output sequence lies in $X$: if all finite subwords of a bi-infinite sequence are labels of paths of the finite graph $\mathcal G_0$, then by compactness the sequence is the label of a bi-infinite path. In the worst case $\Gamma$ has $|\mathcal V(\mathcal E)|\,2^{|\mathcal V_0|}$ vertices, so the test can take exponential time.}

\emph{Right-closing implies losslessness.} Let $\mathcal E$ be right-closing with delay $D$. If two distinct paths with the same initial and terminal states carry the same label word, extend both by a common path of length $D$ from their terminal state; at the first position at which the two paths differ, their remaining parts are label-equal paths of length at least $D+1$ from a common vertex with different first edges, contradicting the right-closing property with delay $D$. Hence property (iii) of an encoder (Section~5.1) follows from a finite right-closing delay, which is certified with Theorem~8.

\subsection{A worked example}\label{sec:example}
Let $X$ be the golden mean shift (binary sequences with no two consecutive $1$'s, i.e.\ the $(1,\infty)$-RLL constraint), presented by the graph with states $0,1$ (the last symbol) and $\mathrm{cap}(X)=\log_2\frac{1+\sqrt5}{2}\approx 0.6942$. We construct a rate $2\!:\!3$ encoder. The graph $\mathcal G^3$ has five labels, and its symbolic matrix is
\begin{gather*}
A^{(3)}=000\begin{bmatrix}1&0\\1&0\end{bmatrix}+001\begin{bmatrix}0&1\\0&1\end{bmatrix}+010\begin{bmatrix}1&0\\1&0\end{bmatrix}+100\begin{bmatrix}1&0\\0&0\end{bmatrix}+101\begin{bmatrix}0&1\\0&0\end{bmatrix},\\
\sum_wA_w=\begin{bmatrix}3&2\\2&1\end{bmatrix}.
\end{gather*}
Franaszek's algorithm gives $x=(2,1)^T$, since $\sum_wA_w\,x=(8,5)^T\ge 4x$. One $x$-consistent splitting suffices: state $0$ is split into $0$ and a new state $2$, with $\mathcal E^1=\{000\to0,\ 010\to0\}$ (weight $4$) and $\mathcal E^2=\{001\to1,\ 100\to0,\ 101\to1\}$ (weight $4$). The division matrix, common to all five labels, is
\[
S=\begin{bmatrix}1&0&1\\0&1&0\end{bmatrix},
\]
and the split matrix is
\[
\adjustbox{max width=\linewidth}{$\displaystyle
B=000\begin{bmatrix}1&0&1\\1&0&1\\0&0&0\end{bmatrix}+001\begin{bmatrix}0&0&0\\0&1&0\\0&1&0\end{bmatrix}+010\begin{bmatrix}1&0&1\\1&0&1\\0&0&0\end{bmatrix}+100\begin{bmatrix}0&0&0\\0&0&0\\1&0&1\end{bmatrix}+101\begin{bmatrix}0&0&0\\0&0&0\\0&1&0\end{bmatrix},
$}
\]
with $x'=(1,1,1)^T$ (see Figure~\ref{fig:golden}). One checks directly that $A_w=SR_w$ and $B_w=R_wS$ for each of the five labels.
\begin{figure}[ht]
\centering
\begin{subfigure}{.42\textwidth}
\centering
\begin{adjustbox}{max width=\linewidth}
\begin{tikzpicture}[>=Stealth, font=\footnotesize]
  \node[smstate] (0) at (0,0) {$0$};
  \node[smstate] (1) at (3.2,0) {$1$};
  \draw[smedge] (0) to[out=130,in=50,looseness=7] node[smlabel,above] {$000,010,100$} (0);
  \draw[smedge] (0) to[bend left=22] node[smlabel,above] {$001,101$} (1);
  \draw[smedge] (1) to[bend left=22] node[smlabel,below] {$000,010$} (0);
  \draw[smedge] (1) to[out=-50,in=-130,looseness=7] node[smlabel,below] {$001$} (1);
  \node[font=\scriptsize, black!70] at (0,-0.75) {$x_0=2$};
  \node[font=\scriptsize, black!70] at (3.2,0.75) {$x_1=1$};
\end{tikzpicture}
\end{adjustbox}
\caption{$\mathcal G^3$ and the approximate eigenvector $x=(2,1)^T$.}
\end{subfigure}\hfill
\begin{subfigure}{.55\textwidth}
\centering
\begin{adjustbox}{max width=\linewidth}
\begin{tikzpicture}[>=Stealth, font=\footnotesize]
  \node[smstate, draw=splitA, fill=splitA!10] (0) at (0,1.5) {$0$};
  \node[smstate, draw=splitB, fill=splitB!10] (2) at (0,-1.5) {$2$};
  \node[smstate] (1) at (4,0) {$1$};
  \draw[smA] (0) to[out=130,in=50,looseness=7] node[smlabel,above] {$000,010$} (0);
  \draw[smA] (0) to[bend left=14] node[smlabel,right] {$000,010$} (2);
  \draw[smB] (2) to[bend left=14] node[smlabel,left] {$100$} (0);
  \draw[smB] (2) to[out=-130,in=-50,looseness=7] node[smlabel,below] {$100$} (2);
  \draw[smB] (2) to[bend left=12] node[smlabel,above, pos=.45] {$001,101$} (1);
  \draw[smedge] (1) to[bend right=18] node[smlabel,above right] {$000,010$} (0);
  \draw[smedge] (1) to[bend left=22] node[smlabel,below right, pos=.45] {$000,010$} (2);
  \draw[smedge] (1) to[out=30,in=-30,looseness=7] node[smlabel,right] {$001$} (1);
\end{tikzpicture}
\end{adjustbox}
\caption{After one simultaneous splitting with $S=\left[\begin{smallmatrix}1&0&1\\0&1&0\end{smallmatrix}\right]$.}
\end{subfigure}
\caption{{The worked example: state $0$ of $\mathcal G^3$ is split into $0$ (out-edges $\mathcal E^1$, blue) and $2$ (out-edges $\mathcal E^2$, gold). Edges that entered $0$ are copied to both $0$ and $2$. Every state now has at least four out-edges; deleting the edge $010$ from $1$ to $2$ gives the encoder of Table~\ref{tab:golden}.}}
\label{fig:golden}
\end{figure}
 After splitting, every state has at least four out-edges. State $1$ has five; removing one of them gives the constant-outdegree three-state encoder of Table~\ref{tab:golden}. Theorem~8 shows that it is right-closing with delay $1$ and $(1,1)$-definite, so the input tag at time $t$ is decoded from the three output blocks $w_{t-1}w_tw_{t+1}$. {In Theorem~8(3), $m_{\min}(0)=\infty$ and $m_{\min}(\alpha)=1$ for $\alpha\ge1$, both for the edges and for the tags. Hence no window $(m,0)$ or $(0,\alpha)$ works, $(1,1)$ is the only Pareto-minimal window, and three blocks is the shortest decoding window of this encoder.} {This example illustrates the complete construction: a common division matrix implements the state splitting across all output labels, while the label-pair matrix provides an exact certificate of the resulting decoding delay and window.}

\begin{table}[ht]
\centering
\small
\setlength{\tabcolsep}{3.5pt}\begin{adjustbox}{max width=\textwidth}
\begin{tabular}{c|cccc}
state & tag $00$ & tag $01$ & tag $10$ & tag $11$\\\hline
$0$ & $000/0$ & $000/2$ & $010/0$ & $010/2$\\
$1$ & $000/0$ & $000/2$ & $001/1$ & $010/0$\\
$2$ & $001/1$ & $100/0$ & $100/2$ & $101/1$
\end{tabular}
\end{adjustbox}
\caption{Rate $2\!:\!3$ encoder for the golden mean shift obtained by one simultaneous splitting. An entry $w/J$ means: output the block $w$ and move to state $J$.}
\label{tab:golden}
\end{table}

\subsection{Lower bounds on encoder complexity}

\begin{proof}[Proof of Proposition~14]
The labels of a one-state encoder are $2^p$ distinct blocks, and by property (ii) every concatenation of them, in particular $uu$, $uv$ and $vu$, is a word of $X$. Conversely, if every forbidden word has length at most $q+1$, a concatenation of blocks lies in $X$ as soon as every window of length $q+1$ does, and such a window lies within two consecutive blocks; distinct labels make the encoder lossless.
\end{proof}

{The converse applies to all DNA constraints and block lengths considered in our experiments (Section~6.1): the maximum forbidden-word length is $\ell+1$ for the homopolymer constraint and $\max\{\ell+1,4\}$ for the combined constraint, which is at most $q+1$ in each case.} We compute $\omega(K)$ exactly. {Let $C(u,v)=1$ if $uv$ is a word of $X$ and $C(u,v)=0$ otherwise, so that $C(u,u)=1$ for the vertices of $K$, and group two vertices $u,u'$ of $K$ when they have the same row and the same column in $C$. Within a group, $C(u,u')=C(u,u)=1$ (equal columns) and $C(u',u)=C(u,u)=1$ (equal rows), so the members of a group are pairwise adjacent in $K$ and have the same neighbours outside the group; in particular they have the same closed neighbourhood. Hence a clique that contains one member of a group remains a clique when all members of the group are added, some maximum clique is a union of groups, and $\omega(K)$ is the maximum weight of a clique in the quotient graph whose vertices are the groups, each weighted by its size. This maximum-weight clique is computed exactly with \texttt{networkx}, and} every block code found this way is certified again with Proposition~13. {A block code of this kind is a codebook of freely concatenable words. Such codebooks are constructed by L\"ochel et al.\ \cite{lochel2022fractal}, who offer an option to generate codebooks whose words can be concatenated without creating forbidden motifs or homopolymers, obtained by removing words that could create them across a boundary. The difference here is that we compute the largest such codebook exactly and use its size as a lower bound for all finite-state encoders, not only block codes.}

\emph{Computation of the Marcus--Roth bound.} The minimum in Proposition~15 is the least integer $L$ for which Franaszek's iteration started at $L\mathbf 1$, which returns the largest approximate eigenvector with entries at most $L$, does not reach $0$.

\subsection{Sliding-block decoding}\label{sec:decoder}
{The certificates of Theorem~8 concern the existence of a decoder, not its cost. Our decoder uses no lookup table; it stores only the encoder graph, with $|\mathcal E|=N\cdot2^p$ edges. Given the received blocks $w_{t-m},\ldots,w_{t+\alpha}$, let $F_t$ be the set of states reached by paths labeled $w_{t-m}\cdots w_{t-1}$ from any state, and $B_t$ the set of states from which a path labeled $w_{t+1}\cdots w_{t+\alpha}$ starts. Put
\[
\mathcal C_t=\{e:\ s(e)\in F_t,\ t(e)\in B_t,\ \ell(e)=w_t\},\qquad \mathcal T_t=\{\tau(e):\ e\in\mathcal C_t\},
\]
and decode
\[
\widehat\tau_t=\begin{cases}\tau,&\mathcal T_t=\{\tau\},\\ \text{erasure},&\text{otherwise}.\end{cases}
\]
The decoder needs a unique tag, not a unique edge: several candidate edges may carry the same tag. Every $e\in\mathcal C_t$ is the $(m+1)$-st edge of a path labeled $w_{t-m}\cdots w_{t+\alpha}$, so if $\mathcal E$ is $(m,\alpha)$-definite for the tags (Proposition~9), every received window that is the label of a path determines a unique tag, $|\mathcal T_t|=1$. In the absence of channel errors within the window, this is the transmitted tag. A corrupted window may still be the label of a path and then determine an incorrect tag; otherwise it produces an erasure. A straightforward implementation takes $O\big((m+\alpha+1)|\mathcal E|\big)$ operations per block, since each step of the set propagation scans at most all edges; indexing the edges by state and label makes it faster in practice. A lookup table indexed by windows would be much larger: for the $8$-state encoder at rate $7\!:\!4$ with a three-block window there are up to $8\cdot128^3\approx1.7\cdot10^{7}$ path labels of that length, and the number grows exponentially with the window length.}

\subsection{Implementation of the encoder optimization}\label{sec:optimpl}
This section gives the details of the four stages of Section~5.5.

\emph{Minimal presentation.} Moore minimization preserves the presented constrained system and its capacity, but it is in general not a label-preserving conjugacy of edge shifts, and hence not a simultaneous amalgamation: for $A_a=I$ and $A_b=\left[\begin{smallmatrix}0&1\\1&0\end{smallmatrix}\right]$ both states have the same follower set, the two-state graph has two paths for every label sequence, and the merged graph has one. The construction starts from the minimized presentation.

\emph{Small approximate eigenvector.} Let $K$ be the largest entry of the vector returned by Franaszek's algorithm. When $(K+1)^{|\mathcal V|}\le 4\cdot10^5$ we compute the minimum of the sum of the entries exactly among the approximate eigenvectors with entries at most $K$ (a minimum within this box, not necessarily a global one); otherwise we use greedy descent, starting Franaszek's iteration $x\mapsto\min\big(x,\lfloor (\sum_wA_w)x/n\rfloor\big)$ from $x-e_I$, which gives no optimality guarantee.

\emph{Preliminary merging.} In matrix terms, column $u'$ of every $A_w$ is added to column $u$, and row and column $u'$ are removed. The constrained system can only shrink, and $x$ remains an approximate eigenvector.

\emph{Splittings.} The $x$-consistent splittings are alternately deterministic, as in the baseline construction (even trials), and random (odd trials). In a random splitting the states of weight greater than $1$ are examined in random order and the out-edges of each state are shuffled before the subset-sum computation of Section~\ref{esm:impl}. The splitting class is always a class of minimal total weight divisible by $n$; the shuffling only changes which of several such classes is selected. Thus the randomization explores the order of the splittings and the ties between classes, not all $x$-consistent partitions.

\emph{Tag assignment.} The search over tag assignments is applied to the five candidates with the fewest states and the five with the shortest windows; the other candidates keep their initial tags.

\section{Supplement to Section~6: Numerical results}

\subsection{Baseline encoders}\label{sec:baseline}
Table~\ref{tab:results} reports encoders built automatically by the construction of Section~5.2 for three standard RLL constraints and for the DNA constraints. {Every encoder is certified as described in Section~5.3. As an independent software test, we also encoded $3{,}000$ random input tags per encoder, checked the output against the constraint graph, and checked that the sliding-block decoder recovers every tag;} we injected $300$ random single-base (or single-bit) substitutions and recorded the largest number of wrongly decoded blocks{. The first $m$ and the last $\alpha$ blocks of a stream, whose windows extend beyond it, are not decoded; substitutions are injected only into blocks $t_0$ with $m+\alpha\le t_0<3{,}000-m-\alpha-1$, so that every window containing $t_0$ lies inside the stream, and the decoded blocks $t_0-\alpha-1,\ldots,t_0+m+1$ are compared with the input}{; a block counts as wrongly decoded if the decoder outputs an incorrect tag or an erasure}. In every case the observed error propagation is at most $m+\alpha+1$, as predicted.

\begin{table}[ht]
\centering
\small
\setlength{\tabcolsep}{3.5pt}\begin{adjustbox}{max width=\textwidth}
\begin{tabular}{lrcccrrrcccr}
constraint & $|\mathcal V|$ & cap & rate & eff.\,(\%) & $\max x$ & rounds & states & $D$ & $(m,\alpha)$ & verified & err.\\\hline
RLL $(1,3)$ & 4 & 0.5515 & $1/2$ & 90.7 & 1 & 0 & 2 & 0 & $(1,0)$ & yes & 2 \\
RLL $(2,7)$ & 8 & 0.5174 & $1/2$ & 96.6 & 4 & 14 & 12 & 3 & $(3,3)$ & yes & 7 \\
RLL $(1,7)$ & 8 & 0.6793 & $2/3$ & 98.1 & 3 & 10 & 11 & 2 & $(3,2)$ & yes & 6 \\
DNA, $r\le 1$ & 4 & 1.5850 & $3/2$ & 94.6 & 1 & 0 & 4 & 0 & $(1,0)$ & yes & 2 \\
DNA, $r\le 2$ & 8 & 1.9227 & $9/5$ & 93.6 & 1 & 0 & 6 & 0 & $(1,0)$ & yes & 2 \\
DNA, $r\le 3$ & 12 & 1.9824 & $9/5$ & 90.8 & 1 & 0 & 8 & 0 & $(1,0)$ & yes & 2 \\
DNA, $r\le 2$, GC & 60 & 1.8414 & $5/3$ & 90.5 & 1 & 0 & 9 & 0 & $(1,0)$ & yes & 2 \\
DNA, $r\le 2$, GC & 60 & 1.8414 & $7/4$ & 95.0 & 2 & 40 & 15 & 1 & $(1,1)$ & yes & 3 \\
DNA, $r\le 3$, GC & 64 & 1.8791 & $7/4$ & 93.1 & 1 & 0 & 4 & 0 & $(1,0)$ & yes & 2 \\
\end{tabular}
\end{adjustbox}
\caption{Encoders built by simultaneous state splitting. $|\mathcal V|$: states of the constraint graph; cap: capacity in bits per symbol; eff.: rate divided by capacity; $\max x$: largest entry of the approximate eigenvector; rounds: number of simultaneous splittings; states: states of the final encoder after merging; $D$: right-closing delay and $(m,\alpha)$: {shortest} decoding window, both computed with Theorem~8{; for every encoder of this table the shortest window for the input tags (Proposition~9) is the same}; verified: {exact constraint certificate (Proposition~13) and correct decoding in simulation}; err.: largest number of wrongly decoded blocks (incorrect tags or erasures) caused by one substitution.}
\label{tab:results}
\end{table}

Two observations stand out. First, for the pure homopolymer constraints the approximate eigenvector is the all-ones vector at the rates shown: the power graph $\mathcal G^q$ already has at least $2^p$ out-edges at every state, so no splitting is needed, and merging states alone gives encoders with window $(1,0)$, i.e.\ each block is decoded from itself and its predecessor. Second, combining the homopolymer and GC constraints at a rate close to capacity ($7\!:\!4$, $95\%$ of capacity for $\ell=2$) requires $40$ rounds of simultaneous splitting. The resulting $15$-state encoder is still right-closing with delay $1$ and $(1,1)$-definite, so one substitution corrupts at most three decoded $7$-bit blocks. This is the regime in which the splitting machinery, and the certification by the label-pair matrix, is needed.

The baseline encoders above are not optimized for size; published hand-designed RLL codes are smaller \cite{immink2004codes,marcus1998constrained}. We address this next.

\emph{Presentations used by the optimized search.} In the order of Table~1, the minimized presentations of $\mathcal G^q$ have $4, 8, 8, 4, 8, 12, 12, 12, 6$ and $2$ states, and the approximate eigenvectors used by the search have sums of entries $3, 21, 17, 4, 4, 3, 6, 14, 3$ and $3$.

\emph{Edge and tag windows.} For the baseline encoders the shortest windows for edges and for tags coincide. For the optimized RLL encoders the shortest edge windows are $(1,0)$ for $(1,3)$, $(1,2)$ for $(1,7)$, and $(1,4)$ and $(1,3)$ for $(2,7)$, one block of memory more than the tag windows of Table~1; part of the shortening of the windows therefore comes from decoding tags instead of edges. For the optimized DNA encoders and the golden mean shift the two windows coincide.

\subsection{Computational performance and robustness}\label{sec:perf}
{\emph{Decoding time.} We measured the decoder on all $30$ exported encoders (the baseline, fewest-state and shortest-window encoder for each of the ten constraint and rate pairs), on an Intel Core Ultra 9 185H with 32\,GB of RAM under Windows~11 and Python~3.14.5, in a single process. For each encoder $3{,}000$ random tags are encoded and the blocks $t$ with $m\le t<3{,}000-\alpha$ are decoded; the reported time is the mean wall-clock time per decoded block, excluding the construction of the edge index and the encoding, and the median over five repetitions. The first $m$ and the last $\alpha$ blocks are not decoded, as in Table~\ref{tab:results}. In two runs of the command it ranged from $0.7$ to $6.9$ microseconds per block over all encoders, with the largest value for the $12$-state baseline $(2,7)$ encoder with a seven-block window, and it was at most $3.5$ microseconds for the encoders of Table~1. No single repetition exceeded $7.5$ microseconds. Every encoder was certified again in this run, including the block length, the out-degree and the tags, and the largest number of wrongly decoded blocks after one substitution never exceeded $m+\alpha+1$.}

{\emph{Robustness and ablation.} Tables~\ref{tab:seeds} and~\ref{tab:ablation} run the randomized search alone, without the baseline encoder and without the block-code test, with the ten seeds $0,\ldots,9$; Table~\ref{tab:ablation} also switches off one step of the search at a time. All ten tested seeds produced the same fewest number of states and the same shortest decoding window for each constraint, and for the full search every seed reached the whole Pareto frontier of Table~\ref{tab:ablation}. For the $(1,7)$ and $(2,7)$ constraints these are the values of Table~2. The ablation shows that each step matters for some constraint. Without preliminary merging the $(1,7)$ search finds $6$ states and a four-block window instead of $4$ states and three blocks. Within the tested configurations, the two kinds of splitting are complementary: with deterministic splittings only, the $(2,7)$ search finds $7$ instead of $5$ states, and with random splittings only, the search for DNA, $r\le2$, GC at rate $7\!:\!4$ finds the $8$-state encoder only with a five-block window; alternating them gives the best result in both cases. Without merging through pruning, the homopolymer searches at rate $9\!:\!5$ find $4$ and $3$ instead of $2$ states, and without the tag search the windows for $(1,3)$ and $(1,7)$ are one block longer. Only two ablated variants depend on the seed: for $(2,7)$, $4$ seeds without preliminary merging and $8$ seeds without merging through pruning reach the frontier of the full search. These conclusions are limited to the constraints and parameters tested. The main tables are produced in about one minute on the machine described above; one run of the search takes at most $40$ seconds (Table~\ref{tab:seeds}).}

\begin{table}[ht]
\centering
\small
\setlength{\tabcolsep}{3.5pt}\begin{adjustbox}{max width=\textwidth}
\begin{tabular}{lcrcccc r}
constraint & rate & trials & states & seeds & window & seeds & time (s)\\\hline
RLL $(1,3)$ & $1/2$ & 2000 & 2/2/2 & 10/10 & 1--1 & 10/10 & 0.4 \\
RLL $(2,7)$ & $1/2$ & 2000 & 5/5/5 & 10/10 & 4--4 & 10/10 & 8.1 \\
RLL $(1,7)$ & $2/3$ & 2000 & 4/4/4 & 10/10 & 3--3 & 10/10 & 4.9 \\
DNA, $r\le 1$ & $3/2$ & 2000 & 4/4/4 & 10/10 & 2--2 & 10/10 & 1.7 \\
DNA, $r\le 2$ & $9/5$ & 2000 & 2/2/2 & 10/10 & 2--2 & 10/10 & 37.5 \\
DNA, $r\le 3$ & $9/5$ & 2000 & 2/2/2 & 10/10 & 2--2 & 10/10 & 34.6 \\
DNA, $r\le 2$, GC & $5/3$ & 100 & 2/2/2 & 10/10 & 2--2 & 10/10 & 0.2 \\
DNA, $r\le 2$, GC & $7/4$ & 100 & 8/8/8 & 10/10 & 3--3 & 10/10 & 6.3 \\
DNA, $r\le 3$, GC & $7/4$ & 100 & 2/2/2 & 10/10 & 2--2 & 10/10 & 0.4 \\
golden mean & $2/3$ & 2000 & 2/2/2 & 10/10 & 2--2 & 10/10 & 1.0 \\
\end{tabular}
\end{adjustbox}
\caption{{The randomized search with seeds $0,\ldots,9$ (without the baseline encoder and the block-code test). trials: splitting trials per run; states: fewest states found, minimum/median/maximum over the seeds; seeds: number of seeds that reach the minimum; window: length $m+\alpha+1$ (in blocks) of the shortest tag-decoding window found, range over the seeds; time: mean running time of one run on a laptop, with $16$ runs executed in parallel processes.}}
\label{tab:seeds}
\end{table}

\begin{table}[ht]
\centering
\small
\setlength{\tabcolsep}{3.5pt}\begin{adjustbox}{max width=\textwidth}
\begin{tabular}{lccccccc}
constraint & rate & \begin{tabular}[b]{@{}c@{}}full\\search\end{tabular} & \begin{tabular}[b]{@{}c@{}}no prel.\\merging\end{tabular} & \begin{tabular}[b]{@{}c@{}}random\\splittings\end{tabular} & \begin{tabular}[b]{@{}c@{}}determ.\\splittings\end{tabular} & \begin{tabular}[b]{@{}c@{}}no pruning\\merge\end{tabular} & \begin{tabular}[b]{@{}c@{}}no tag\\search\end{tabular}\\\hline
RLL $(1,3)$ & $1/2$ & 2/1 & 2/1 & 2/1 & 2/1 & 2/1 & 2/2 \\
RLL $(2,7)$ & $1/2$ & 5/5, 6/4 & 5/5, 6/4 & 5/5, 6/4 & 7/4 & 5/5, 6/4 & 5/5, 6/4 \\
RLL $(1,7)$ & $2/3$ & 4/3 & 6/4 & 4/3 & 4/3 & 4/3 & 4/4 \\
DNA, $r\le 1$ & $3/2$ & 4/2 & 4/2 & 4/2 & 4/2 & 4/2 & 4/2 \\
DNA, $r\le 2$ & $9/5$ & 2/2 & 2/2 & 2/2 & 2/2 & 4/2 & 2/2 \\
DNA, $r\le 3$ & $9/5$ & 2/2 & 2/2 & 2/2 & 2/2 & 3/2 & 2/2 \\
DNA, $r\le 2$, GC & $5/3$ & 2/2 & 2/2 & 2/2 & 2/2 & 2/2 & 2/2 \\
DNA, $r\le 2$, GC & $7/4$ & 8/3 & 8/3 & 8/5 & 8/3 & 8/3 & 8/3 \\
DNA, $r\le 3$, GC & $7/4$ & 2/2 & 2/2 & 2/2 & 2/2 & 2/2 & 2/2 \\
golden mean & $2/3$ & 2/2 & 2/2 & 2/2 & 2/2 & 2/2 & 2/2 \\
\end{tabular}
\end{adjustbox}
\caption{{Ablation of the search with seeds $0,\ldots,9$ (without the baseline encoder and the block-code test). Each entry is the Pareto frontier of all candidate encoders found with the ten seeds, as pairs ``number of states / tag-decoding window length $m+\alpha+1$''; both numbers of a pair belong to the same encoder. Columns: the full search; without preliminary merging (stage 2 of Section~5.5); with random splittings only and with deterministic splittings only, instead of alternating them (stage 3); without merging through pruning (stage 3); without the search over tag assignments (stage 4).}}
\label{tab:ablation}
\end{table}

\subsection{Lower bounds on the number of states}\label{sec:lbtable}
Table~\ref{tab:lowerbound} gives, for the ten constraint and rate pairs of Section~6, the exact test for one-state encoders and the two lower bounds of Section~5.4. Table~1 reports the larger of the two bounds, and Section~6.4 discusses them.

\begin{table}[ht]
\centering
\small
\setlength{\tabcolsep}{3.5pt}\begin{adjustbox}{max width=\textwidth}
\begin{tabular}{lcrrrcrrrc}
constraint & rate & $q$-blocks & $\omega(K)$ & $2^p$ & \begin{tabular}[b]{@{}c@{}}one\\state?\end{tabular} & MR & \begin{tabular}[b]{@{}c@{}}lower\\bound\end{tabular} & \begin{tabular}[b]{@{}c@{}}fewest\\found\end{tabular} & minimal\\\hline
RLL $(1,3)$ & $1/2$ & 3 & 1 & 2 & no & 1 & 2 & 2 & yes \\
RLL $(2,7)$ & $1/2$ & 3 & 1 & 2 & no & 4 & 4 & 5 & yes$^\dagger$ \\
RLL $(1,7)$ & $2/3$ & 5 & 3 & 4 & no & 3 & 3 & 4 & yes$^\dagger$ \\
DNA, $r\le 1$ & $3/2$ & 12 & 4 & 8 & no & 1 & 2 & 4 & open \\
DNA, $r\le 2$ & $9/5$ & 864 & 540 & 512 & yes & 1 & 1 & 1 & yes \\
DNA, $r\le 3$ & $9/5$ & 996 & 728 & 512 & yes & 1 & 1 & 1 & yes \\
DNA, $r\le 2$, GC & $5/3$ & 60 & 24 & 32 & no & 1 & 2 & 2 & yes \\
DNA, $r\le 2$, GC & $7/4$ & 208 & 84 & 128 & no & 2 & 2 & 8 & open \\
DNA, $r\le 3$, GC & $7/4$ & 224 & 112 & 128 & no & 1 & 2 & 2 & yes \\
golden mean & $2/3$ & 5 & 3 & 4 & no & 2 & 2 & 2 & yes \\
\end{tabular}
\end{adjustbox}
\caption{Exact test for one-state encoders (Proposition~14). $q$-blocks: number of $q$-blocks of $X$; $\omega(K)$: largest set of $q$-blocks with all pairwise concatenations admissible; MR: the Marcus--Roth bound $\min_x\max_v x_v$ (Proposition~15); lower bound: on the number of states of every rate $p\!:\!q$ encoder, the larger of the two bounds; fewest found: Table~1; minimal: whether the fewest found is proved minimal. $^\dagger$By the stronger published bounds of $5$ and $4$ states \cite{marcus1991bounds} (Table~2).}
\label{tab:lowerbound}
\end{table}

\end{document}